*Original Scientific Article*

# Computational Form-Finding and the Morphology of Arches - From Hooke's Catenary to Parametric Simulation

**Shkëlqim Sherifi**[1,*]

[1] Independent Researcher; s.sherifi211185@unite.edu.mk

[*] Correspondence: s.sherifi211185@unite.edu.mk; Tel.: +389 71 69 79 57

## Abstract

**Background**: Form-finding in architecture, the discovery of structural shape through physical or simulated forces, has transitioned from analog hanging-chain models to digital spring-particle systems. However, within the literature reviewed in this study, an integrated framework connecting force-driven form generation with post-hoc geometric classification was not identified. **Objective**: This study develops an integrated computational methodology that (i) formalizes the spring-particle simulation paradigm within Grasshopper/Kangaroo, (ii) classifies final relaxed arch forms based on geometric conic section fitting criteria, and (iii) examines the relationship between force-driven form generation and post-hoc geometric classification. **Methods**: Arch morphologies are generated across 81 simulation records covering uniform, central-point, and asymmetric load distributions, three discretization levels, and three spring-stiffness levels. Four load-magnitude levels are used for the uniform and central-point conditions, while the asymmetric condition uses fixed amplitudes $(g_L = -0.1)$ and $(g_R = -0.5)$. Each form is classified via nonlinear least-squares best-fit to parabolic, catenary, and elliptical models under a BIC-based model-selection framework with shallow-arc and decisiveness safeguards. A simple-states semantic classification layer is derived from the combined load-condition and geometric-fit results to provide a taxonomic overlay defined by Symmetry, Curvature, and Extremity tags. **Results**: Across the 36 uniform-loading runs, the selected elliptical fits yielded $(R^2)$ values ranging from approximately 0.936 to 1.000; across the 36 central-point and 9 asymmetric records, the selected parabolic fits yielded ranges of approximately 0.936-0.9999 and 0.936-0.950, respectively. Despite the generally high goodness-of-fit and, in several cases, close agreement among candidate models, the BIC-based classifier selected the elliptical model in all 36 uniform-loading cases; central-point loading yielded final relaxed profiles consistent with a piecewise-linear geometry that no smooth candidate model represented well, whereas asymmetric loading yielded parabolic best-fits. The catenary model was not selected as the BIC-best model in any of the 81 runs; under uniform loading, the elliptical model was selected in all 36 runs, whereas parabolic selection occurred in all 36 central-point and all 9 asymmetric cases. **Conclusions**: The results support force-parameterized form-finding as a complementary methodology for generating and subsequently classifying arch morphologies, thereby connecting force-driven form generation with post-hoc geometric and morphological classification.

**Keywords:** parametric design; form-finding; catenary arch; spring-particle system; Grasshopper; Kangaroo; architectural morphology; structural form-finding.

# 1. Introduction

The relationship between structural form and force has long been explored through physical form-finding methods. Antoni Gaudí used suspended-chain models to investigate structural geometries for the Sagrada Família [1]. An ideal flexible hanging chain under gravity forms a funicular configuration in which the internal force is carried entirely in tension; its inverted geometry provides the corresponding compressive equilibrium form for an arch [2], [3]. This physical analogy, historically associated with Hooke and subsequently developed mathematically through the theory of the catenary, established an important precedent for deriving structural form from equilibrium rather than prescribing geometry independently of force.

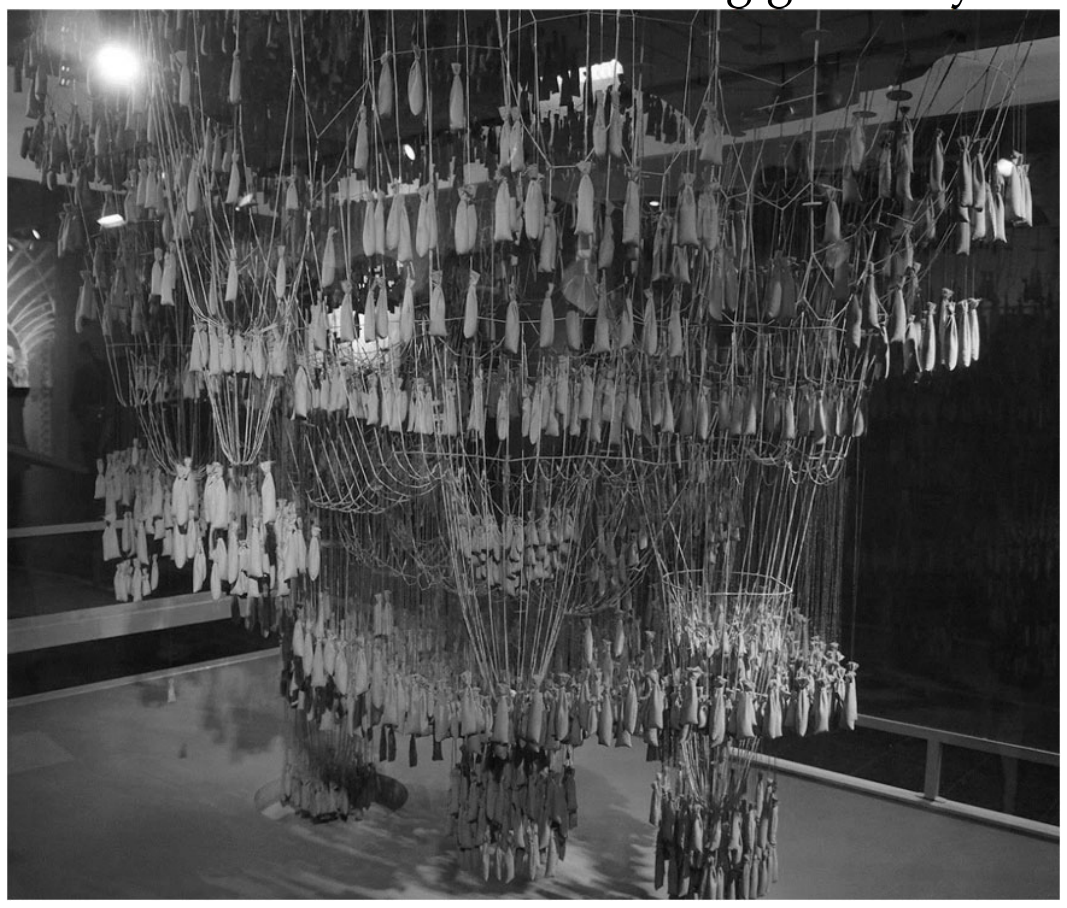

(**a**)

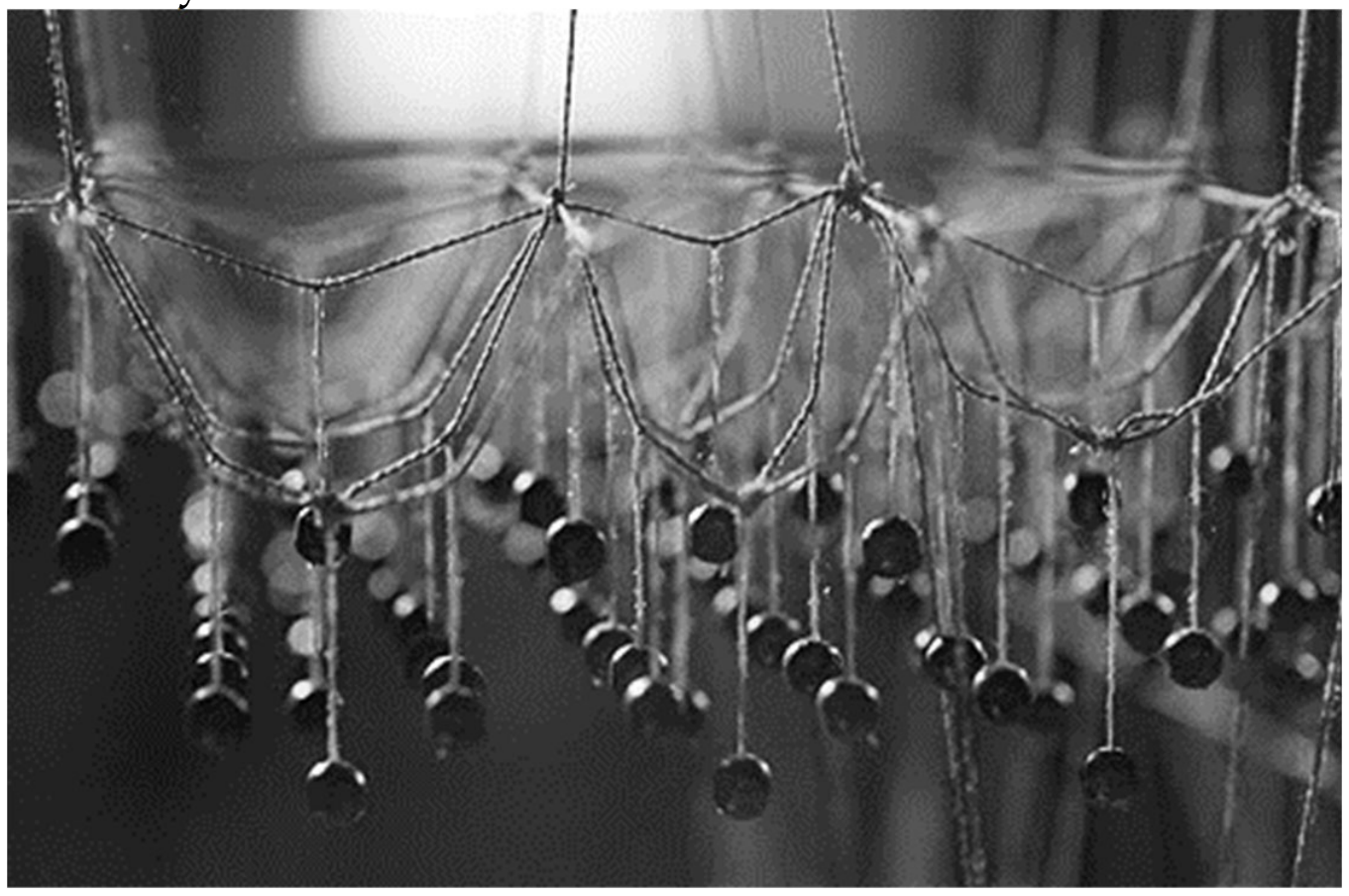

(**b**)

**Figure 1.** (**a**) Gaudí’s hanging chain (**b**) Gaudí’s hanging chain models [4].

For much of the 20th century, form-finding relied on physical models, including suspended chains, soap films, and membrane or fabric systems, to explore minimal surfaces and compression-compatible geometries [5], [6]. Although these methods provided direct physical insight into force-form relationships, they required physical model construction and repeated manual experimentation, which limited the efficiency and scalability of iterative design exploration [5].

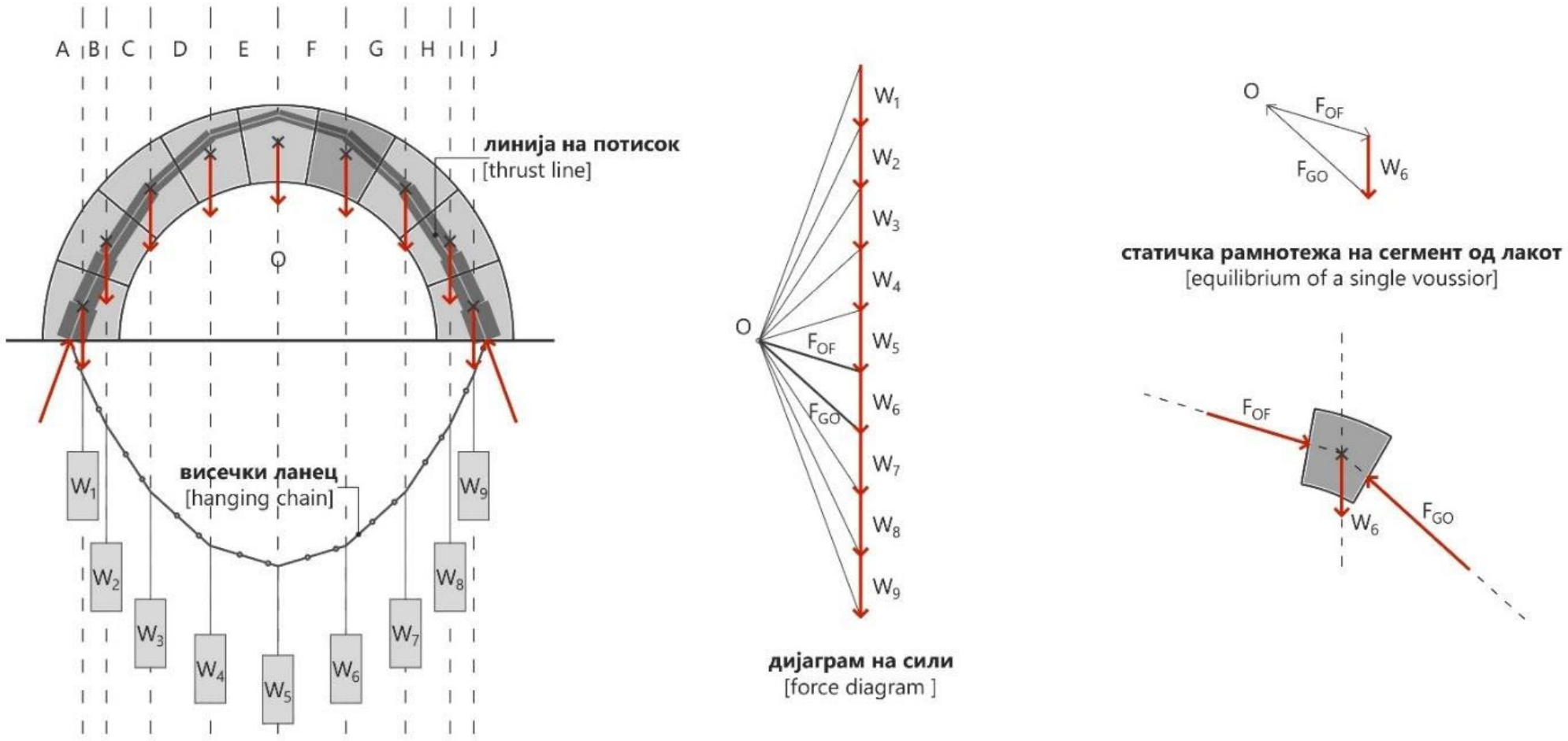

**Figure 2.** Hooke's hanging-chain model and its corresponding inverted arch. Adapted from Mihajlovska et al. [7].

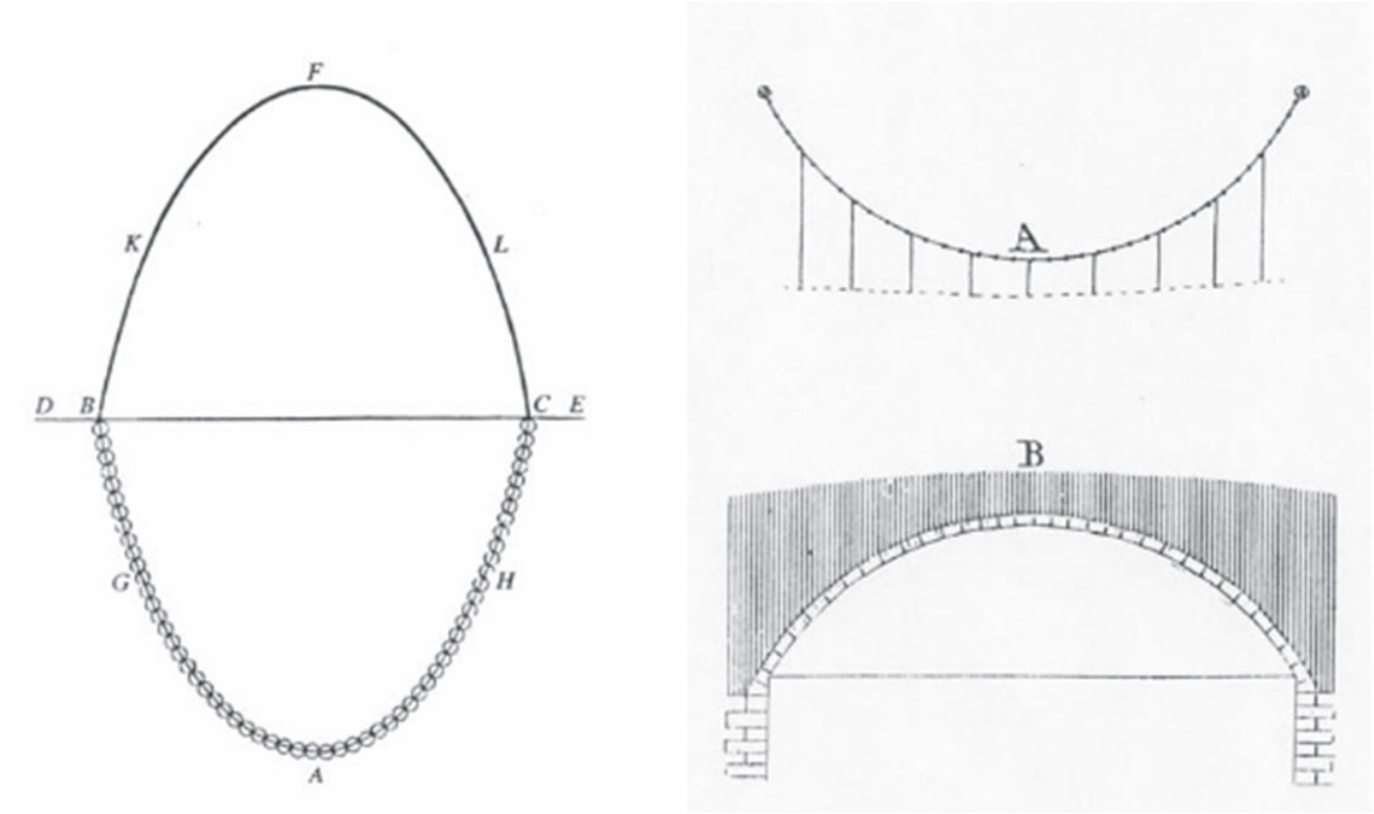

(**a**)

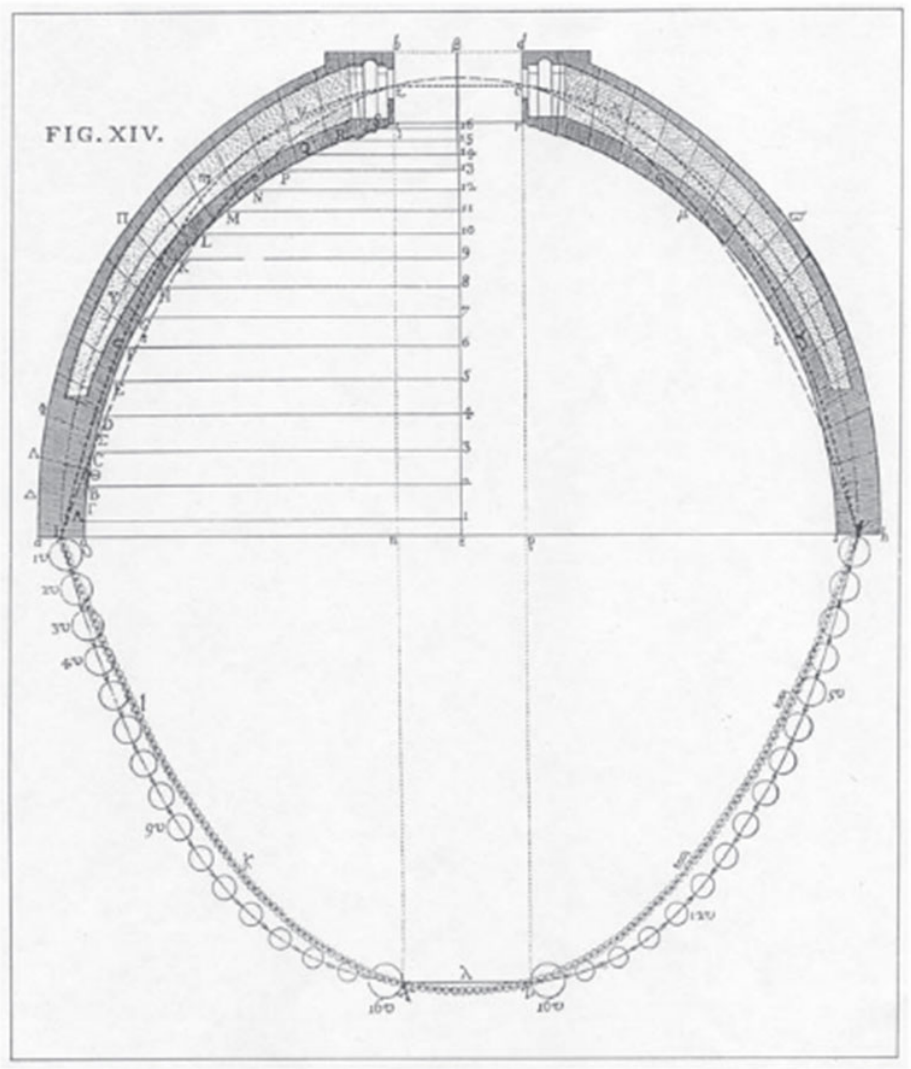

(**b**)

**Figure 3.** (**a**) Poleni's drawing illustrating Hooke's analogy between an arch and a hanging chain. (**b**) Poleni's analysis of the Dome of St. Peter's in Rome (1748). Adapted from Block et al. [8].

The digital-computational turn substantially reduces these practical limitations. Spring-particle systems (SPS) represent a structural model as a discrete network of particles connected by elastic elements, enable interactive computational form-finding under varied loading and boundary constraints [5]. Implemented in Rhinoceros/Grasshopper through the Kangaroo solver [9], the SPS paradigm provides a computational analogue of the physical form-finding model: each particle is a lumped mass with continuous position/velocity state. Each spring is modeled as a linear-elastic segment between two particles, with stiffness (k) and rest length ($l_0$), following Hooke's law $F = k(l - l_0)$. Applied within a prescribed topology of supports, springs, and external loads, the network is iteratively relaxed toward an equilibrium configuration [5].

Despite this methodological maturation, the reviewed literature exhibits two complementary gaps. First, Mihajlovska et al. [7] focus on Grasshopper-based implementation of form-finding for arches, demonstrating the feasibility of force-driven simulation in a digital environment, but do not address systematic post-hoc classification of the resulting arch geometries. Second, the simple-states studies of Saliu et al. [10], [11], together with the conic-section classification framework of [12], provide geometric and morphological vocabularies but do not integrate force parameters as generators of arch geometry within a systematic computational workflow.

The research gap is therefore precise: Within the literature reviewed for this study, the authors identified no framework that explicitly integrates SPS-based arch form generation with post-hoc conic classification and a simple-states morphological overlay. The reviewed engineering studies primarily address computational generation and verification of equilibrium forms, whereas the reviewed geometric studies provide descriptive and classificatory frameworks. Within the literature reviewed here, their explicit integration into a single arch form-finding and post-hoc classification workflow was not identified.

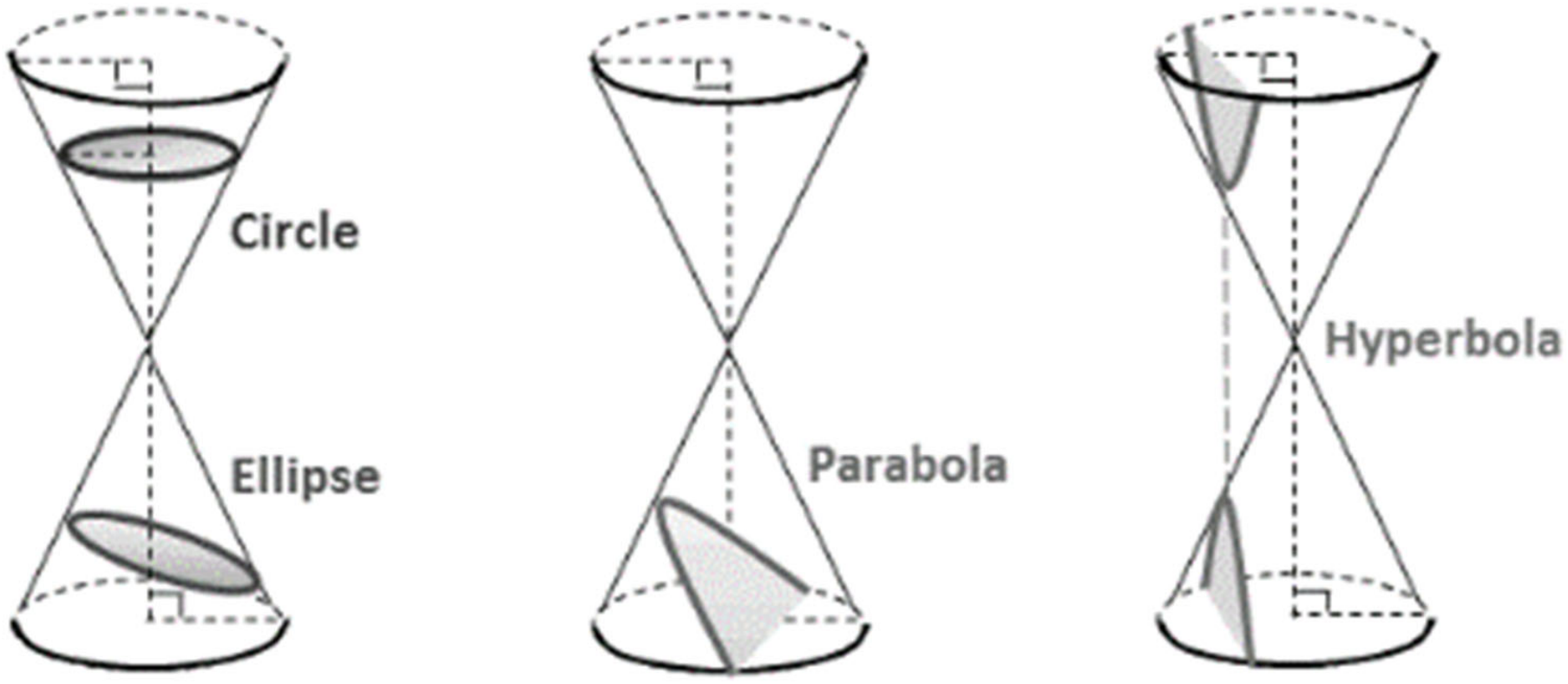

**Figure 4.** Classical **c**onic sections classifications [13].

We address three sub-questions:

**RQ1:** What arch geometries does a varied-parameter SPS formulation produce, and how do they map to classical conic sections?

**RQ2:** How does variation in load distribution and spring stiffness influence the final relaxed geometry and its classification within the selected conic model family?

**RQ3:** Can the simple-states classification framework from architectural morphology [10], [11] accommodate compressive arches, or does it require extension?

The contributions of this paper are:

1. (C1) A unified SPS-based framework for generating and classifying arch morphologies under parametrically varied load magnitude, load distribution, spring stiffness, and discretization count, with a fixed pinned-pinned boundary condition.
2. (C2) A geometric-classification pipeline that maps generated arch forms onto conic-section space (catenary, parabolic, elliptical models) via nonlinear least-squares fitting, BIC-based model selection, and three built-in safeguards (ellipse margin guard, decisiveness threshold, shallow-arc flag).
3. (C3) An operationalized extension of the simple-states classification vocabulary [10], [11] to in-plane compressive arch morphology, deriving explicit symmetry/curvature/extremity tags from load condition and geometric-fit outcome, introducing one new state (full-centered) and one redefinition (depression), and identifying the descriptive limits of the extended vocabulary.

The remainder of this paper is organized as follows: **Section 2** reviews the relevant literature in three strands (historical form-finding, digital simulation, and geometric morphology). **Section 3** develops the theoretical framework connecting spring-particle physics to conic geometric categories. **Section 4** presents the methodology, including the Grasshopper workflow and parameter design space. **Section 5** reports results across varied-parameter arch families. **Section 6** discusses implications for structural design methodology. **Section 7** concludes with principal findings and future work.

## 2. Literature Review

### *2.1. Form-Finding Before Computation: The Analog Era*

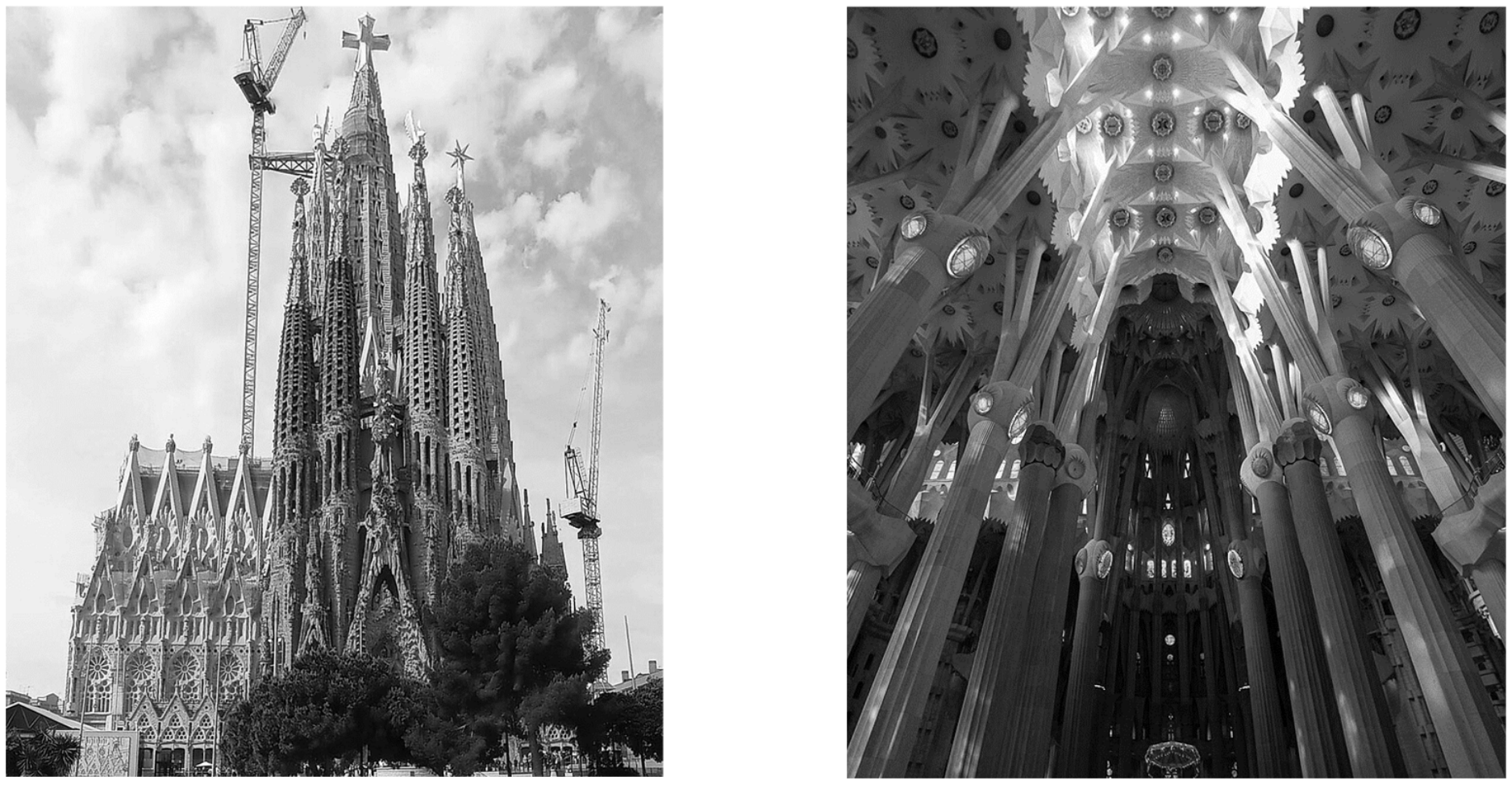

(**a**) (**b**)

**Figure 5.** (**a**) Exterior view of the Sagrada Família (**b**) Interior view of the Sagrada Família [14].

The pre-computational development of form-finding can be illustrated through the work of Antoni Gaudí, Heinz Isler, and Frei Otto. Gaudí employed suspended-chain models to investigate structural geometries for the Sagrada Família [1]. Heinz Isler developed thin-shell forms through physical model experiments, including hanging and membrane-based models, including the Sicli Shell and the Deitingen Service Station [15].

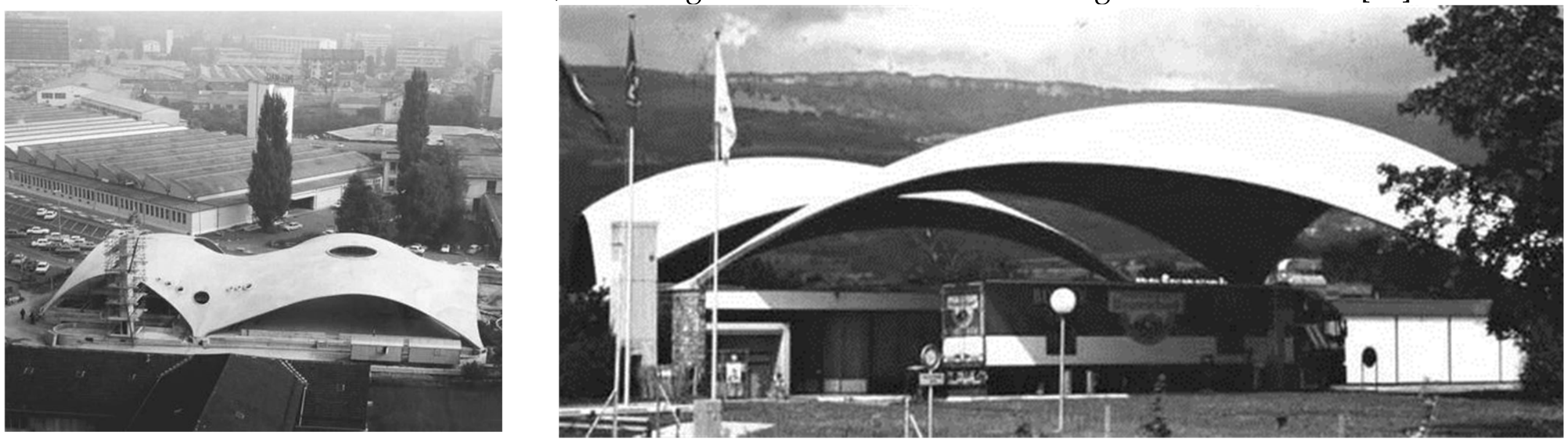

(**a**) (**b**)

**Figure 6.** (**a**) Sicli SA Factory shell, Geneva [16]. (**b**) Shell structures at the Deitingen Süd Petrol Station (1968) [15].

Frei Otto further expanded analog form-finding through soap-film experiments and suspended surface meshes, providing physical models for minimal-surface and compression-form studies [6].

Despite their effectiveness in revealing force-compatible geometries, these analog methods required physical model construction and repeated manual experimentation, which limited the efficiency and scalability of iterative design exploration [5].

### 2.2. Digital Simulation: Spring-Mass Systems and Grasshopper

The transition from physical to digital form-finding introduced computational approaches based on discrete mechanical models, including finite-element and mass-spring formulations. Within architectural computation, Grasshopper and the Kangaroo solver developed by Daniel Piker [9] provide a flexible environment for particle-based simulation and geometric relaxation. These tools enable equilibrium forms to be generated computationally while allowing loading, boundary conditions, and model parameters to be varied systematically [5], [9].

A spring-particle system consists of three principal components [5]:

- **Particles**: which represent discrete nodes whose positions are updated during the relaxation process.
- **Springs**: which connect adjacent particles and exert elastic forces according to their current and rest lengths.
- **External Forces**: including gravity and prescribed loads, which act on the particle system.

The coupled system is iteratively relaxed toward an equilibrium configuration under the specified loading and boundary conditions.

### *2.3. Arch Form-Finding Framework*

Mihajlovska et al. [7] examined Grasshopper/Kangaroo-based form-finding of arches and demonstrated the feasibility of force-driven simulation within a visual programming environment. Their framework considered variations in loading, support configuration, and stiffness, providing a methodological basis for the present study. However, that work does not address systematic post-hoc classification of the generated arch geometries across a controlled parametric design space. The present study extends this line of inquiry by relating force-driven equilibrium forms to explicit geometric and morphological categories.

### *2.4. The Simple-States Geometric Classification*

Saliu et al. [10] developed a morphology classification framework in architecture based on "simple states" elementary organizational primitives that interact to produce complex architectural rectangles. Their work, coupled with "From Dimensional to Non-Dimensional Simple States," [11], offers a vocabulary for tagging generated forms within a semantic grammar.

The diagonal line → non-dimensional (an idea) → simple state → emergent combination describes a route from geometric primitive to architectural meaning. Meanwhile, the application of conic sections [12] provides explicit geometric nomenclature for the arc shapes that form-finding generates: parabolas (directrix-focus relationship), ellipses, hyperbolas, which classical classification defines precisely.

The simple-states studies [10], [11], provide a vocabulary for describing architectural configurations, while the conic-section study [12] provides formal geometric nomenclature for the relevant conic families. Conversely, the form-finding studies [5], [7] address force-driven generation but do not provide a systematic post-hoc geometric taxonomy for the resulting arch profiles. The present study addresses this interface by combining the two perspectives within a single computational workflow.

### *2.5. Synthesis and Research Gap*

The literature reviewed here therefore reveals a methodological separation between force-driven form generation and post-hoc geometric classification. Form-finding studies primarily address how equilibrium geometries are generated under physical constraints, whereas geometric-morphology studies primarily address how forms are described and classified. The present study investigates the interface between these two perspectives by generating arch geometries through SPS relaxation and subsequently classifying the resulting profiles using conic fitting and a simple-states morphological overlay.

## 3. Theoretical Framework

## *3.1. The Spring-Mass Apparatus Formalized*

Let the structural arch be discretized into $N$ spring segments connecting $N+1$ particles, with spring stiffness $k_j$ and rest length $l_{0,j}$. The discretization parameter $N$ denotes the number of spring segments, and the resulting arch contains $N+1$ particles, including the two supported endpoints.

The force acting on particle (i) is:

$$\mathrm{Fi} = \mathrm{F}_{\mathrm{i}}^{\mathrm{gravity}} + \mathrm{F}_{\mathrm{i}}^{\mathrm{load}} + \sum_{\mathrm{j} \in \mathcal{N}(\mathrm{i})} F_{j \to i}^{\mathrm{spring}} \quad (1)$$

where $\left(\mathrm{F}_{\mathrm{j} \to \mathrm{i}}^{\mathrm{spring}} = \mathrm{k}_{\mathrm{j}}\left(||\mathrm{dji}|| - \mathrm{l}_{0,\mathrm{j}}\right)\frac{\mathrm{dji}}{||\mathrm{dji}||}\right)$ and $x_i \in R^{\mathbb{2}}$, $\left(\mathrm{d}_{\mathrm{ji}} = \mathrm{x}_{\mathrm{i}} - \mathrm{x}_{\mathrm{j}}\right)$.

The external-load term represents the prescribed vertical loading. For the uniform and central-point conditions, the loading is parameterized by $g$. For the asymmetric condition, it is specified by the pair $(g_L, g_R)$. The magnitude and sign follow the coordinate convention defined in Section 4.2. The particle network was relaxed using the Kangaroo 2 Solver. In the implemented Grasshopper definition, the Solver Threshold input was explicitly set to 0, while Tolerance = 0.0001 was used for particle-merging operations. The final numerically relaxed state was retained for subsequent geometric classification. The support particles satisfy the prescribed boundary constraints and are excluded from unconstrained position updates.

## *3.2. Integrated Classification Framework*

For each simulation, the particle set $\{(x_i, z_i)\}_{i=0}^{N}$ from the final numerically relaxed state obtained from the Kangaroo relaxation is analyzed using the Statistical Conic Test (SCT) and the Simple-States Classification (SSC). SCT provides geometric classification of the final relaxed profile, whereas SSC provides a post-hoc semantic description of the observed morphology. Compression-Line Efficiency (CLE) is defined separately as a structural-performance metric for future force-based evaluation but is not computed in the present study because per-node internal-force data were not retained.

### 3.2.1. Statistical Conic Test (SCT)

Here, SCT denotes the study-defined conic-fitting and BIC-based model-selection procedure described below.

The final relaxed arch profile is represented by the particle set $\{(x_i, z_i)\}_{i=0}^{N}$ and is fitted against three candidate geometric models: a catenary, a parabola, and an ellipse. Their reparametrized forms used in the fitting procedure are given in Equations (2)-(4). The BIC-selected model assigns the geometric label, subject to the full selection pipeline described in Section 3.3. The elliptical model has one additional free parameter ($\mathrm{k_m} = 4$) relative to the catenary and parabolic models ($\mathrm{k_m} = 3$ each), which motivates the ellipse-margin safeguard.

Each is written in the reparametrized form used in the fitting pipeline, since the reparameterization is itself methodologically necessary:

**Catenary**

$$\mathrm{z} = \mathrm{a}\left(\cosh\left(\frac{\mathrm{x} - \mathrm{x}_0}{\mathrm{a}}\right) - 1\right) + \mathrm{d} \quad (2)$$

**Parabolic**

$$\mathrm{z} = \mathrm{A}(\mathrm{x} - \mathrm{x}_0)^2 + \mathrm{c} \quad (3)$$

**Elliptical**

$$\mathrm{z} = \mathrm{c} - \mathrm{b} + \mathrm{b}\sqrt{1 - \left(\frac{\mathrm{x} - \mathrm{x}_0}{\mathrm{a}}\right)^2}\ , z(x_0) = c \quad (4)$$

In all three parameterizations, $(\mathrm{x}_0)$ denotes the horizontal coordinate of the profile apex, while $(\mathrm{d})$ for the catenary and $(\mathrm{c})$ for the parabolic and elliptical models denotes the corresponding vertical coordinate of the apex. The adopted catenary form,

$$\mathrm{z} = \mathrm{a}\left[\cosh\left(\frac{\mathrm{x} - \mathrm{x}_0}{\mathrm{a}}\right) - 1\right] + \mathrm{d} \tag{5}$$

is algebraically equivalent to the conventional representation

$$\mathrm{z} = \mathrm{a}\cosh\left(\frac{\mathrm{x} - \mathrm{x}_0}{\mathrm{a}}\right) + \mathrm{b} \tag{6}$$

under the transformation $(\mathrm{b} = \mathrm{d} - \mathrm{a})$. Thus, the reparameterization does not alter the catenary model family or its number of free parameters; it replaces the vertical offset with the directly interpretable apex-height parameter $(d)$. At $(\mathrm{x} = \mathrm{x}_0)$, the reparameterized expression gives $(\mathrm{z}(\mathrm{x}_0) = \mathrm{d})$, thereby decoupling the apex-height interpretation from the additive offset used in the conventional form.

The reparameterization is particularly relevant for shallow arches. For $(|(\mathrm{x} - \mathrm{x}_0)/\mathrm{a}| \ll 1)$, the hyperbolic cosine admits the expansion

$$\cosh(u) = 1 + \frac{u^2}{2} + \mathrm{O}(u^4) \tag{7}$$

and therefore

$$z = d + a\left[\frac{(x - x_0)^2}{2a^2} + O\left(\frac{(x - x_0)^4}{a^4}\right)\right] \approx d + \frac{(x - x_0)^2}{2a} \tag{8}$$

The leading-order term is quadratic in $(x - x_0)$, and therefore has the same functional form as the parabolic candidate $(\mathrm{z} = \mathrm{A}(\mathrm{x} - \mathrm{x}_0)^2 + \mathrm{c})$, with $(\mathrm{A} \approx 1/(2\mathrm{a}))$ for this local approximation. As $(a)$ increases relative to the span, the higher-order terms become smaller over the finite fitting domain, and the catenary becomes increasingly well approximated by a quadratic profile. Consequently, discrimination between the catenary and parabolic candidates becomes more difficult for shallow arches.

Each model is fitted to the arch profile via nonlinear least-squares. Because nonlinear catenary fitting can be sensitive to initialization, particularly for shallow profiles where near-flat solutions may provide competing local minima, the catenary fit was evaluated from five starting values for $a$:

$$\mathrm{a}_0 \in \{-0.3\mathrm{a}_{\mathrm{base}}, \mathrm{a}_{\mathrm{base}}, 3\mathrm{a}_{\mathrm{base}}, 10\mathrm{a}_{\mathrm{base}}, 30\mathrm{a}_{\mathrm{base}}\}, \qquad \mathrm{a}_{\mathrm{base}} = \max\left(\frac{\mathrm{s}^2}{8 \cdot \mathrm{d}}, \mathrm{s}\right) \tag{9}$$

where $\mathrm{a}_{\mathrm{base}}$ is the shallow-arch estimate obtained from the leading-order catenary approximation, $(s)$ is the profile span, and $(d)$ is the profile depth. The fit with lowest residual sum of squares (RSS) across the five starting values is retained as the catenary candidate. Model fit quality is reported using the coefficient of determination:

$$\mathrm{R}_{\mathrm{m}}^2 = 1 - \frac{\mathrm{RSSm}}{\mathrm{SS}_{\mathrm{tot}}}, \qquad \mathrm{SS}_{\mathrm{tot}} = \sum_{\mathrm{i}} (\mathrm{z}_{\mathrm{i}} - \bar{\mathrm{z}})^2 \tag{10}$$

and model selection is performed via the Bayesian Information Criterion,

$$\mathrm{BIC}_{\mathrm{m}} = \mathrm{n}\ln\left(\frac{\mathrm{RSS}_{\mathrm{m}}}{\mathrm{n}}\right) + \mathrm{k}_{\mathrm{m}}\ln(\mathrm{n}) \tag{11}$$

where $(n)$ denotes the number of coordinate points retained for fitting, and $(k_m \in \{3,3,4\})$ is the number of free parameters of the catenary, parabolic, and elliptical models, respectively. The arch's geometric label is assigned according to the lowest-BIC candidate, subject to the safeguards defined in Section 3.3.

BIC was specified a priori as the operative information criterion because its complexity penalty scales with $ln(n)$, whereas AIC applies a fixed $2k$ penalty. AIC was considered as an alternative but was not used for final geometric classification. Because the fitted coordinates arise from deterministic numerical form-finding rather than independent stochastic observations, BIC is used here as a comparative information-criterion ranking of candidate geometric residual models, not as formal statistical evidence for the physical mechanism generating the equilibrium form.

### 3.2.2. Compression-Line Efficiency (CLE)

While SCT classifies an arch's shape, it says nothing about its structural performance. These quantities are related but not equivalent. Geometric similarity alone does not establish structural efficiency. The Compression-Line Efficiency (CLE) index is intended to quantify the degree to which the equilibrium load path approaches pure axial compression by comparing the accumulated bending-moment contribution with the corresponding axial-force contribution. A prospective CLE formulation would require the bending moment $M_i$ and axial force $N_i$ at each node $i$ from the final numerically relaxed state:

$$\mathrm{CLE} = 1 - \frac{\sum_{i=0}^{N} |M_i|}{\sum_{i=0}^{N} |N_i| \, h_i} \qquad (12)$$

where $M_i$ and $N_i$ denote the bending moment and axial force at node $i$, respectively, and $h_i$ is the corresponding local structural depth. CLE is retained as a formally defined, dimensionless structural-performance metric for future force-based analysis. Because the present Kangaroo workflow retained final relaxed geometry but not the required internal-force quantities, CLE is defined here as a methodological metric only and is not evaluated.

#### 3.2.3. Simple-States Classification (SSC)

Following the architectural morphology framework of Saliu et al. [10], each classified arch is additionally mapped onto three semantic state categories, providing a descriptive vocabulary alongside the geometric classification produced by SCT. CLE is retained as a formally defined structural-performance metric for future force-based evaluation but is not used in the present classification:

- Symmetry state (symmetric / asymmetric / full-centered)
- Curvature state (single curvature, reciprocal curvature, depression)
- Extremity state (open-terminal / closed-return / engaged tensor)

The classification is a post-hoc semantic overlay supplementing the analytic geometry.

### *3.3. Model Selection Safeguards*

Because the retained arch coordinates are generated numerically with effectively negligible observational noise, and because the elliptical model has greater geometric flexibility than the catenary and parabolic candidates, BIC preference cannot by itself be interpreted as evidence of a physically diagnostic shape family. Three additional safeguards were built into the classification pipeline to manage the parameter-count asymmetry ($k_m = 4$ for elliptical vs $k_m = 3$ for catenary and parabolic) and the numerical regime of noiseless simulation:

**Ellipse margin guard**. The elliptical model has one additional free parameter relative to the catenary and parabolic models. This increases its BIC complexity penalty but also provides greater geometric flexibility and may reduce the residual sum of squares. On shallow or near-degenerate arcs, a small residual reduction may not constitute meaningful geometric evidence for an elliptical correspondence. To limit such cases, the elliptical model is accepted as the selected label only when its BIC improves upon the best non-elliptical candidate by more than a fixed margin, $\Delta_{\text{ellipse}} = 6.0$.

**Decisiveness threshold**. A BIC gap of $(\Delta\,\mathrm{BIC} < 2)$ was treated as non-decisive for the purposes of the present classification protocol, the two models fit the data comparably well, and the geometric label should not be over-interpreted as a confident classification. Formally, for the best-fitting model $m^{\square}$ and runner-up $m'$: $\Delta BIC = BIC_{\text{runner-up}} - BIC_{\text{best}}$. A classification is considered BIC-decisive when: $\Delta BIC \geq 2$.

**Shallow-arc flag.** Independently of the model-selection criteria, any arch whose depth-to-span ratio falls below 0.15 is flagged as shallow: a depth-to-span ratio $(d/s < 0.15)$ was adopted as a study-specific operational threshold for flagging shallow profiles. The shallow-arc flag reflects the catenary-parabola degeneracy: as $(d/s \to 0)$, the geometric distinction between these candidate forms becomes progressively more difficult to recover from the final relaxed profile, regardless of discretization density.

# 4. Methodology

## *4.1. Digital Workflow*

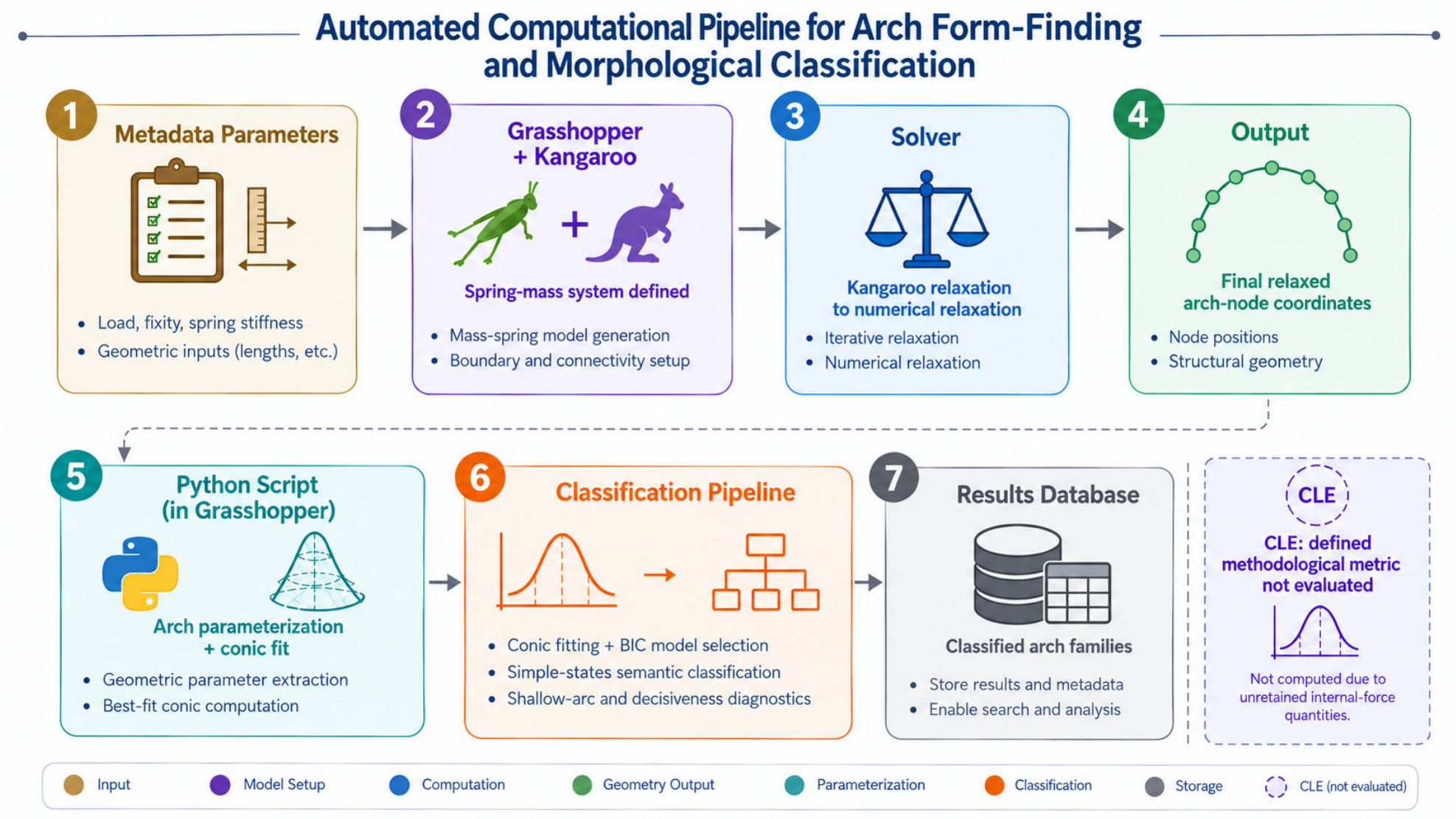

**Figure 7.** Automated computational pipeline for arch form-finding and morphological classification.

## *4.2. Design of Experiments*

**Table 1. Design of Experiments**

| Parameter | Values | Rationale |
| --- | --- | --- |
| Load distribution | uniform, central point, asymmetric | Controls the spatial distribution of the applied load along the arch. |
| Load amplitude / magnitude | Uniform-load<br>$(g \in \{-0.1, -0.3, -0.5, -0.7\})$;<br>Central-point load<br>$(\mathrm{g} \in \{-0.1, -0.3, -0.5, -0.7\})$;<br>Asymmetric load<br>$(g_{L,} \, g_R) = (-0.1, -0.5)$ | Defines the prescribed vertical load amplitude(s) for each load-distribution condition. |
| Support condition | pinned-pinned only | Fixed simulation condition. |
| Spring stiffness k | 10.0, 25.0, 50.0 | Controls the elastic resistance of the spring network to changes in element length. |
| Initial spring rest length ($\mathrm{l}_{0,j}$) | $1.0 \times l_{j,initial}$ | Fixed initialization condition. |
| Discretization count $(N)$<br>(number of spring segments) | 12, 24, 48 | Controls spatial discretization of the arch profile. |

**Total run**: The computational experiment comprised 81 simulation records spanning three discretization levels ($N = 12,24,48$), three load-distribution conditions (uniform, central-point, and asymmetric), and three spring-stiffness values ($k = 10,25,50$). The uniform and central-point conditions were evaluated at four load-magnitude levels, whereas the asymmetric condition comprised the nine unique $(N, k)$ combinations under the fixed two-level load distribution, $(g_L = -0.1,\ g_R = -0.5)$.

The computational experiment comprised 81 simulation records, with the uniform and central-point conditions evaluated over four load magnitudes and the asymmetric condition evaluated across the nine $(N, k)$ combinations using the fixed two-level load distribution $(g_L,\ g_R) = (-0.1,\ -0.5)$. Fixed-pinned and fixed-fixed support conditions were not evaluated. The load-magnitude parameter $(g)$ is signed, with negative values denoting downward vertical loading under the adopted coordinate convention. The tested magnitudes were $(g \in \{-0.1, -0.3, -0.5, -0.7\})$. Asymmetric loading was implemented as a two-level piecewise-uniform vertical load distribution. The particle sequence was divided at the span midpoint, with the left portion subjected to $(g_L = -0.1)$ and the right portion to $(g_R = -0.5)$. This distribution was held fixed across the asymmetric simulation records. The resulting load set was applied to the spring-particle network through the Kangaroo Solver. Because the simulations were conducted in a normalized computational model, $(g)$ and $(k)$ are treated as dimensionless solver-level parameters rather than calibrated physical quantities. For each spring $(j)$, the initial rest length was set to $(l_{0,j} = 1.0\, l_{j,\text{initial}})$, where $(l_{j,\text{initial}})$ denotes the spring's initial geometric length. These solver-level parameter values define the relative loading and spring resistance within the normalized computational experiment. For central-point loading, the concentrated load was applied at the span-midpoint particle, so that the load location coincided with a discrete node of the spring-particle network.

### *4.3. Implementation Environment*

- Rhino 8 3D
- Grasshopper (visual programming)
- Kangaroo 2 (physics engine)
- Python 3.14 within Grasshopper: parameter scan, conic fitting (SciPy curve fit), parameters logged.

### *4.4. Data Extraction and Testing*

Final relaxed node coordinates were logged to CSV via Grasshopper panel serialization. The Python classification pipeline read each arch's node set, fitted the three candidate conic models, computed their BIC values, applied the ellipse-margin and decisiveness rules, and recorded the shallow-arc diagnostic flag. One row was written to the results matrix for each simulation.

## 5. Results

A total of 81 simulation records were evaluated using three discretization levels ($N = 12,24,48$ spring segments), three load distributions (uniform, central-point, and asymmetric), and three spring-stiffness values ($k = 10,25,50$). The uniform and central-point conditions were evaluated at four load magnitudes, while the asymmetric condition comprised the nine unique $(N, k)$ combinations under the fixed asymmetric pair ($g_L = -0.1, g_R = -0.5$). Support conditions were held fixed at pinned-pinned for all runs. The complete run-level classification matrix is provided in Appendix A (Table A1), while Table 4 summarizes the resulting geometric classifications by load distribution.

### *5.1. Overview of Generated Arch Families*

**Table 2. Summary of geometric classifications, decision status, and selected-model $R^2$ by load type.**

| Load Type | Runs | Top Classification | Selected BIC-Decisive/Shallow-Flagged | General $R^2$ Range of Selected Model |
| --- | --- | --- | --- | --- |
| Uniform | 36 | Elliptical | 36 decisive / 2 shallow-flagged | 0.936-1.000 |
| Central Point | 36 | Parabolic | 13 decisive / 15 shallow-flagged | 0.936-0.9999 |
| Asymmetric | 9 | Parabolic | 6 decisive / 0 shallow | 0.936-0.950 |
| Total | 81 | 36 elliptical + 45 parabolic | 55 decisive/ 17 shallow | - |

**Note**: The reported $(R^2)$ range refers to the model selected by the classification pipeline for each run, rather than the range across all three candidate models.

## *5.2. Near-Noiseless Simulation and BIC Model Discrimination*

Across the 36 uniform-loading runs spanning $k = 10,25,50$, the catenary model never achieved the lowest BIC. Although the candidate models generally produced high goodness-of-fit values under uniform loading, the selected-model $R^2$ values across the complete uniform-loading dataset range from 0.936-1.000. The BIC criterion nevertheless selected the elliptical model in all 36 uniform-loading cases. This result should not be interpreted as evidence that the equilibrium physics is non-catenary. Under the near-noiseless conditions of the simulation, small differences in residual error can produce appreciable differences in the logarithmic RSS term of BIC, making the resulting ranking sensitive to small numerical differences relative to the finite complexity penalty.

## *5.3. Effect of Spring Stiffness on Arch Depth and Geometric Classification*

Within the sampled parameter combinations, increasing spring stiffness was associated with lower final relaxed arch depth, while the selected geometric family remained unchanged within each load-distribution category. This describes an observed association within the sampled parameter space and does not establish stiffness as an independent causal determinant of arch depth.

## *5.4. Central-Point Loading and the Limitation of the Smooth Candidate Family*

Under the implemented central-point loading condition, the final relaxed geometry approaches a two-segment piecewise-linear profile, consistent with the geometric expectation for a concentrated load applied at the crown. For the $(N = 24)$ and $(N = 48)$ central-point cases, the three smooth candidate models exhibit closely clustered $(R^2)$ values around 0.93, whereas the $(N = 12)$ cases yield substantially higher apparent $(R^2)$ values. The parabolic model was selected for all 36 central-point cases. However, only 13 of the 36 classifications were BIC-decisive, while 15 cases were independently flagged as shallow. Accordingly, the parabolic label should be interpreted as the best available candidate within the restricted smooth-model family rather than as evidence that the underlying force-generating geometry is intrinsically parabolic. These results indicate that the present smooth-candidate model family cannot reliably discriminate the geometry generated by concentrated point loading, because the final relaxed profile contains a slope discontinuity (corner) that none of the candidate functions can represent exactly.

## *5.5. Simple-States Classification Compatibility*

**Within the present dataset, the observed Symmetry state was aligned with the imposed load distribution:** uniform loading produced symmetric forms, asymmetric loading produced asymmetric forms, and central-point loading produced the proposed full-centered state. Full-centered denotes a form that is symmetric about the span midpoint and organized around a single central node rather than distributed load symmetry.

**The Curvature state** was assigned qualitatively from the observed final relaxed morphology and its geometric-fit signature. Within the present dataset, uniform loading was associated with the single-curvature state, whereas asymmetric loading was associated with the proposed reciprocal-curvature state. Asymmetric loading was associated with reciprocal curvature, referring here to the visibly different curvature patterns on the two sides of the midpoint at which the load intensity changes. Central-point loading was mapped to the proposed depression state because the final relaxed profile exhibits a localized slope change at the loaded node.

**Extremity state** is assigned by support condition. Since all 81 executed runs used pinned-pinned supports (fixed-pinned and fixed-fixed conditions were not implemented), every run receives the identical tag: open-terminal. This dimension is therefore non-discriminating within the present dataset, a direct and expected consequence of the DOE scope, not an artifact of the tagging rule, and it identifies exactly what the next experimental phase must vary if Extremity is to carry any classificatory information.

**Table 3. Simple-state classification.**

| Load Type | Runs | Symmetry | Curvature | Extremity | Notes |
| --- | --- | --- | --- | --- | --- |
| Uniform | 36 | Symmetric | Single curvature | Open-terminal | 2/36 shallow-flagged; at low depth /span the curvature signal weakens toward a near-flat chord |
| Central Point | 36 | Full-centered | Depression | Open-terminal | 15/36 shallow-flagged; shallow cases show the sharpest, most localized depression signature |
| Asymmetric | 9 | Asymmetric | Reciprocal curvature | Open-terminal | Spans 9 unique $(N, k)$ combinations. The asymmetric load pair $g_L = -0.1,\ g_R = -0.5$ was held fixed across the corresponding parameter-scan records |

The overlay is descriptive, not generative: it labels forms already produced by the SPS pipeline rather than predicting which forms will emerge from given load conditions. Its primary demonstrated value is the identification of two states (full-centered, depression), indicating that, within the present dataset, the existing vocabulary does not fully encode the observed central-point and non-uniform arch morphologies and motivating the proposed extensions.

### *5.6. Cross-Family Summary*

The full classification pipeline was executed across all 81 simulation records under the parameter conditions defined in Section 4.2, comprising three discretization levels, three load-distribution conditions, three spring-stiffness levels, four load magnitudes for the uniform and central-point conditions, and a fixed two-level asymmetric load distribution evaluated across the nine unique $(N, k)$ combinations.

Across the 81 simulations, the BIC-based classification pipeline assigned 36 cases to the elliptical model and 45 cases to the parabolic model; no case was assigned to the catenary model. The classification outcome varied systematically with load distribution within the tested parameter space. Uniform loading produced an elliptical selection in all 36 runs, with all 36 classifications meeting the predefined decisiveness criterion and 2 cases additionally flagged as shallow. Central-point loading produced a parabolic selection in all 36 runs, but only 13 were BIC-decisive and 15 were flagged as shallow. Asymmetric loading likewise produced a parabolic selection in all 9 runs, with 6 BIC-decisive cases and no shallow-arc flags. Accordingly, the parabolic label for central-point loading should be interpreted as the best-performing member of the restricted smooth candidate family rather than as evidence of an intrinsically parabolic underlying force-generated geometry.

**Table 4. Classification summary by load type across all 81 arch runs.**

| Load Type | Runs | Elliptical | Parabolic | Catenary | Decisive | Shallow-Flagged |
| --- | --- | --- | --- | --- | --- | --- |
| Uniform | 36 | 36 | 0 | 0 | 36 | 2 |
| Central Point | 36 | 0 | 36 | 0 | 13 | 15 |
| Asymmetric | 9 | 0 | 9 | 0 | 6 | 0 |
| Total | 81 | 36 | 45 | 0 | 55 | 17 |

# 6. Discussion

## *6.1. Meaning of Findings*

Three findings structure this discussion:

**Finding 1**: *BIC-based geometric labels are not necessarily physically diagnostic under near-noiseless simulation conditions*. Across the tested stiffness range ($k = 10, 25, 50$), the elliptical model was selected in every uniform-loading comparison. The candidate models generally produced high goodness-of-fit values, although the selected-model $R^2$ values for the complete uniform-loading set extend below 0.999. Thus, the BIC preference for the elliptical model should be interpreted as a model-selection outcome within the present numerical setting rather than as evidence that the equilibrium geometry is physically elliptical. Under the near-noiseless conditions of the simulation, very small residual differences can produce appreciable differences in the logarithmic RSS term of the BIC expression. Accordingly, the resulting BIC ranking is informative for discrimination within the specified candidate family but should not be interpreted as recovery of the underlying force-generating geometry. A geometry-native tolerance criterion, such as maximum deviation normalized by span, should therefore be evaluated as a complementary criterion for near-noiseless datasets.

**Finding 2:** *Central-point loading produces an approximately piecewise-linear final relaxed profile that the three smooth candidate models cannot represent exactly*. Under the implemented central-point loading condition, the final relaxed profile exhibits a geometry consistent with a two-segment piecewise-linear funicular profile, as expected for concentrated loading. However, the present analysis does not independently verify this interpretation through internal-force extraction. For the higher-resolution central-point cases, the three smooth candidate models exhibit closely clustered $R^2$ values around 0.93, whereas the lower-resolution $(N = 12)$ cases yield substantially higher apparent $R^2$ values. This is a model-family limitation, not a fitting failure.

**Finding 3**: *Geometric classification and structural efficiency are distinct constructs, and the present study evaluates only the former*. The BIC-based geometric results therefore provide no evidence regarding structural efficiency. Such an assessment requires per-node force and moment data, which were not retained in the present computational pipeline.

## *6.2. Simple States and the Meaning of 'Arch' in Classificatory Architecture*

Previous work [10], [11] developed the simple-states framework as a morphological vocabulary for describing architectural configurations. In the present study, this vocabulary is evaluated for application to compressive arch morphologies. Under uniform loading, the generated arches occupy a single simple-state combination (symmetric/single curvature/open-terminal) across all 36 runs. Central-point and asymmetric loading produce two additional combinations, full-centered/depression and asymmetric/reciprocal-curvature, respectively. Within the present dataset, these observations motivate extensions of the vocabulary rather than a reinterpretation of its original state definitions.

The semantic classification remains independent of the physical mechanism that produced the geometry. Consequently, distinct force-generating mechanisms may receive the same morphological label, and the semantic tag should not be interpreted as a substitute for structural or physical analysis.

### *6.3. Limitations*

1. **2D plane reduction**: The SPS model operates in a two-dimensional plane, whereas real-world arches may experience three-dimensional and out-of-plane loading. Extension to three-dimensional arches, vaults, and shell systems is therefore not addressed in the present study.
2. **Discretization effects**: The finite discretization introduces a discrete approximation to the underlying continuous profile. The present study evaluates $(\mathrm{N} = 12,24,48)$, but a formal convergence analysis against a sufficiently resolved reference solution was not conducted. Preliminary inspection suggested that the discretized representation changed with increasing discretization density; however, no formal convergence metric against a sufficiently resolved reference solution was computed. However, these observations should not be interpreted as a quantified convergence rate.
3. **Material behavior**: The present formulation uses linear-elastic spring elements and does not represent nonlinear material effects such as plasticity, creep, or composite constitutive behavior. Extension to such effects would require a correspondingly richer constitutive and numerical formulation.
4. **BIC-based geometric labels may not be physically diagnostic under effectively noiseless simulation conditions:** Under these conditions, candidate models can achieve very similar and, in some cases, near-perfect fits, so small numerical differences in residual error may exert disproportionate influence on the BIC ranking. The resulting model preference should therefore not be interpreted as evidence of distinct physical generating geometries. A geometry-native tolerance criterion, such as maximum deviation normalized by span, should be evaluated as a supplement or alternative for near-noiseless datasets.
5. **Compression-line efficiency computation requires per-node bending moment and axial force data;** by design, this study's Kangaroo post-processing pipeline retains final relaxed geometry only. These internal force data are not extractable from the present solver output. The CLE formalization therefore remains methodological: the metric is fully defined, and its implementation with a compatible solver (Karamba3D, direct FE extraction) is deferred. Consequently, the structural-efficiency comparison originally envisioned for this paper (force-driven form versus a purely geometric reference form under identical loading) is not delivered here. Support fixity was held constant at pinned-pinned for all 81 simulations. Consequently, all forms receive the same Extremity state (open-terminal), and the discriminative value of this dimension cannot be evaluated in the present experiment.

### *6.4. Future Work*

- **Integration with machine learning**: develop a parameter-to-morphology model capable of predicting geometric-classification outcomes for load distributions and parameter combinations beyond those explicitly simulated.
- **Extension to three-dimensional form-finding** for vaults and shell systems exhibiting two-way curvature, requiring surface-based rather than linear particle representations.
- **Integration with computational design and AI-assisted CAD** workflows for constrained early-stage form exploration.
- **Implementation of an instrumented (Karamba3D or equivalent FE)** pipeline to compute Compression-Line Efficiency across the dataset, benchmarking Kangaroo-generated final relaxed geometry against a pure geometric arch of identical span and loading condition.
- **Variation of support fixity (fixed-pinned, fixed-fixed)** to evaluate whether the Extremity dimension of the simple-states overlay becomes discriminating once this parameter is varied.
- **Geometry-native reclassification of all 81 arches** in Appendix A using a tolerance-based criterion, as a supplement or replacement for BIC

## 7. Conclusions

This study developed and evaluated a computational workflow that combines spring-particle form-finding with post-hoc geometric and semantic classification of arch morphologies. Across 81 simulation records spanning three discretization levels, three load-distribution conditions, and three spring-stiffness levels, with four load magnitudes used for the uniform and central-point conditions and a fixed two-level load distribution for the asymmetric condition, the workflow generated final relaxed arch profiles and classified them using nonlinear least-squares fitting and BIC-based model selection.

The principal empirical finding is that the selected geometric family varied systematically with load distribution within the tested parameter space. Uniform loading resulted in elliptical BIC selection in all 36 cases, whereas central-point and asymmetric loading resulted in parabolic selection in all 45 cases combined. No case was classified as catenary. However, the uniform cases exhibited very close agreement among the candidate models, indicating that the BIC ranking can be highly sensitive to small numerical differences in residual error under the near-noiseless conditions of the simulation. Accordingly, the absence of catenary selections should be interpreted only as an outcome of the specified BIC-based comparison within the tested candidate family, and not as evidence against a catenary or funicular equilibrium interpretation.

Central-point loading produced a piecewise-linear final relaxed profile with a slope discontinuity (corner) at the load application point. Because the candidate geometric family contains only smooth functions, the resulting parabolic classifications were frequently non-decisive. This indicates a limitation of restricting post-hoc arch classification to the smooth catenary, parabolic, and elliptical candidate family.

The simple-states overlay provided a descriptive semantic representation of the generated morphologies and motivated two extensions: the full-centered symmetry state and the redefined depression state for the present dataset. Because the overlay is post-hoc and descriptive, these extensions should be regarded as a dataset-grounded morphological proposal rather than as a general predictive taxonomy.

Finally, the present study does not establish comparative structural efficiency because the solver output retained final relaxed geometry but not the per-node force and moment quantities required for the proposed Compression-Line Efficiency analysis.

Structural-efficiency benchmarking, support-fixity variation, and geometry-native tolerance-based classification therefore remain appropriate directions for future work.

## Abbreviations

The following abbreviations are used in this manuscript:

| | |
|---|---|
| BIC | Bayesian Information Criterion |
| AI | Artificial Intelligence |
| CAD | Computer-Aided Design |
| SPS | Spring-particle System |
| CLE | Compression-Line Efficiency |
| RSS | Residual Sum of Squares |
| AIC | Akaike Information Criterion |
| SSC | Simple-States Classification |
| SCT | Statistical Conic Test |

**Supplementary Materials:** The following supporting information can be downloaded at https://github.com/shkelqimsherifi/Computational-Form-Finding-and-Morphology-of-Arches.git: Figures; Tables; Scripts.

**Funding:** This research received no external funding.

**Data Availability Statement:** https://github.com/shkelqimsherifi/Computational-Form-Finding-and-Morphology-of-Arches.git .

**Conflicts of Interest:** The authors declare no conflicts of interest.

## Appendix A: Full Arch Parameter Scan Table, Base arch profiles for 3d, and three-dimensional shell surfaces

### *Appendix A.1*

**Table A1. Full classification matrix - one row per simulation record, reporting the discretization level (N), load type, load parameter(s), spring stiffness (k), geometric-fit outcome, and decisiveness. Rows flagged as shallow (depth-to-span ratio <0.15) or non-decisive (BIC gap <2 between the two leading candidates) should be interpreted with reduced confidence. For uniform and central-point loading, the signed load parameter is $g \in \{-0.1, -0.3, -0.5, -0.7\}$. For asymmetric loading, the signed load parameter pair is $(g_L, g_R) = (-0.1, -0.5)$, with one record for each of the nine unique $(N, k)$ combinations.**

| N | Load Type | Load parameter(s) | k | Span | Depth | Shallow | Best Fit | Decisive | Catenary R2 | Parabolic R2 | Elliptical R2 |
|---|---|---|---|---|---|---|---|---|---|---|---|
| 12 | asymmetric | -0.1,-0.5 | 10 | 9.9997 | 3.1985 | FALSE | parabolic | FALSE | 0.93928 | 0.94492 | 0.94492 |
| 12 | asymmetric | -0.1,-0.5 | 25 | 9.9996 | 2.2488 | FALSE | parabolic | FALSE | 0.94467 | 0.94782 | 0.94782 |
| 12 | asymmetric | -0.1,-0.5 | 50 | 9.9994 | 1.7516 | FALSE | parabolic | FALSE | 0.94754 | 0.94957 | 0.94956 |
| 24 | asymmetric | -0.1,-0.5 | 10 | 9.9997 | 5.8891 | FALSE | parabolic | TRUE | 0.92427 | 0.93883 | 0.93882 |
| 24 | asymmetric | -0.1,-0.5 | 25 | 9.9995 | 3.8108 | FALSE | parabolic | TRUE | 0.93166 | 0.93947 | 0.93946 |
| 24 | asymmetric | -0.1,-0.5 | 50 | 9.9994 | 2.8662 | FALSE | parabolic | TRUE | 0.93684 | 0.94184 | 0.94183 |
| 48 | asymmetric | -0.1,-0.5 | 10 | 9.9997 | 13.6743 | FALSE | parabolic | TRUE | 0.90363 | 0.94471 | 0.9447 |
| 48 | asymmetric | -0.1,-0.5 | 25 | 9.9995 | 7.5387 | FALSE | parabolic | TRUE | 0.91754 | 0.93827 | 0.93826 |
| 48 | asymmetric | -0.1,-0.5 | 50 | 9.9993 | 5.1927 | FALSE | parabolic | TRUE | 0.92369 | 0.93623 | 0.93623 |
| 12 | central point | -0.1 | 10 | 10 | 1.1599 | TRUE | parabolic | FALSE | 0.99996 | 0.99942 | 1 |
| 12 | central point | -0.3 | 10 | 9.9999 | 1.6969 | FALSE | parabolic | FALSE | 1 | 0.99978 | 1 |
| 12 | central point | -0.5 | 10 | 9.9999 | 2.0344 | FALSE | parabolic | FALSE | 1 | 0.9999 | 1 |
| 12 | central point | -0.7 | 10 | 9.9998 | 2.2982 | FALSE | parabolic | FALSE | 0.99943 | 0.99848 | 0.99998 |
| 12 | central point | -0.1 | 25 | 9.9999 | 0.8496 | TRUE | parabolic | FALSE | 0.99993 | 0.9993 | 1 |
| 12 | central point | -0.3 | 25 | 9.9999 | 1.2348 | TRUE | parabolic | FALSE | 0.99999 | 0.99966 | 1 |
| 12 | central point | -0.5 | 25 | 9.9998 | 1.4729 | TRUE | parabolic | FALSE | 0.9983 | 0.9979 | 0.99995 |
| 12 | central point | -0.7 | 25 | 9.9998 | 1.6564 | FALSE | parabolic | FALSE | 0.99977 | 0.99889 | 0.99999 |
| 12 | central point | -0.1 | 50 | 9.9999 | 0.6726 | TRUE | parabolic | FALSE | 0.99996 | 0.99942 | 1 |
| 12 | central point | -0.3 | 50 | 9.9998 | 0.9748 | TRUE | parabolic | FALSE | 0.99668 | 0.99755 | 0.99992 |
| 12 | central point | -0.5 | 50 | 9.9998 | 1.1602 | TRUE | parabolic | FALSE | 0.99951 | 0.99856 | 0.99998 |
| 12 | central point | -0.7 | 50 | 9.9997 | 1.3022 | TRUE | parabolic | FALSE | 0.9999 | 0.99919 | 1 |
| 24 | central point | -0.1 | 10 | 10 | 1.4727 | TRUE | parabolic | FALSE | 0.93344 | 0.93603 | 0.93602 |
| 24 | central point | -0.3 | 10 | 9.9999 | 2.1727 | FALSE | parabolic | TRUE | 0.93462 | 0.93603 | 0.93602 |
| 24 | central point | -0.5 | 10 | 9.9999 | 2.6223 | FALSE | parabolic | TRUE | 0.93514 | 0.93603 | 0.93602 |
| 24 | central point | -0.7 | 10 | 9.9999 | 2.9796 | FALSE | parabolic | TRUE | 0.93064 | 0.93603 | 0.93602 |
| 24 | central point | -0.1 | 25 | 10 | 1.0748 | TRUE | parabolic | FALSE | 0.9331 | 0.93603 | 0.93602 |
| 24 | central point | -0.3 | 25 | 9.9999 | 1.5693 | FALSE | parabolic | FALSE | 0.93418 | 0.93603 | 0.93602 |
| 24 | central point | -0.5 | 25 | 9.9999 | 1.8786 | FALSE | parabolic | FALSE | 0.92846 | 0.93603 | 0.93602 |
| 24 | central point | -0.7 | 25 | 9.9998 | 2.1192 | FALSE | parabolic | FALSE | 0.93192 | 0.93603 | 0.93602 |
| 24 | central point | -0.1 | 50 | 9.9999 | 0.8496 | TRUE | parabolic | FALSE | 0.93344 | 0.93603 | 0.93602 |
| 24 | central point | -0.3 | 50 | 9.9999 | 1.2348 | TRUE | parabolic | FALSE | 0.92656 | 0.93603 | 0.93602 |
| 24 | central point | -0.5 | 50 | 9.9998 | 1.4729 | TRUE | parabolic | FALSE | 0.93088 | 0.93603 | 0.93602 |
| 24 | central point | -0.7 | 50 | 9.9998 | 1.6564 | FALSE | parabolic | FALSE | 0.93279 | 0.93603 | 0.93602 |
| 48 | central point | -0.1 | 10 | 10 | 1.8785 | FALSE | parabolic | TRUE | 0.92427 | 0.93883 | 0.93882 |
| 48 | central point | -0.3 | 10 | 9.9999 | 2.809 | FALSE | parabolic | TRUE | 0.93166 | 0.93947 | 0.93946 |
| 48 | central point | -0.5 | 10 | 9.9999 | 3.4265 | FALSE | parabolic | TRUE | 0.93684 | 0.94184 | 0.94183 |
| 48 | central point | -0.7 | 10 | 9.9999 | 3.9296 | FALSE | parabolic | TRUE | 0.92427 | 0.93883 | 0.93882 |
| 48 | central point | -0.1 | 25 | 10 | 1.3632 | TRUE | parabolic | FALSE | 0.93166 | 0.93947 | 0.93946 |
| 48 | central point | -0.3 | 25 | 9.9999 | 2.0048 | FALSE | parabolic | TRUE | 0.93684 | 0.94184 | 0.94183 |
| 48 | central point | -0.5 | 25 | 9.9999 | 2.4137 | FALSE | parabolic | TRUE | 0.92427 | 0.93883 | 0.93882 |
| 48 | central point | -0.7 | 25 | 9.9999 | 2.7366 | FALSE | parabolic | TRUE | 0.93166 | 0.93947 | 0.93946 |
| 48 | central point | -0.1 | 50 | 10 | 1.0748 | TRUE | parabolic | FALSE | 0.93684 | 0.94184 | 0.94183 |
| 48 | central point | -0.3 | 50 | 9.9999 | 1.5693 | FALSE | parabolic | TRUE | 0.92427 | 0.93883 | 0.93882 |
| 48 | central point | -0.5 | 50 | 9.9999 | 1.8786 | FALSE | parabolic | TRUE | 0.93166 | 0.93947 | 0.93946 |
| 48 | central point | -0.7 | 50 | 9.9998 | 2.1192 | FALSE | parabolic | TRUE | 0.93684 | 0.94184 | 0.94183 |
| 12 | uniform | -0.1 | 10 | 9.9999 | 1.9743 | FALSE | elliptical | TRUE | 0.99898 | 0.99818 | 0.99997 |
| 12 | uniform | -0.3 | 10 | 9.9997 | 2.993 | FALSE | elliptical | TRUE | 0.99987 | 0.99912 | 0.99999 |
| 12 | uniform | -0.5 | 10 | 9.9996 | 3.6981 | FALSE | elliptical | TRUE | 0.99998 | 0.99955 | 1 |
| 12 | uniform | -0.7 | 10 | 9.9996 | 4.2927 | FALSE | elliptical | TRUE | 0.9915 | 0.99721 | 0.99984 |
| 12 | uniform | -0.1 | 25 | 9.9998 | 1.4265 | TRUE | elliptical | TRUE | 0.9985 | 0.99797 | 0.99995 |
| 12 | uniform | -0.3 | 25 | 9.9996 | 2.1102 | FALSE | elliptical | TRUE | 0.99967 | 0.99875 | 0.99999 |
| 12 | uniform | -0.5 | 25 | 9.9994 | 2.5547 | FALSE | elliptical | TRUE | -1.00E-05 | 0.99729 | 0.99978 |
| 12 | uniform | -0.7 | 25 | 9.9993 | 2.9121 | FALSE | elliptical | TRUE | 0.99585 | 0.99745 | 0.9999 |
| 12 | uniform | -0.1 | 50 | 9.9997 | 1.1231 | TRUE | elliptical | TRUE | 0.99898 | 0.99818 | 0.99997 |
| 12 | uniform | -0.3 | 50 | 9.9995 | 1.6448 | FALSE | elliptical | TRUE | 0 | 0.99756 | 0.99977 |
| 12 | uniform | -0.5 | 50 | 9.9993 | 1.9747 | FALSE | elliptical | TRUE | 0.99243 | 0.99724 | 0.99985 |
| 12 | uniform | -0.7 | 50 | 9.9991 | 2.2339 | FALSE | elliptical | TRUE | 0.99793 | 0.9978 | 0.99994 |
| 24 | uniform | -0.1 | 10 | 9.9998 | 3.3588 | FALSE | elliptical | TRUE | 0.93298 | 0.93711 | 0.9371 |
| 24 | uniform | -0.3 | 10 | 9.9997 | 5.5578 | FALSE | elliptical | TRUE | 0.93487 | 0.93711 | 0.9371 |
| 24 | uniform | -0.5 | 10 | 9.9996 | 7.3365 | FALSE | elliptical | TRUE | 0.9357 | 0.93711 | 0.9371 |
| 24 | uniform | -0.7 | 10 | 9.9996 | 8.9834 | FALSE | elliptical | TRUE | 0.92851 | 0.93711 | 0.9371 |
| 24 | uniform | -0.1 | 25 | 9.9998 | 2.3433 | FALSE | elliptical | TRUE | 0.93244 | 0.93711 | 0.9371 |
| 24 | uniform | -0.3 | 25 | 9.9995 | 3.627 | FALSE | elliptical | TRUE | 0.93417 | 0.93711 | 0.93711 |
| 24 | uniform | -0.5 | 25 | 9.9994 | 4.5574 | FALSE | elliptical | TRUE | 0.92502 | 0.93711 | 0.9371 |
| 24 | uniform | -0.7 | 25 | 9.9993 | 5.3666 | FALSE | elliptical | TRUE | 0.93055 | 0.93711 | 0.93711 |
| 24 | uniform | -0.1 | 50 | 9.9997 | 1.8186 | FALSE | elliptical | TRUE | 0.93298 | 0.93711 | 0.9371 |
| 24 | uniform | -0.3 | 50 | 9.9994 | 2.7358 | FALSE | elliptical | TRUE | 0.92197 | 0.93711 | 0.9371 |
| 24 | uniform | -0.5 | 50 | 9.9992 | 3.359 | FALSE | elliptical | TRUE | 0.9289 | 0.93711 | 0.9371 |
| 24 | uniform | -0.7 | 50 | 9.999 | 3.8774 | FALSE | elliptical | TRUE | 0.93194 | 0.93711 | 0.9371 |
| 48 | uniform | -0.1 | 10 | 9.9998 | 6.4682 | FALSE | elliptical | TRUE | 0.90363 | 0.94471 | 0.9447 |
| 48 | uniform | -0.3 | 10 | 9.9998 | 12.8705 | FALSE | elliptical | TRUE | 0.91754 | 0.93827 | 0.93826 |
| 48 | uniform | -0.5 | 10 | 9.9997 | 18.856 | FALSE | elliptical | TRUE | 0.92369 | 0.93623 | 0.93623 |
| 48 | uniform | -0.7 | 10 | 9.9997 | 24.7366 | FALSE | elliptical | TRUE | 0.90363 | 0.94471 | 0.9447 |
| 48 | uniform | -0.1 | 25 | 9.9997 | 4.1119 | FALSE | elliptical | TRUE | 0.91754 | 0.93827 | 0.93826 |
| 48 | uniform | -0.3 | 25 | 9.9996 | 7.1628 | FALSE | elliptical | TRUE | 0.92369 | 0.93623 | 0.93623 |
| 48 | uniform | -0.5 | 25 | 9.9995 | 9.7758 | FALSE | elliptical | TRUE | 0.90363 | 0.94471 | 0.9447 |
| 48 | uniform | -0.7 | 25 | 9.9994 | 12.2601 | FALSE | elliptical | TRUE | 0.91754 | 0.93827 | 0.93826 |
| 48 | uniform | -0.1 | 50 | 9.9996 | 3.0644 | FALSE | elliptical | TRUE | 0.92369 | 0.93623 | 0.93623 |
| 48 | uniform | -0.3 | 50 | 9.9994 | 4.9697 | FALSE | elliptical | TRUE | 0.90363 | 0.94471 | 0.9447 |
| 48 | uniform | -0.5 | 50 | 9.9992 | 6.4683 | FALSE | elliptical | TRUE | 0.91754 | 0.93827 | 0.93826 |
| 48 | uniform | -0.7 | 50 | 9.9991 | 7.836 | FALSE | elliptical | TRUE | 0.92369 | 0.93623 | 0.93623 |

**Note**: For asymmetric cases, the reported load parameter is the fixed signed two-level distribution $(g_L, g_R) = (-0.1, -0.5)$. For uniform and central-point cases, the reported load parameter is the signed scalar $g$.

## *Appendix A.2*

Table A2 illustrates the base arch profiles used for 3D form generation, paired with their revolved counterparts at the discretization levels N=10, 20, 30. The uniform load case produces a smooth, symmetric arch profile that, upon revolution, generates a shallow, evenly curved bowl surface. The central-point case yields a sharply kinked, V-shaped profile with a distinct discontinuity at the crown, translating into a shallow conical dish with a pronounced apex ridge. The asymmetric case produces a deeper, off-center curve with unequal spans on either side of the low point, resulting in a revolved surface with a visibly skewed profile. Across these illustrative cases, increasing N increases the point density used to represent the profile and the resulting revolved surface.

Appendix A.2 presents supplementary visualization cases generated under a separate parameter set and is not part of the 81-run statistical classification experiment reported in Sections 4-6. These illustrative cases use $N \in \{10,20,30\}$, $k \in \{1,10,50\}$, and signed load parameters $g \in \{-0.1, -0.5, -0.7, -1.0\}$. They are provided solely to illustrate profile and revolved-surface morphology. These supplementary parameter combinations are separate from the parameter combinations used in the primary 81-run experiment and should not be interpreted as additional classification records. For the asymmetric load type, the two half-span load amplitudes are prescribed independently in the load-control block as $(g_L, g_R) = (-0.1, -0.5)$.

**Table A2. Two-dimensional arch profiles and corresponding revolved 3D forms (360° about the vertical axis) under uniform, central-point, and asymmetric load configurations, for increasing discretization density (N=10,20,30; g=-0.1,-0.5,-0.7,-1.0; k=1,10,50; $l_0$=1.0).**

| Parameter Set | Uniform | Central Point | Asymmetric |
|---|---|---|---|
| $g=-0.1$, $k=10$, $(l_0)=1.0$, $N=10$ | 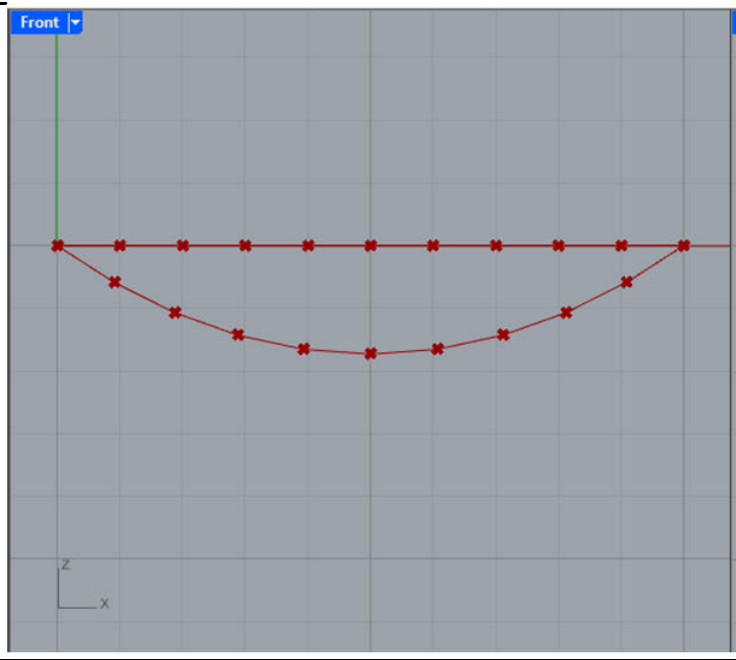  | 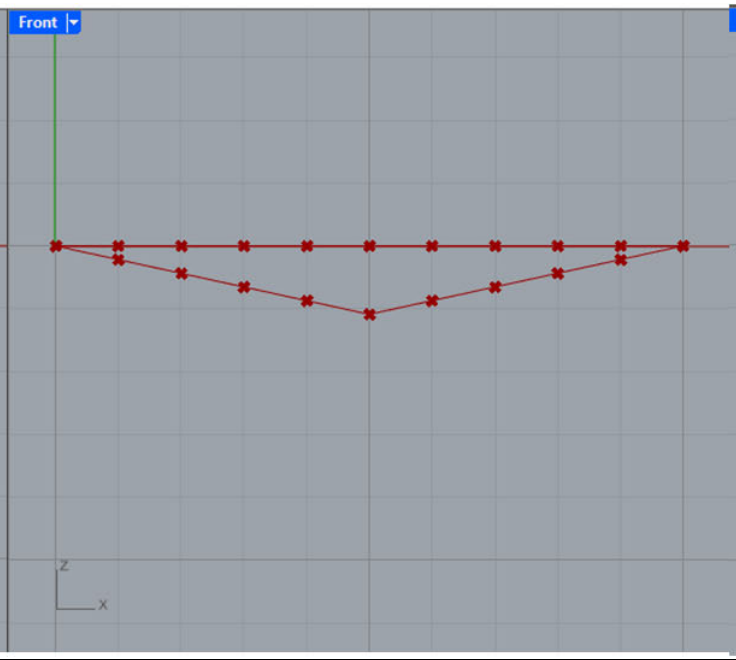  | 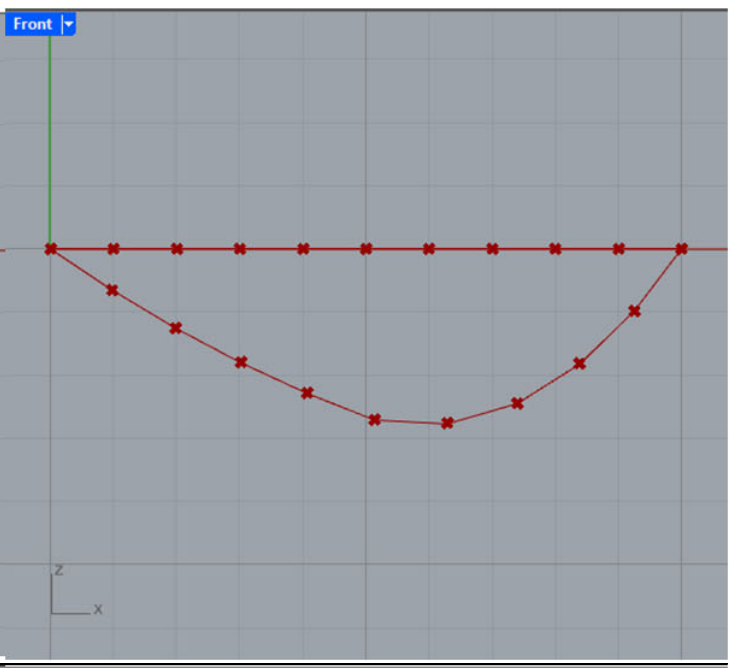  |
| $g=-0.1$, $k=10$, $(l_0)=1.0$, $N=10$ | 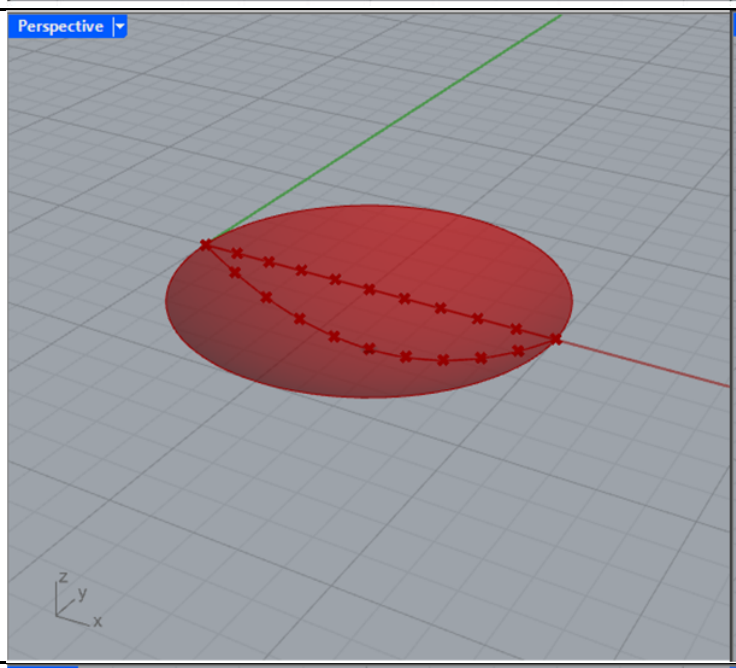  | 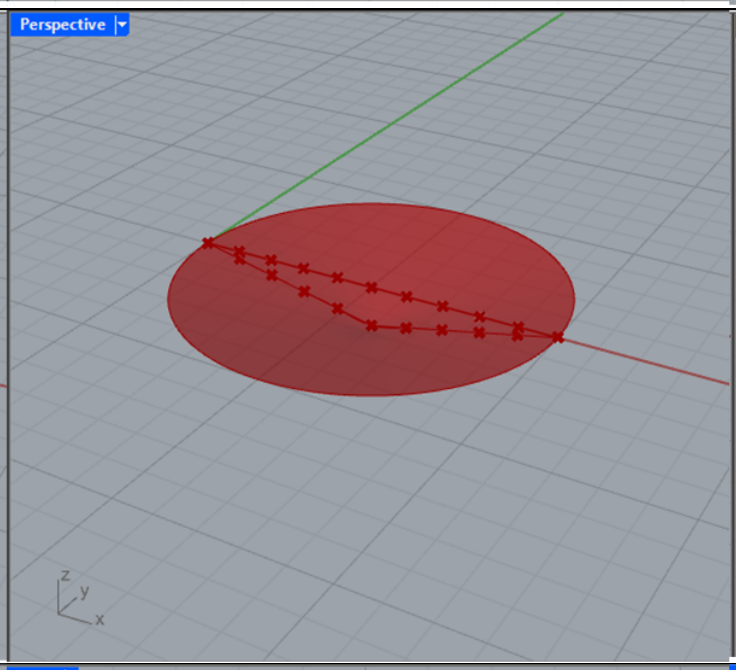  | 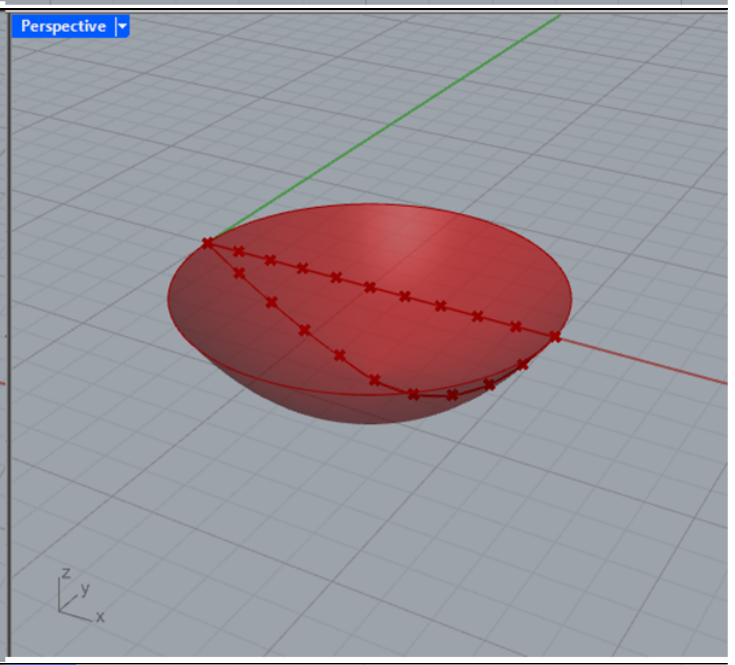  |
| $g=-0.1$, $k=10$, $(l_0)=1.0$, $N=20$ | 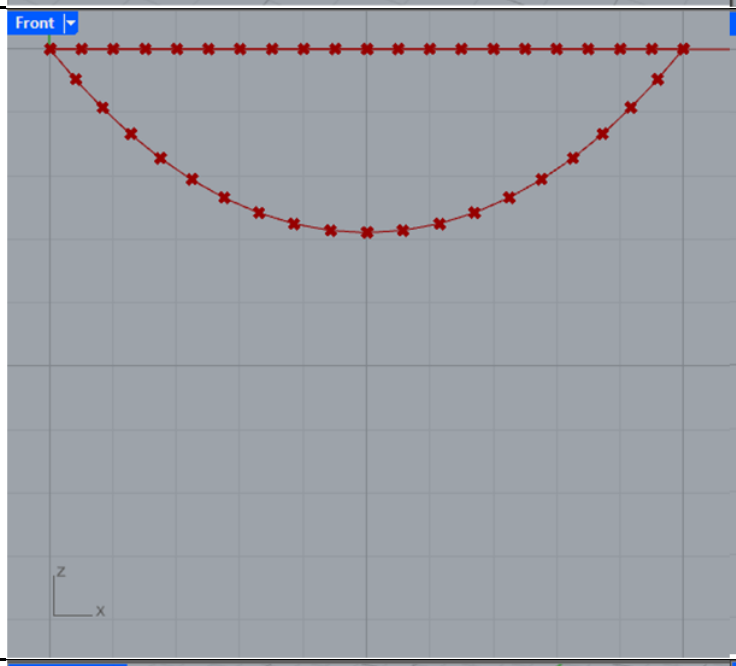  | 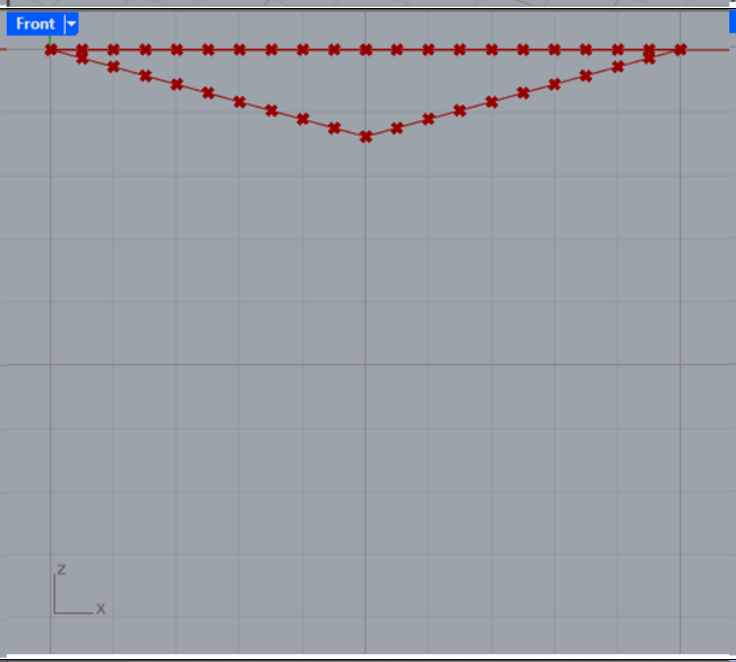  | 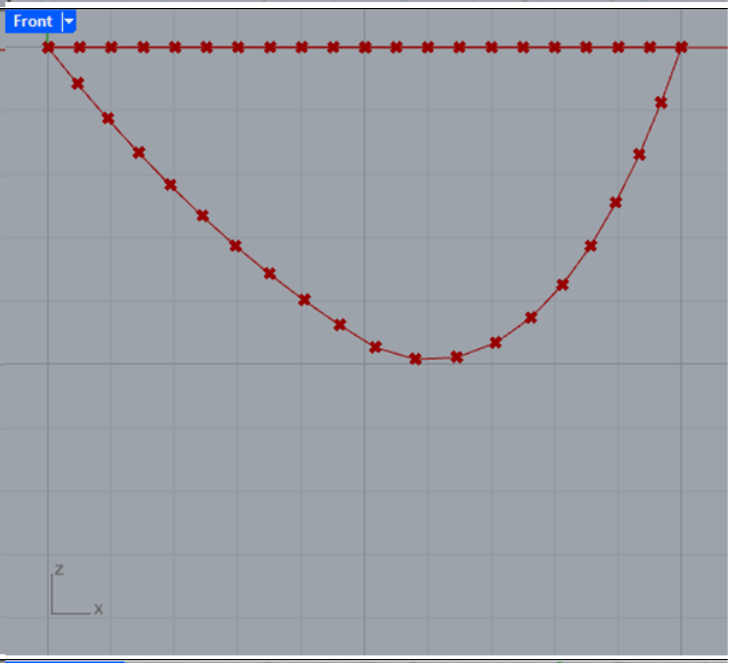  |
| $g=-0.1$, $k=10$, $(l_0)=1.0$, $N=20$ | 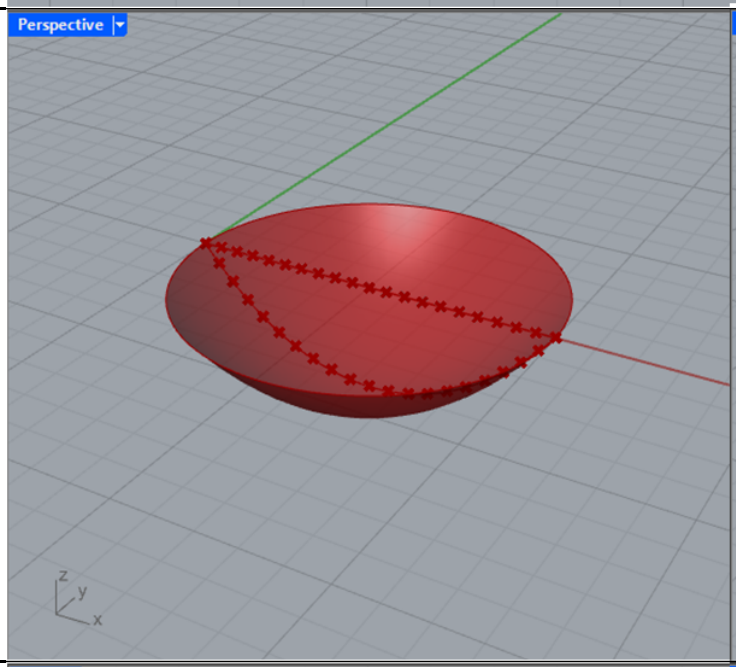  | 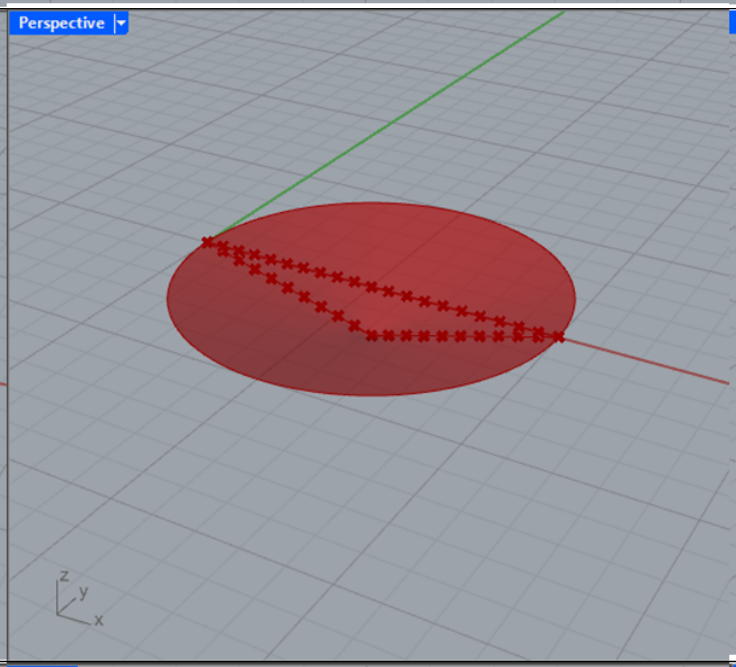  | 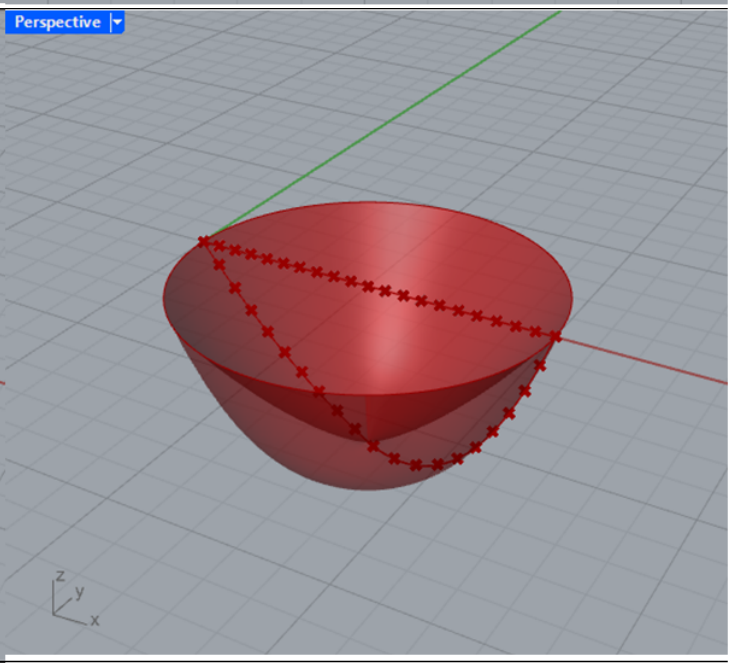  |
| $g=-0.1$, $k=10$, $(l_0)=1.0$, $N=30$ | 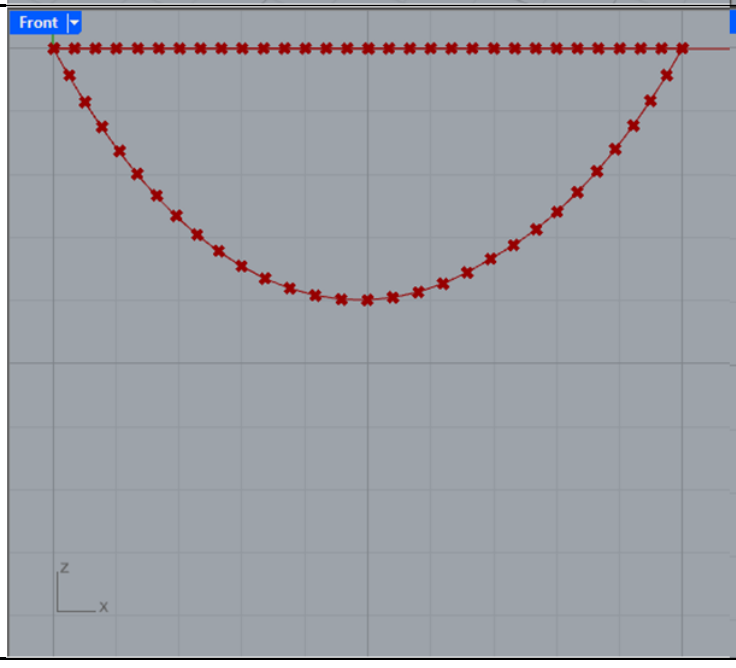  | 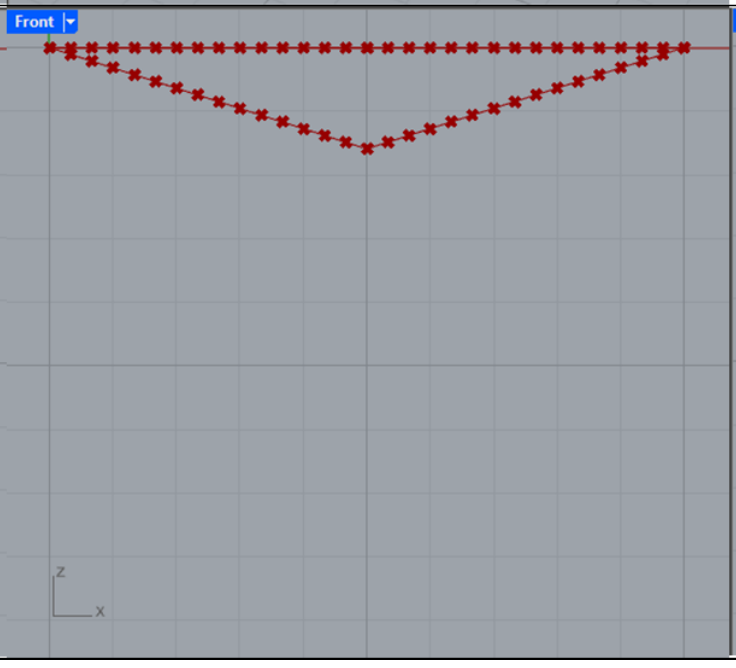  | 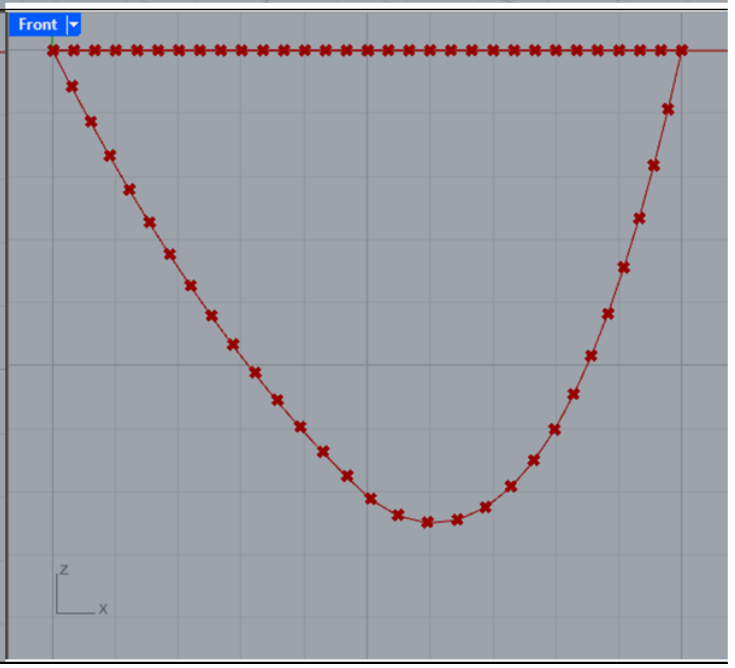  |
| $g=-0.1$, $k=10$, $(l_0)=1.0$, $N=30$ | 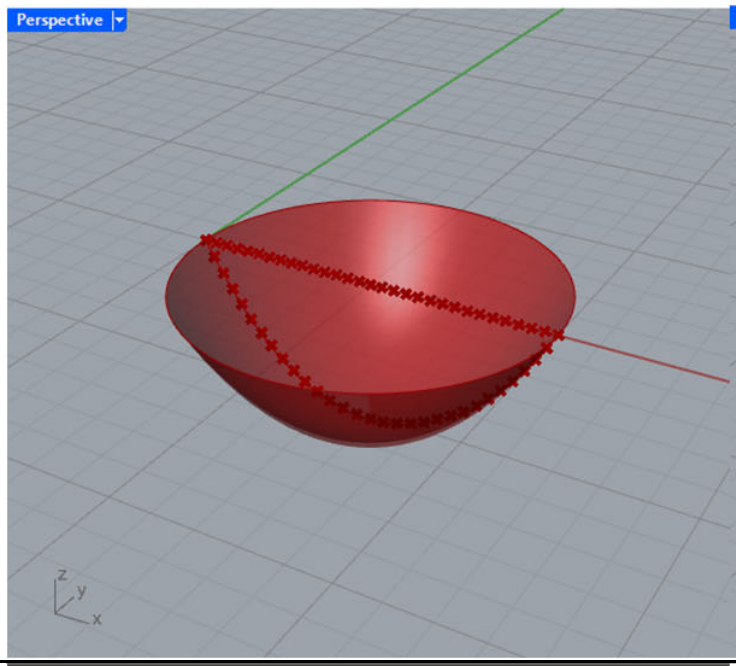  | 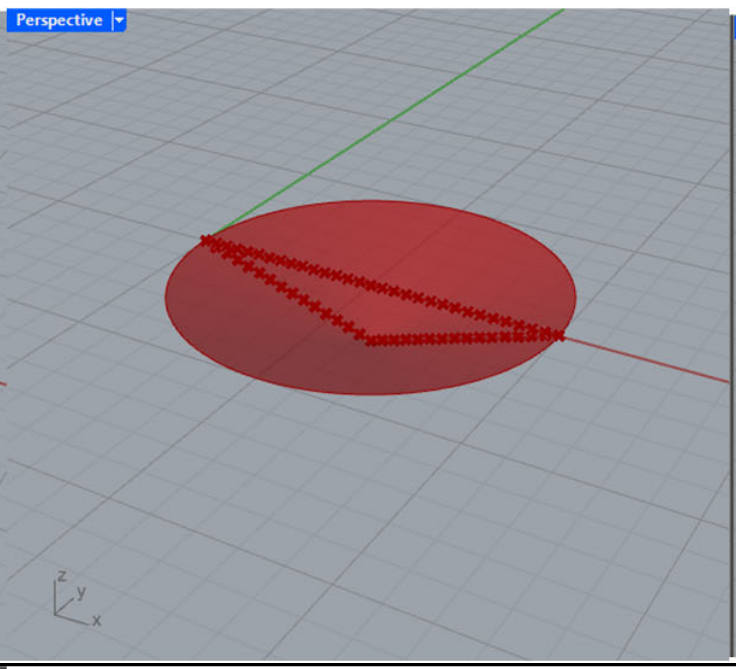  | 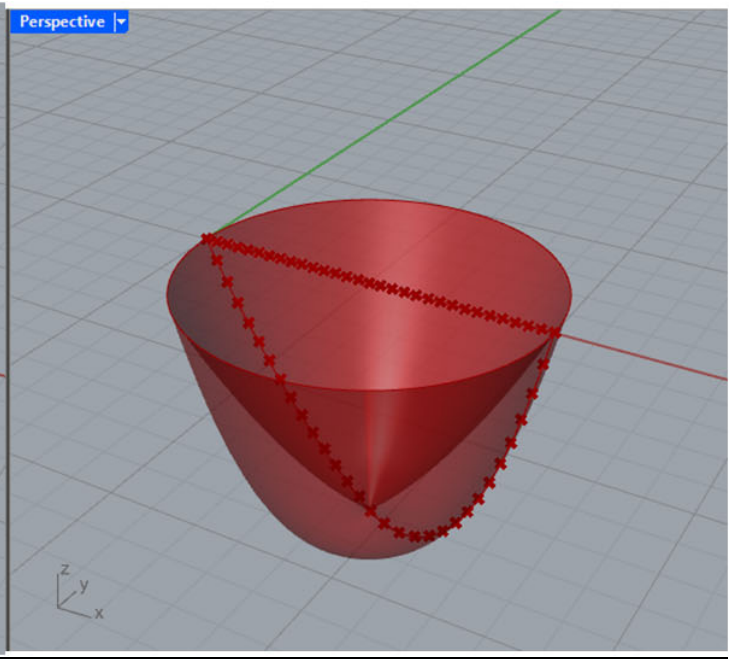  |
| $g=-0.5$, $k=10$, $(l_0)=1.0$, $N=10$ | 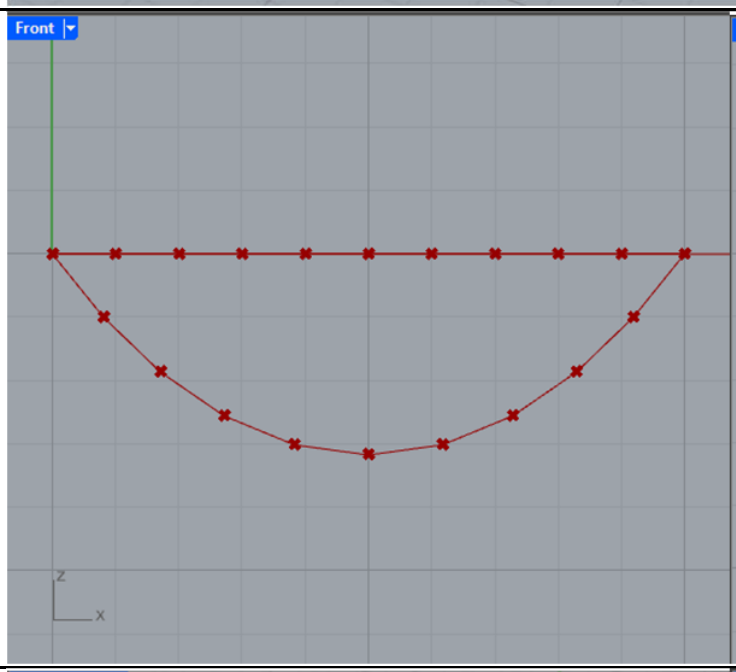  | 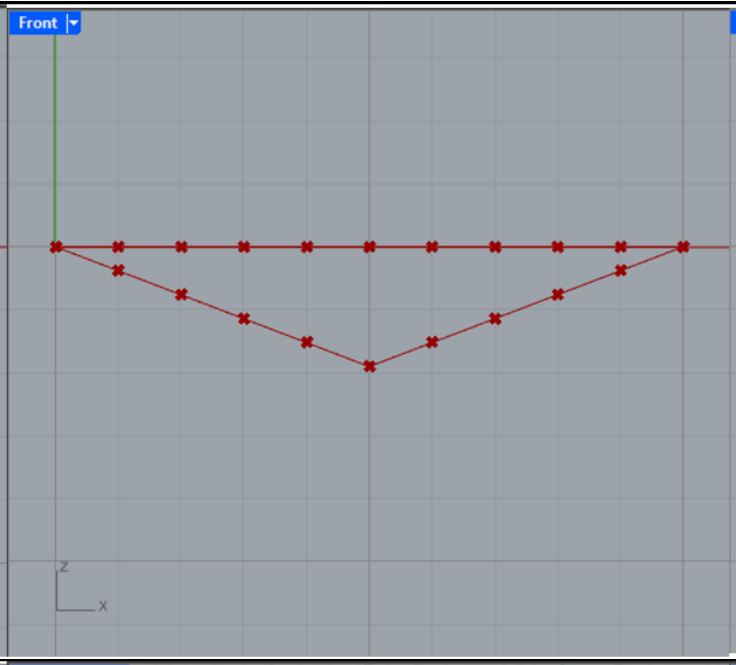  | 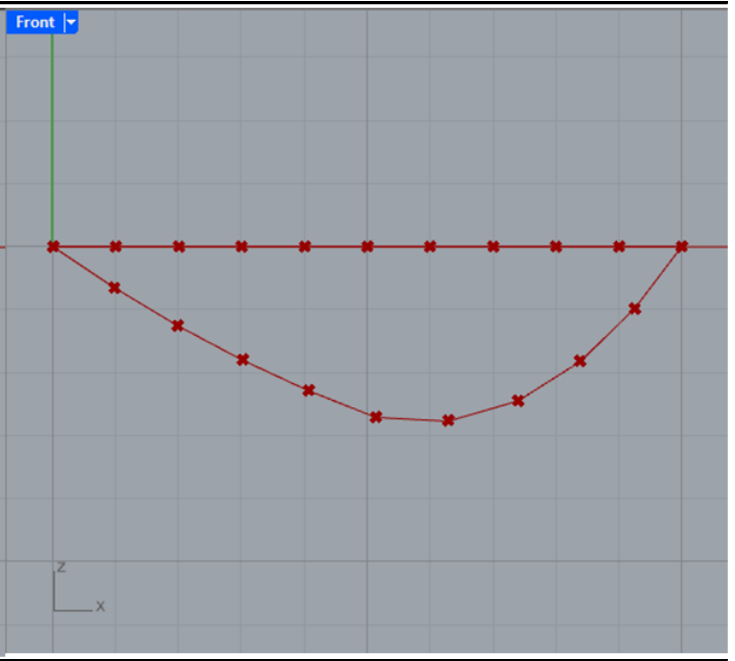  |
| $g=-0.5$, $k=10$, $(l_0)=1.0$, $N=10$ | 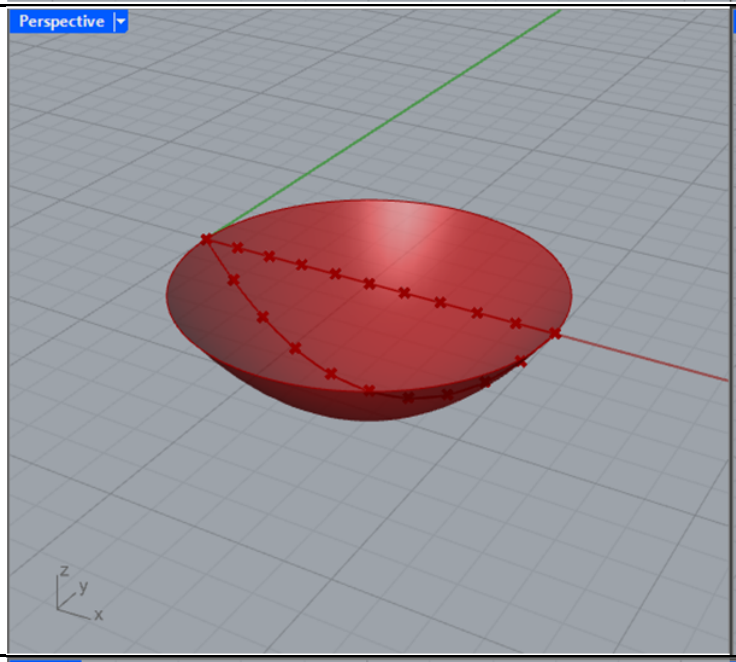  | 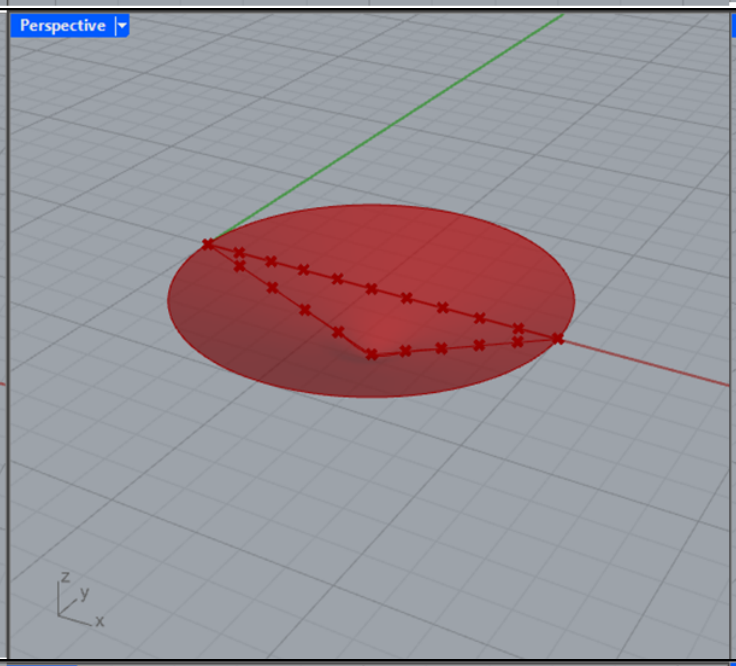  | 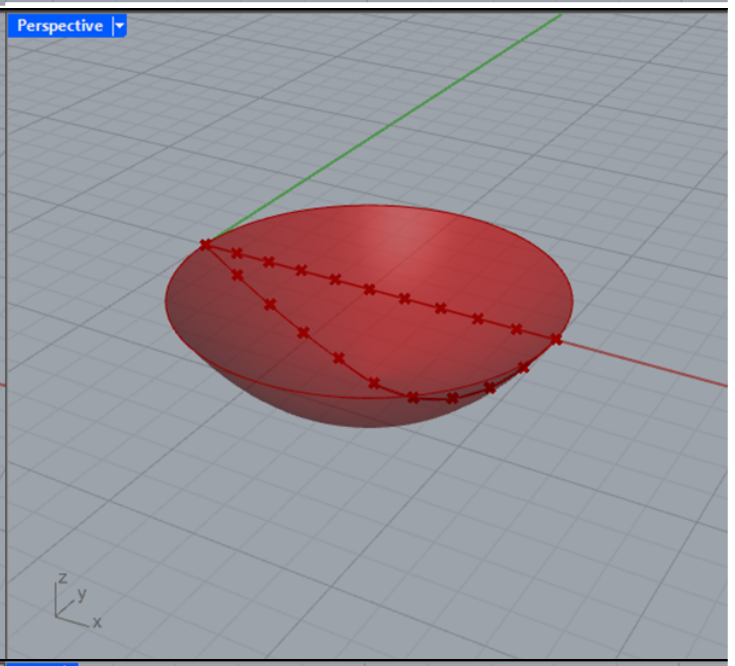  |
| $g=-0.5$, $k=10$, $(l_0)=1.0$, $N=20$ | 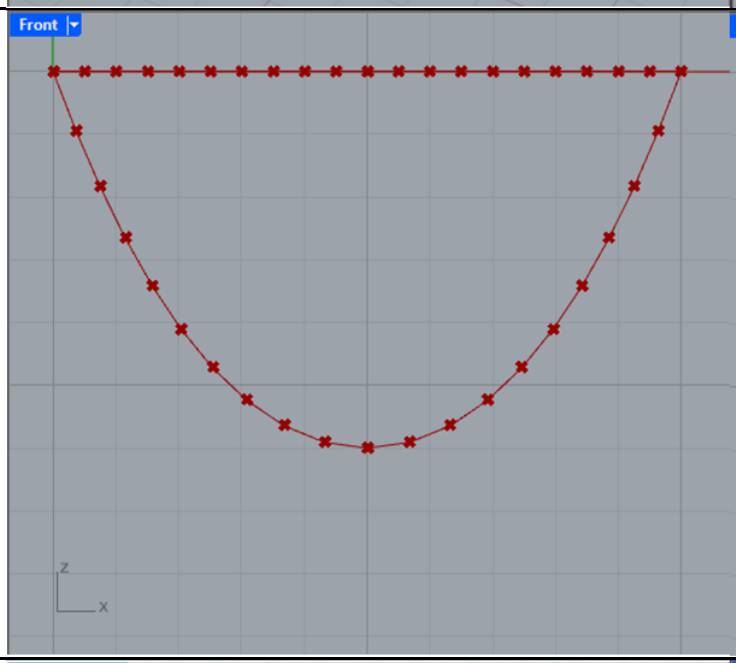  | 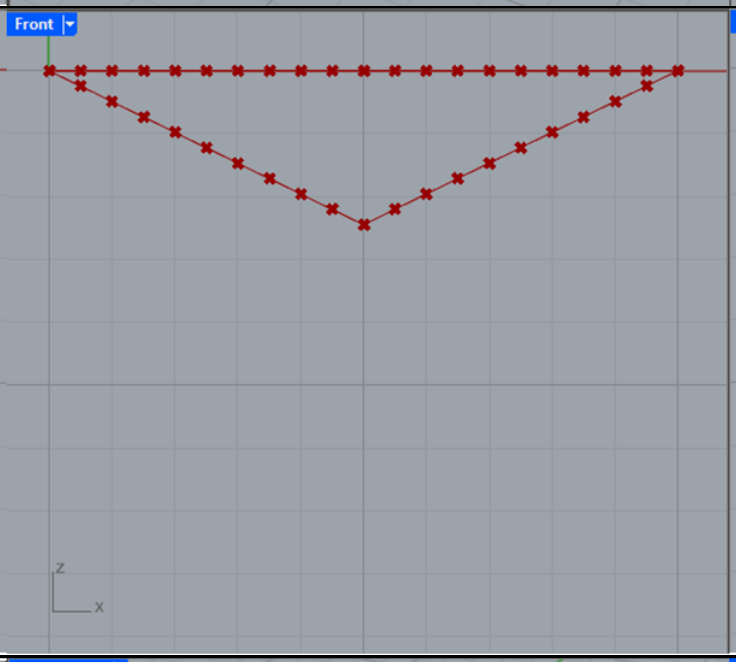  | 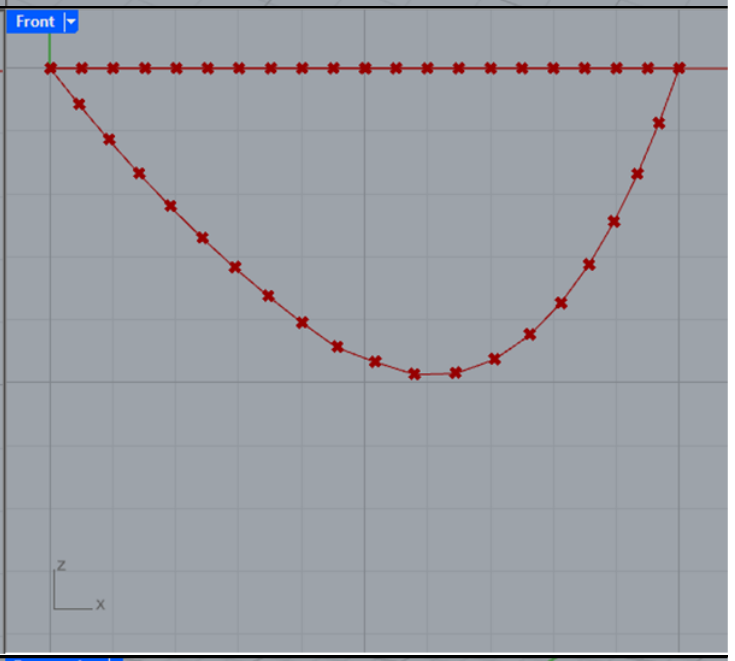  |
| $g=-0.5$, $k=10$, $(l_0)=1.0$, $N=20$ | 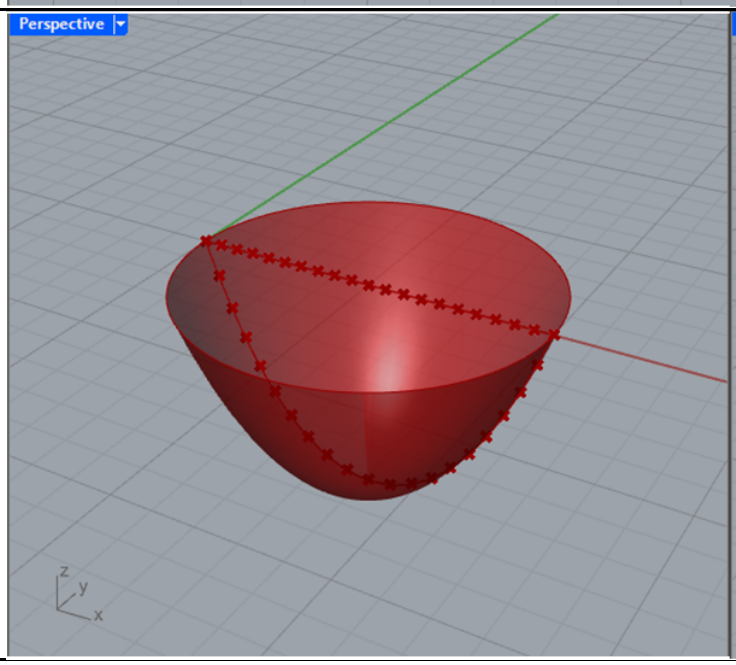  | 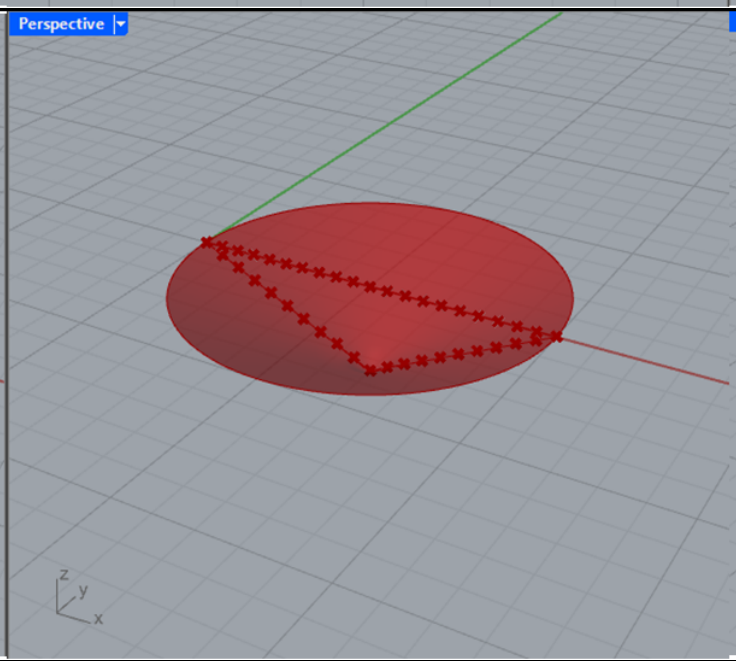  | 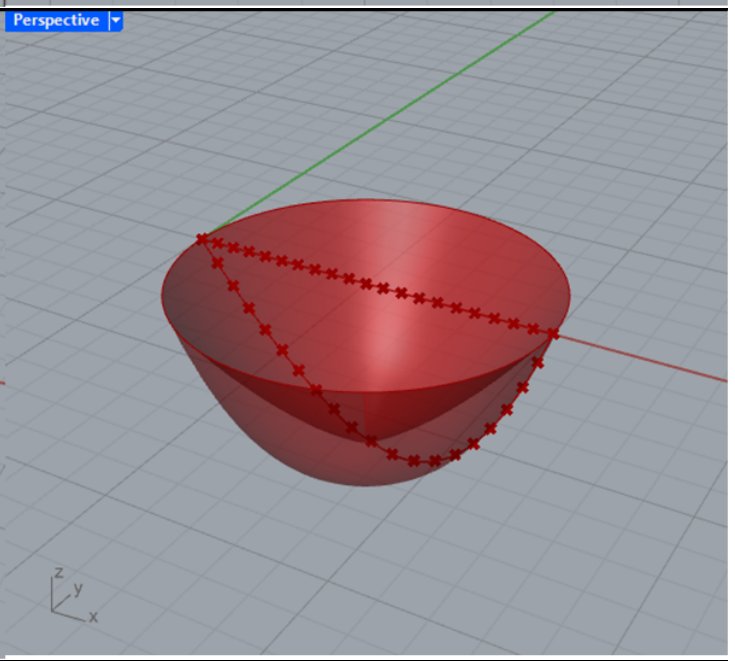  |
| g=-0.5, k=10, $(l_0)$=1.0, N=30 | 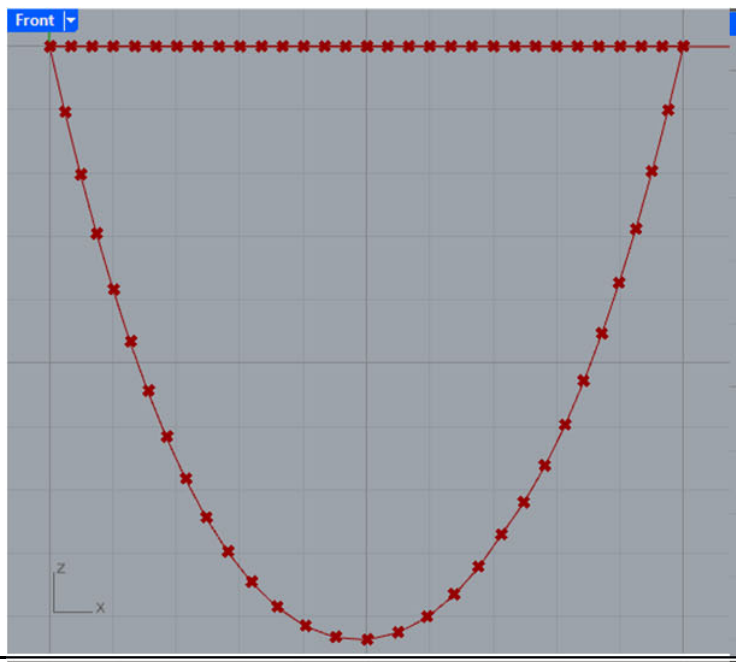  | 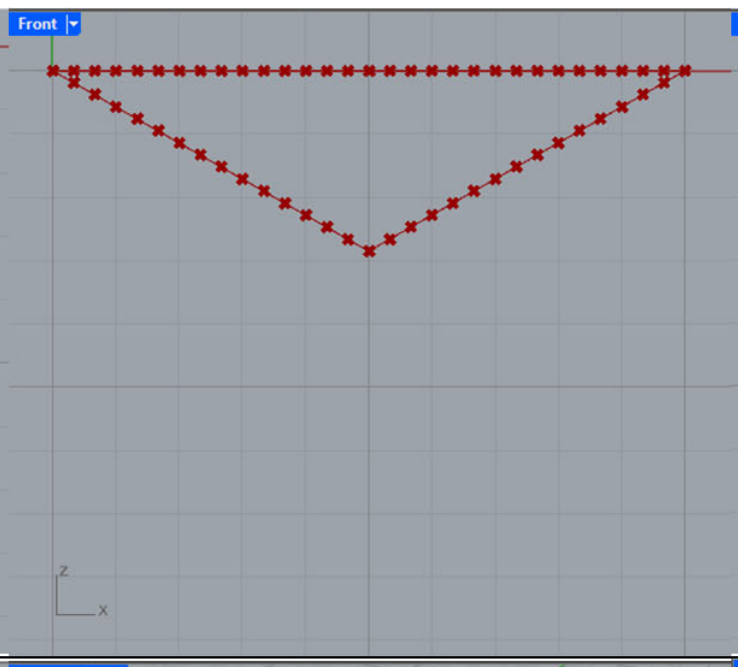  | 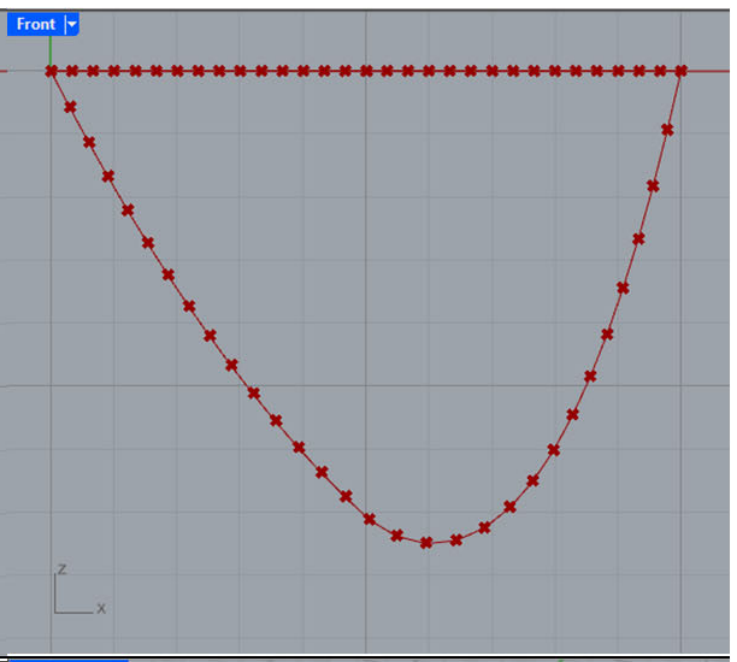  |
| g=-0.5, k=10, $(l_0)$=1.0, N=30 | 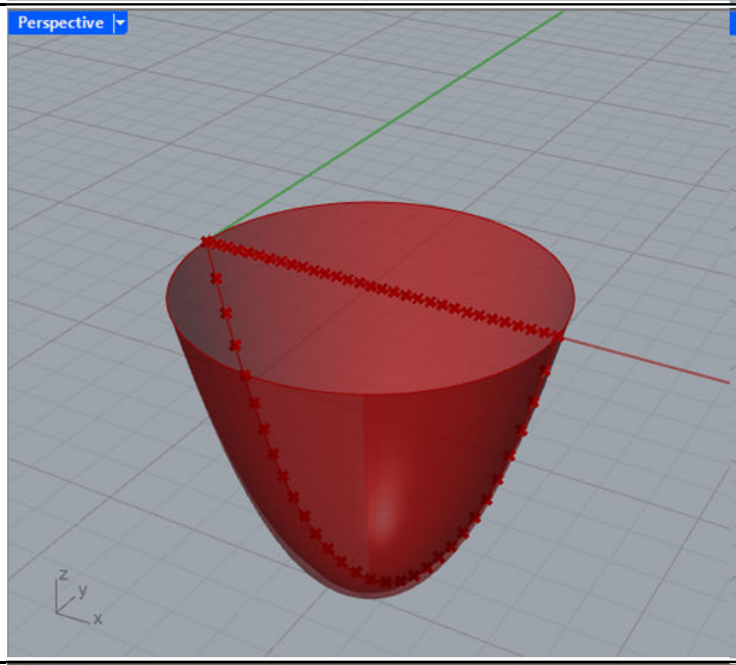  | 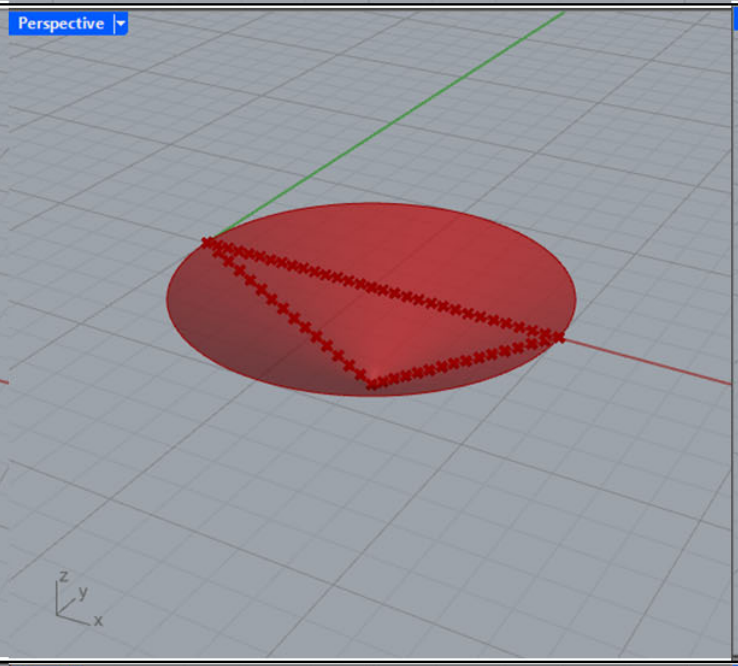  | 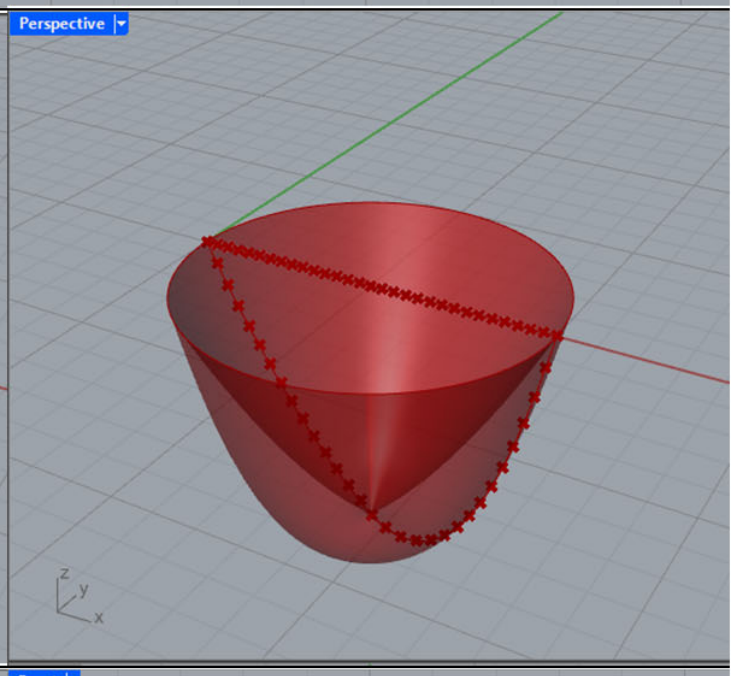  |
| g=-1.0, k=10, $(l_0)$=1.0, N=10 | 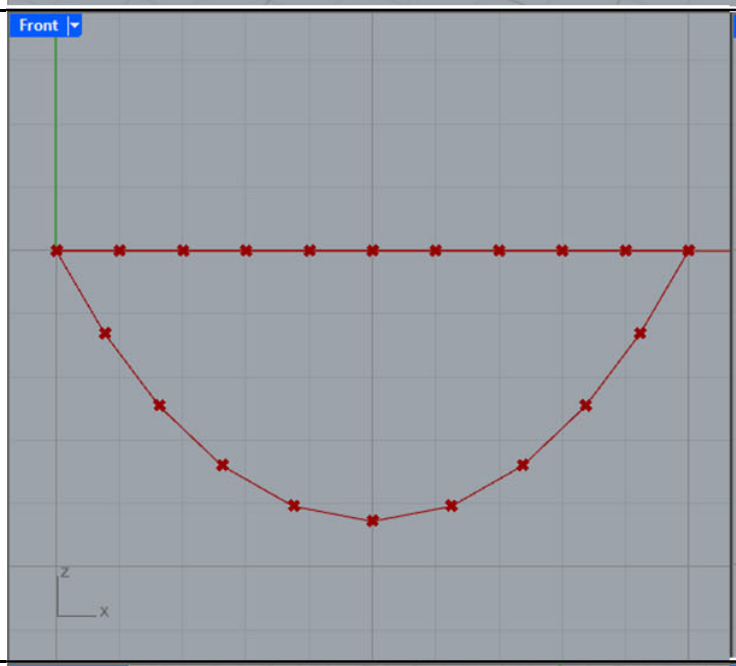  | 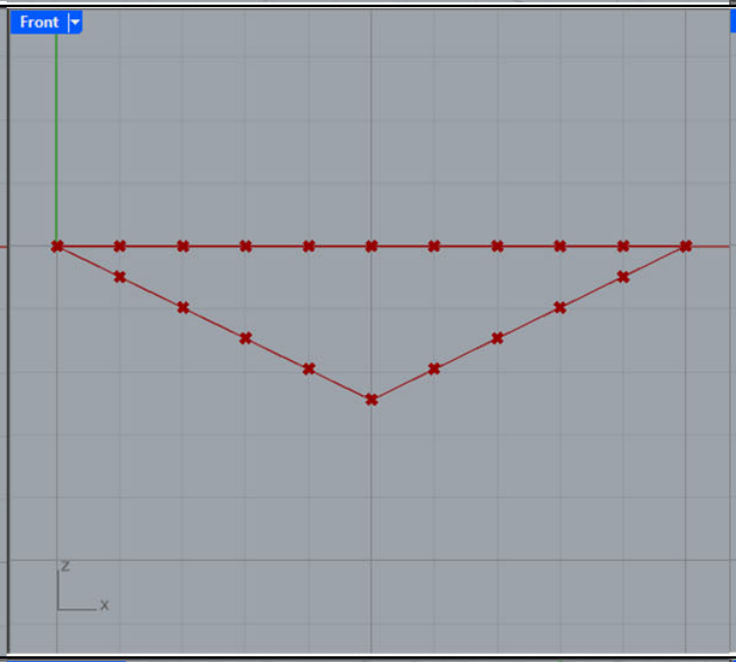  | 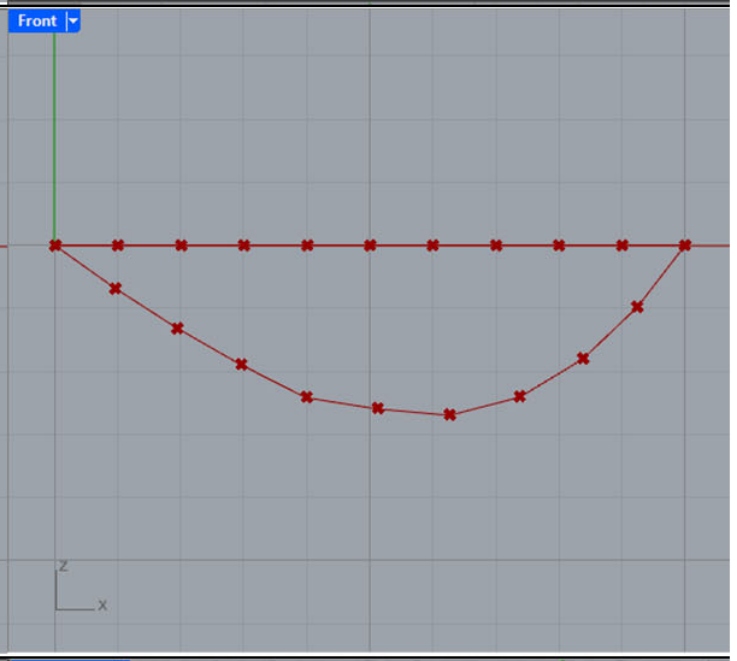  |
| g=-1.0, k=10, $(l_0)$=1.0, N=10 | 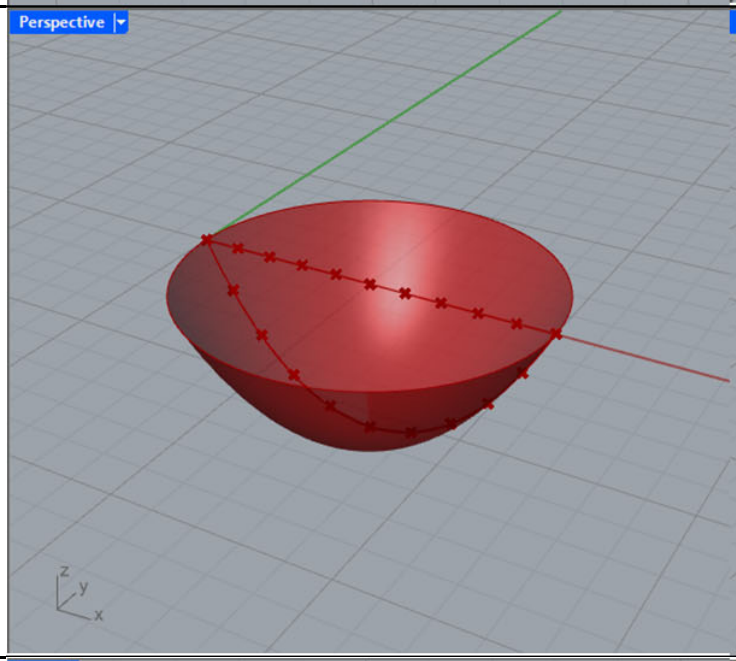  | 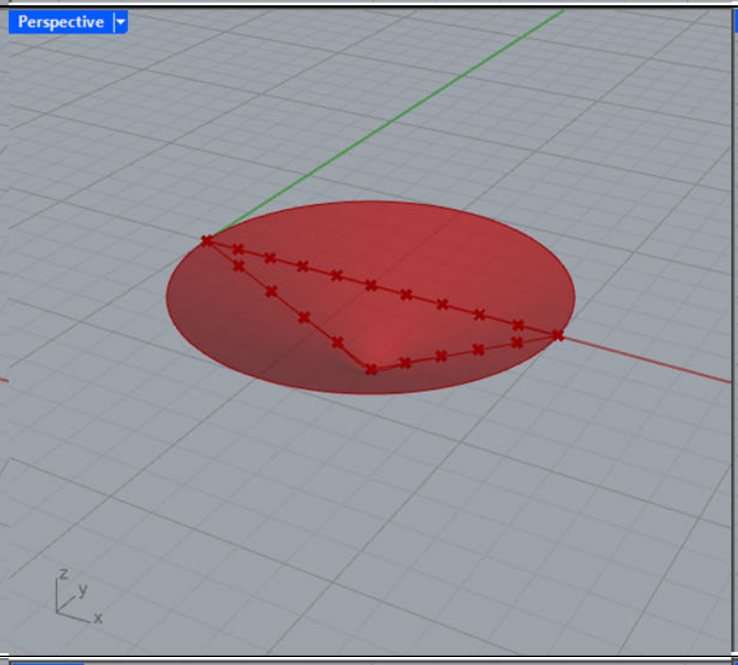  | 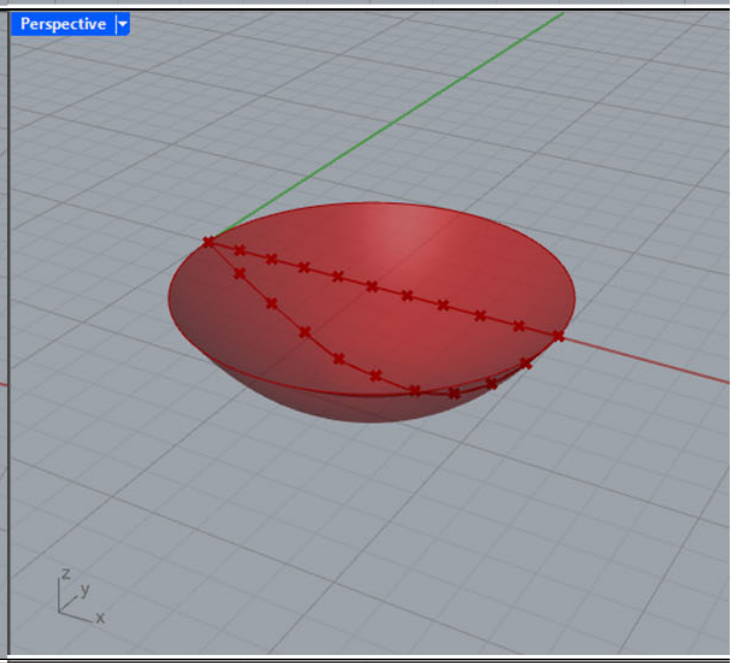  |
| g=-1.0, k=10, $(l_0)$=1.0, N=20 | 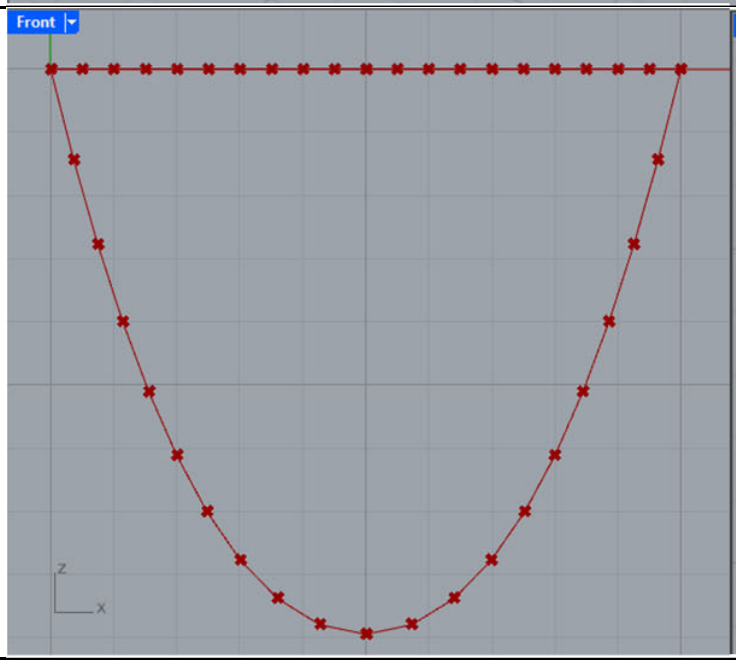  | 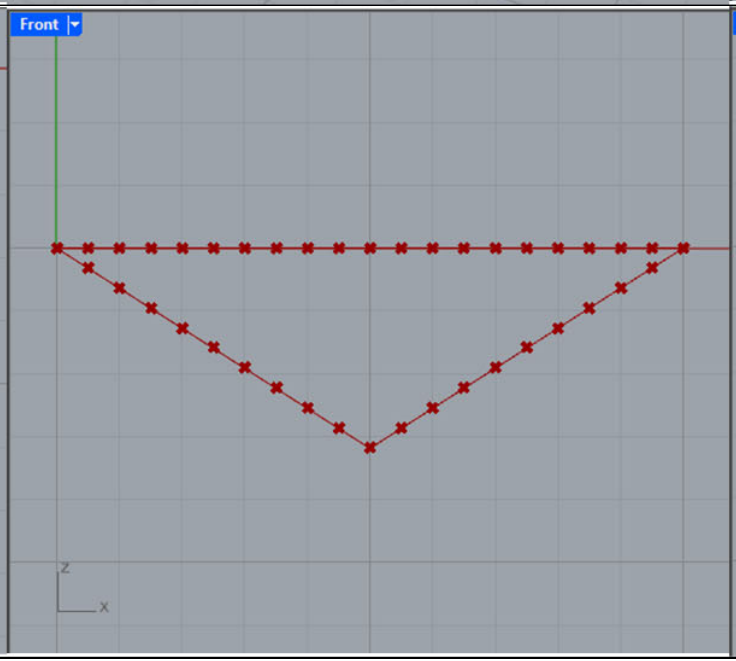  | 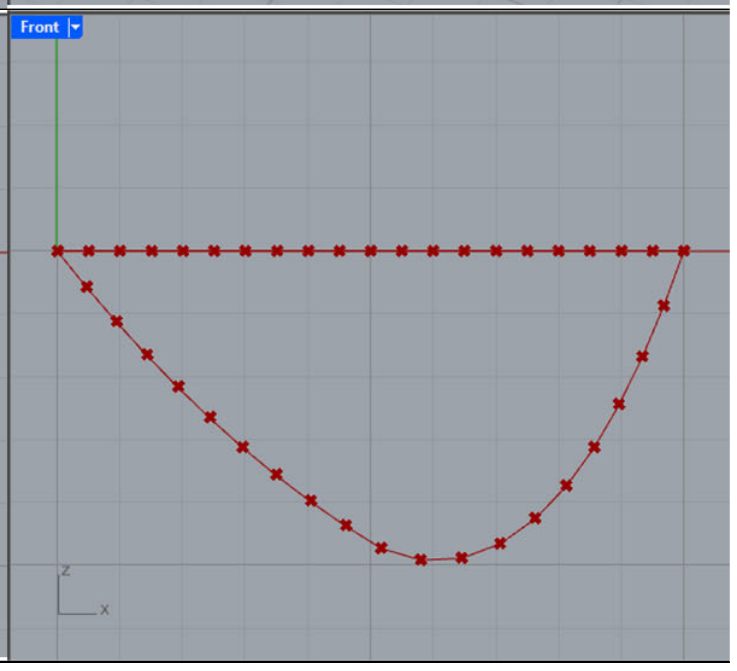  |
| g=-1.0, k=10, $(l_0)$=1.0, N=20 | 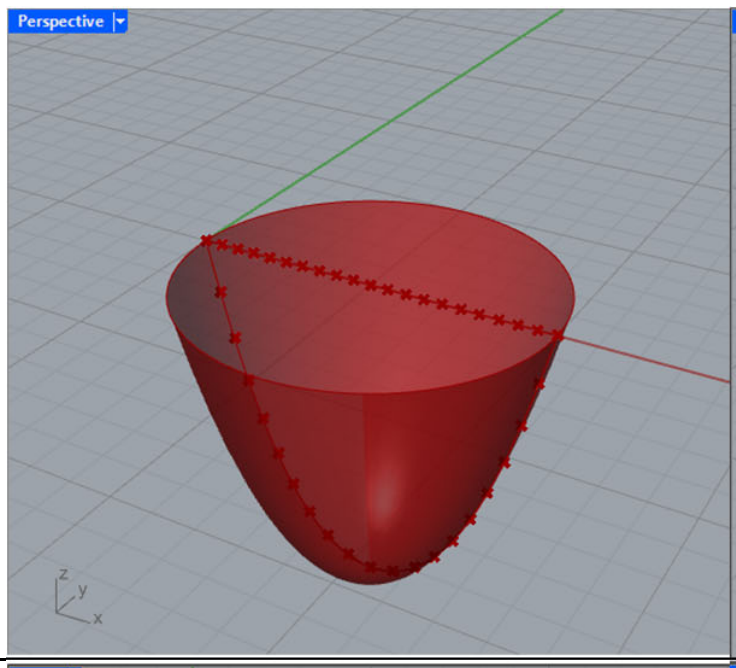  | 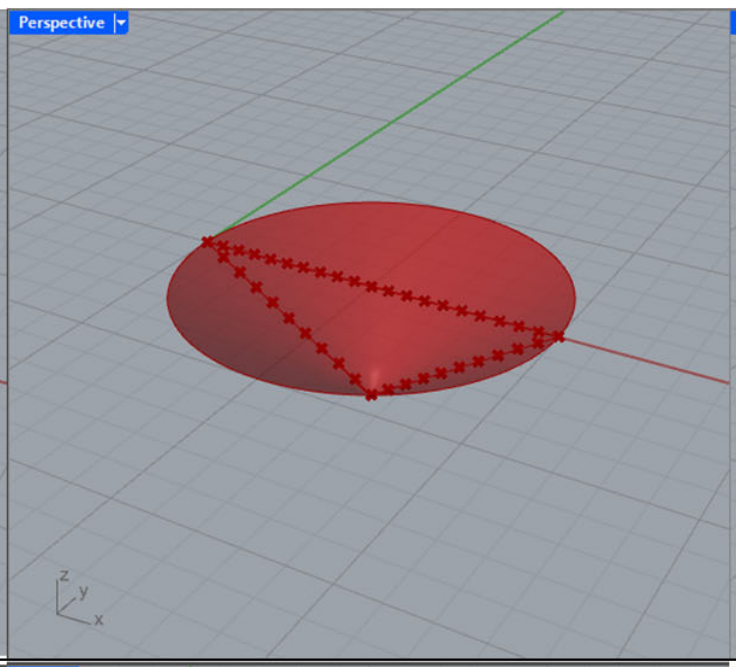  | 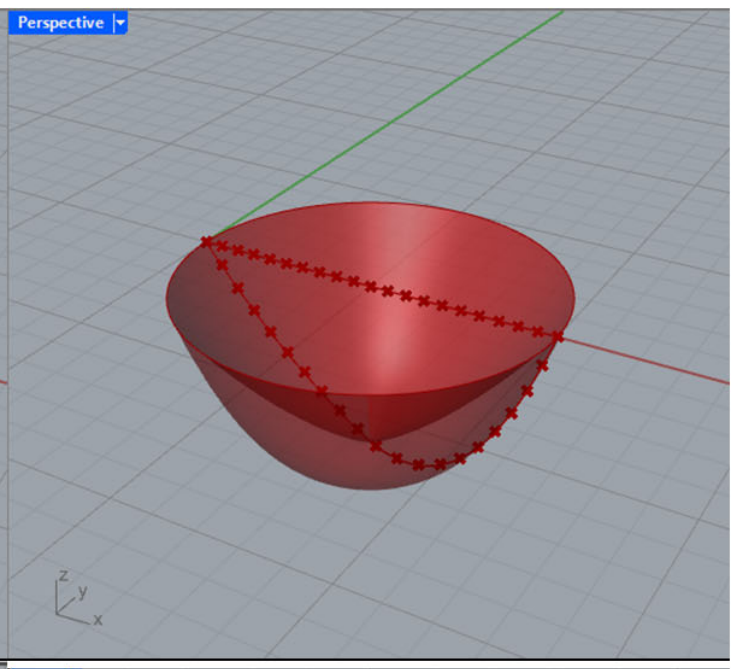  |
| g=-1.0, k=10, $(l_0)$=1.0, N=30 | 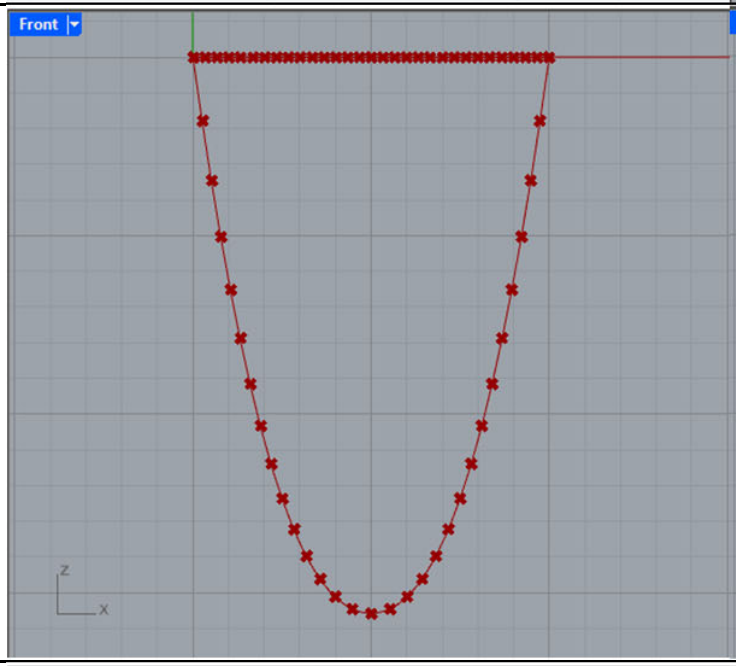  | 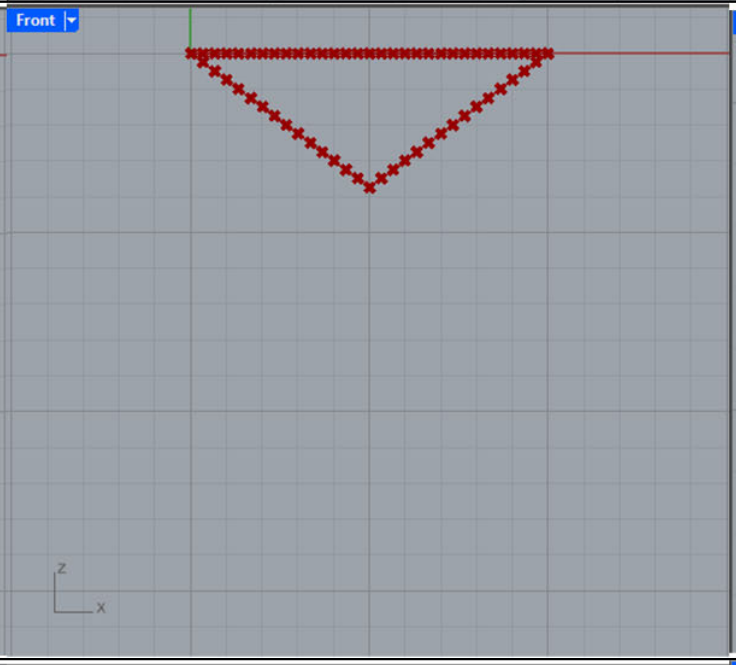  | 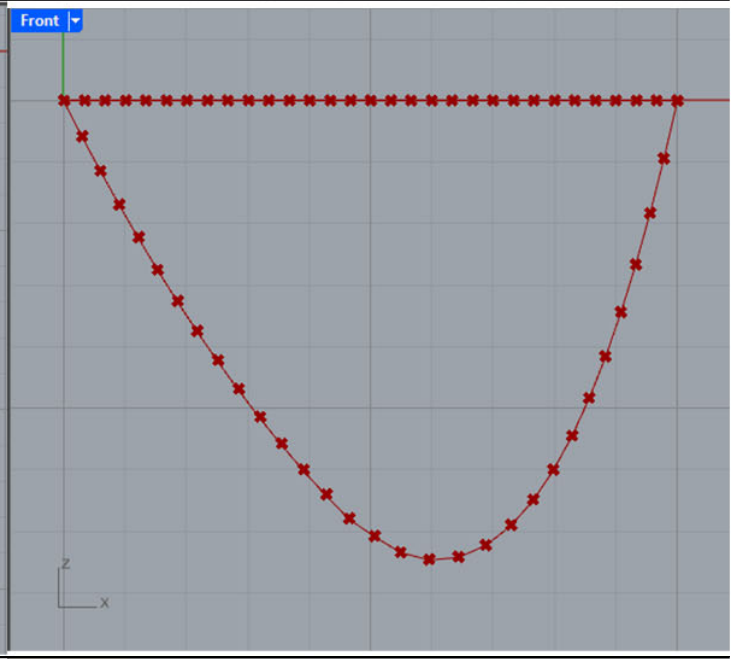  |
| g=-1.0, k=10, $(l_0)$=1.0, N=30 | 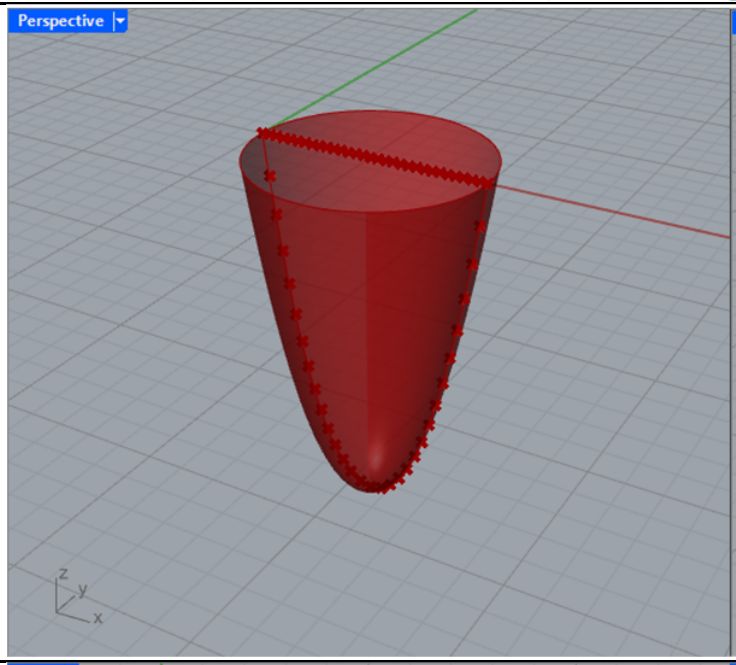  | 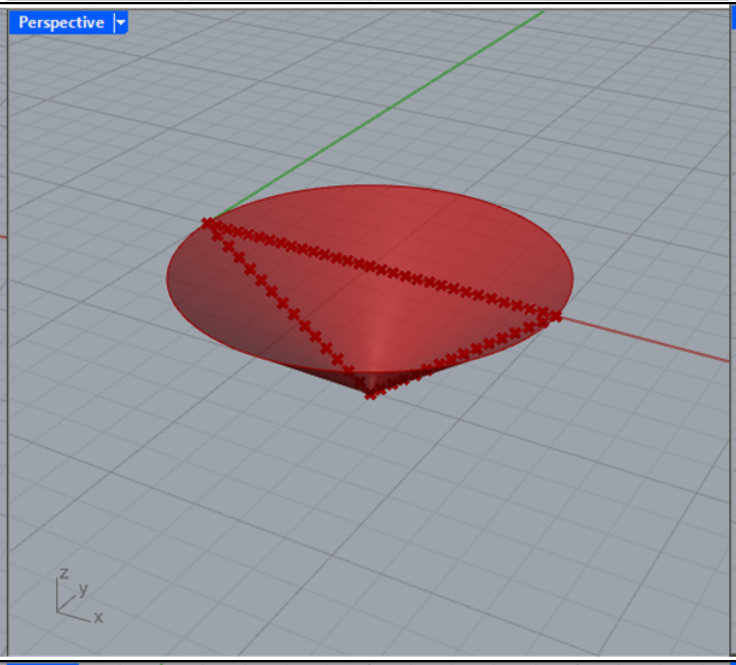  | 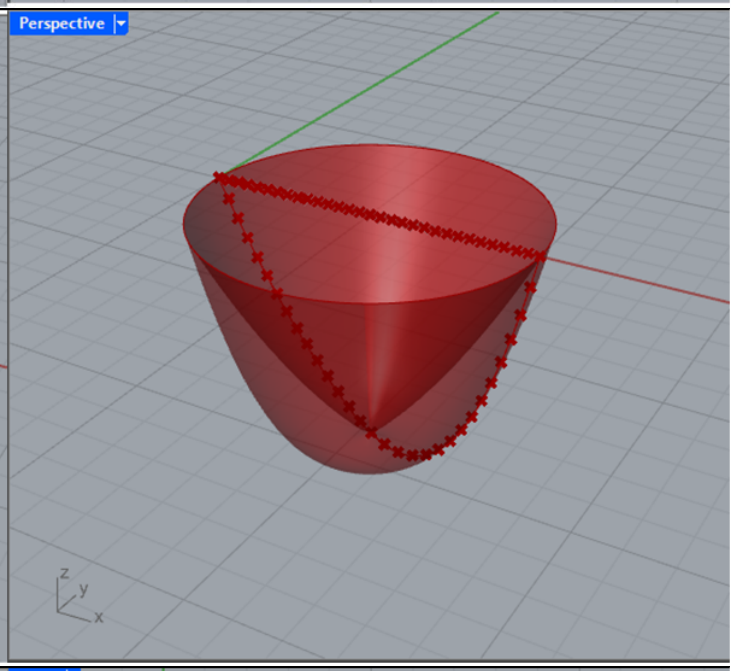  |
| g=-0.7, k=1, $(l_0)$=1.0, N=10 | 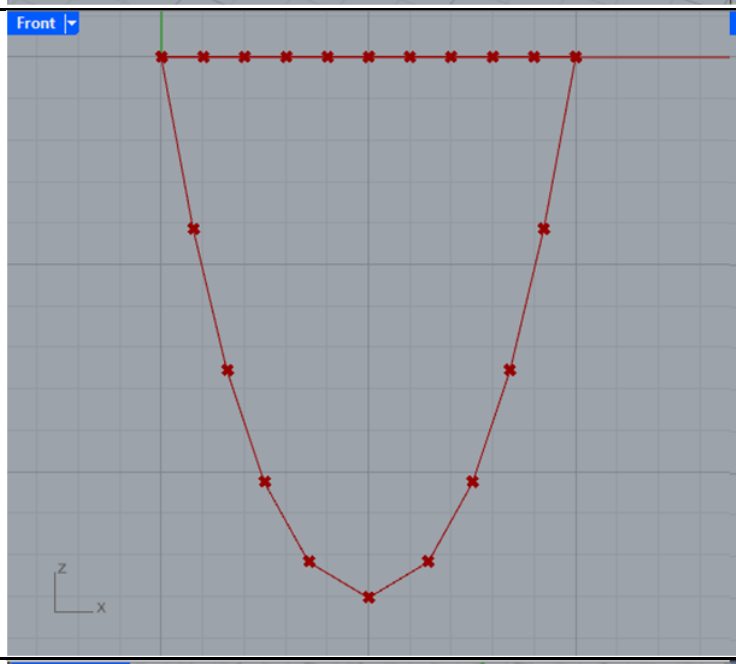  | 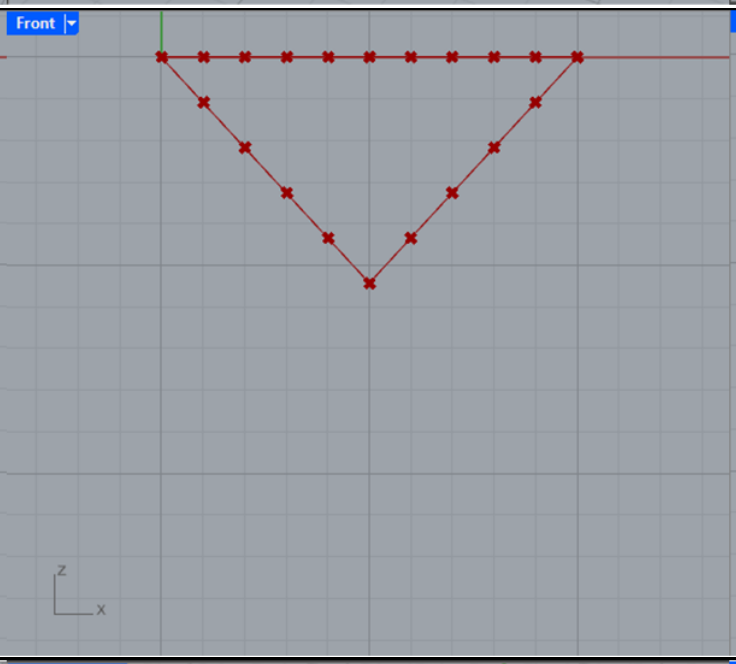  | 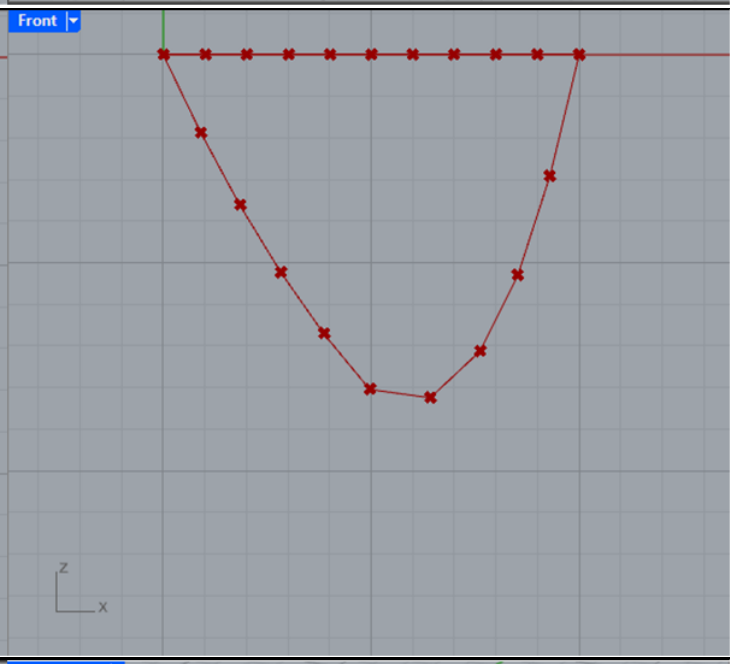  |
| g=-0.7, k=1, $(l_0)$=1.0, N=10 | 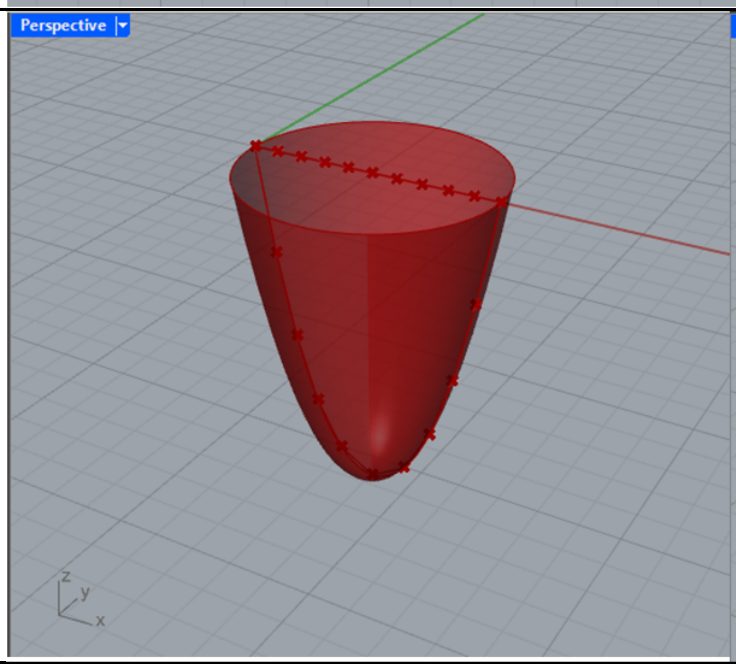  | 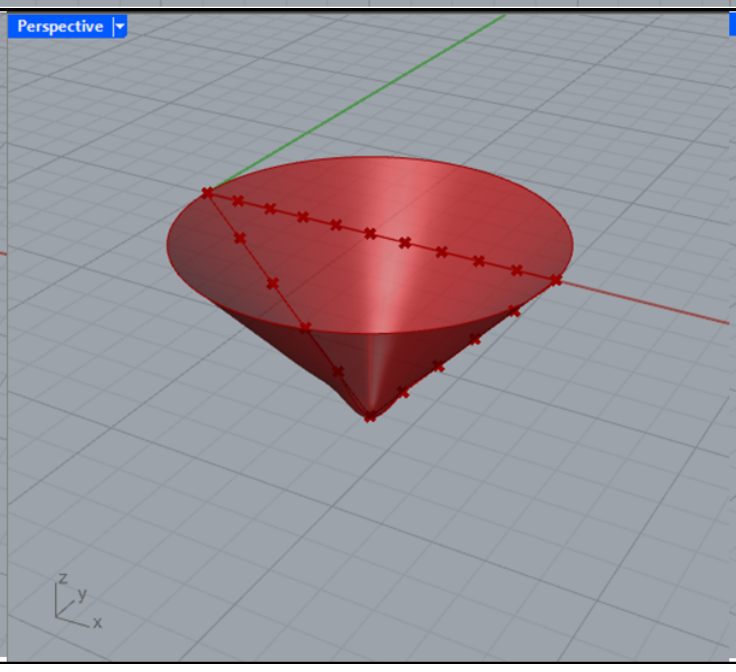  | 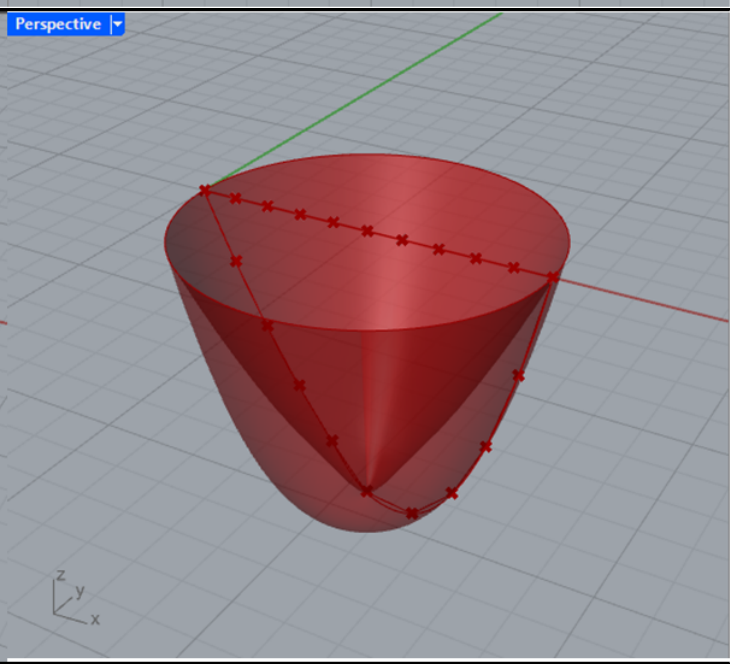  |
| g=-0.5, k=1, $(l_0)$=1.0, N=20 | 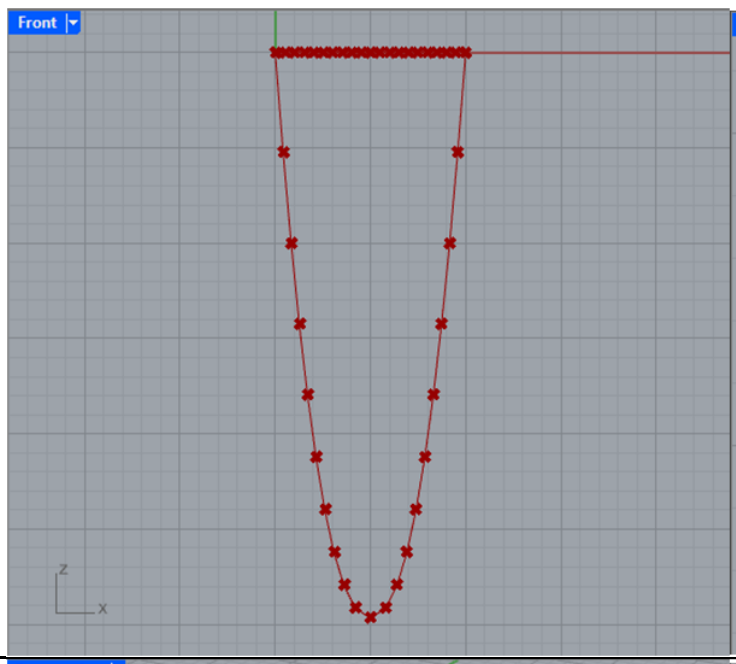  | 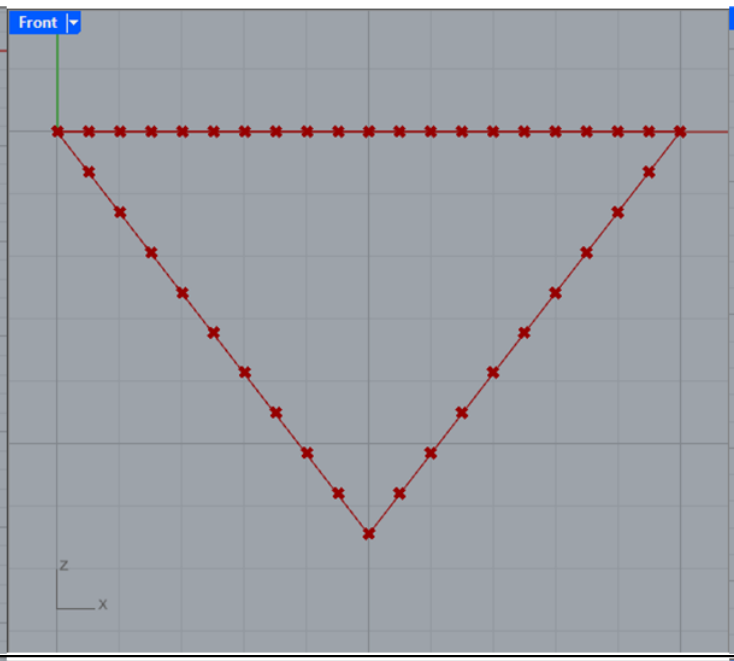  | 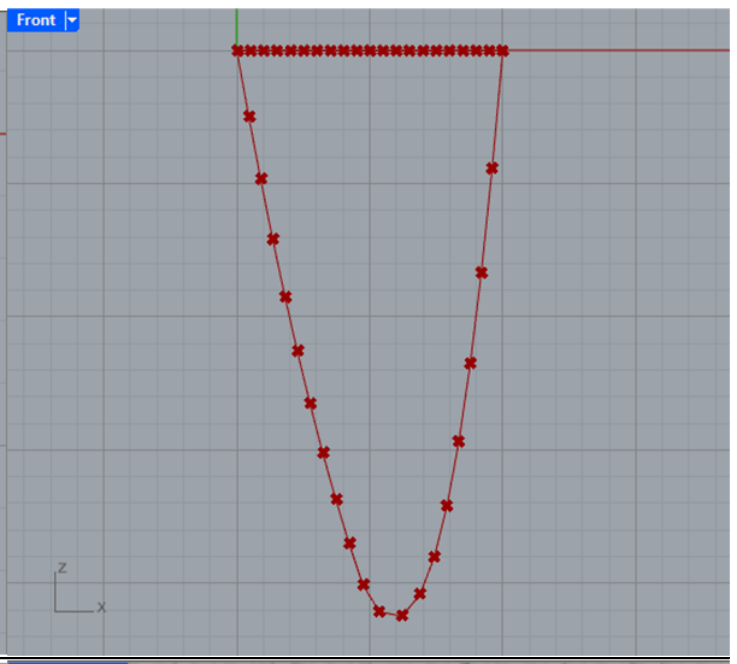  |
| g=-0.5, k=1, $(l_0)$=1.0, N=20 | 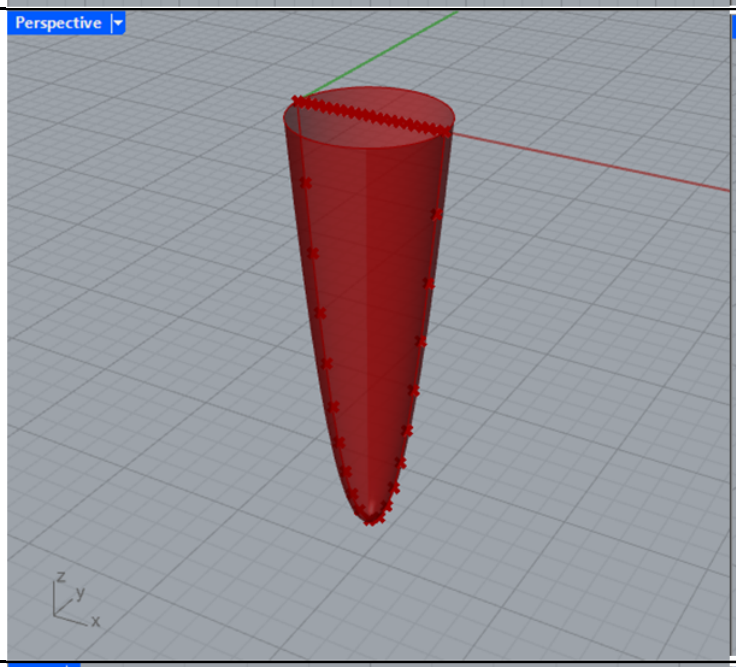  | 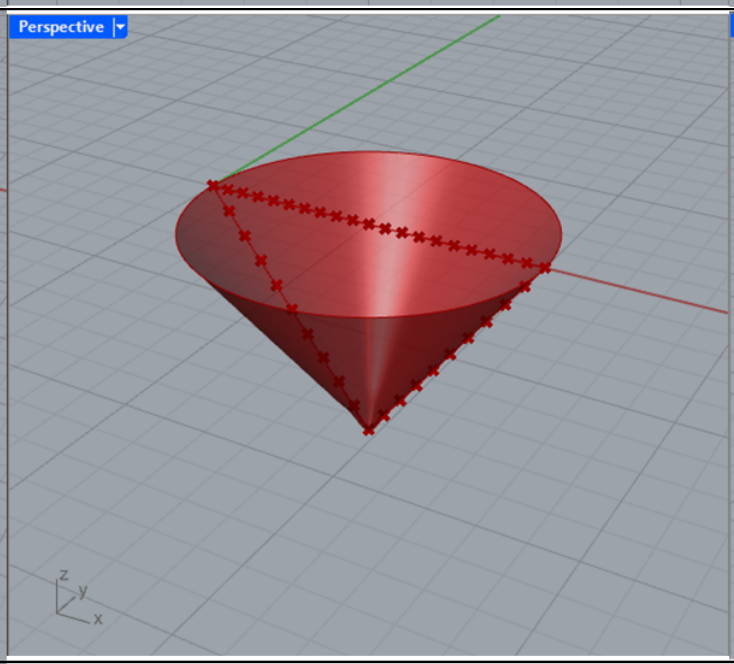  | 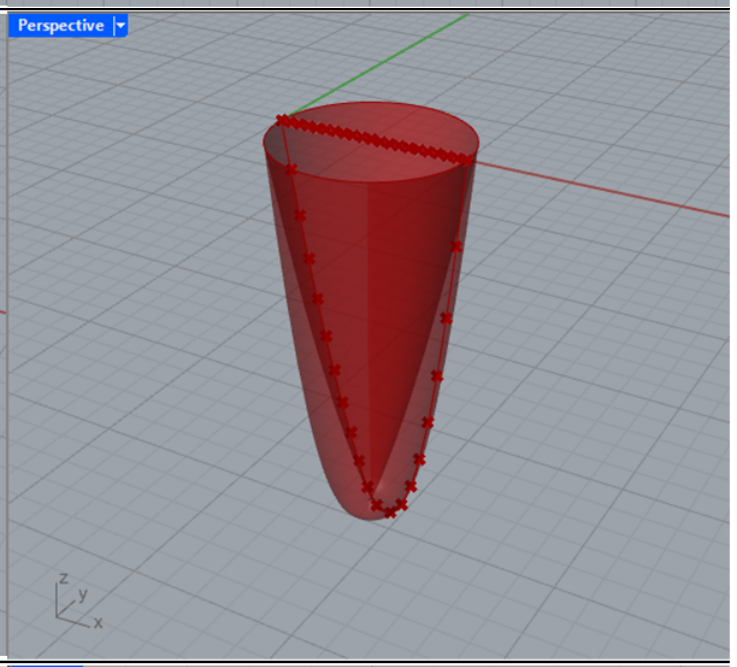  |
| g=-1.0, k=50, $(l_0)$=1.0, N=30 | 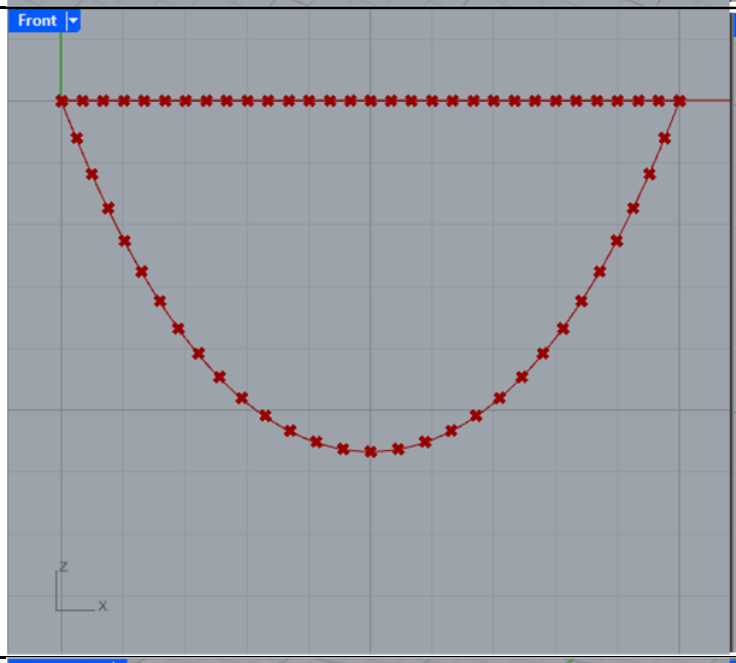  | 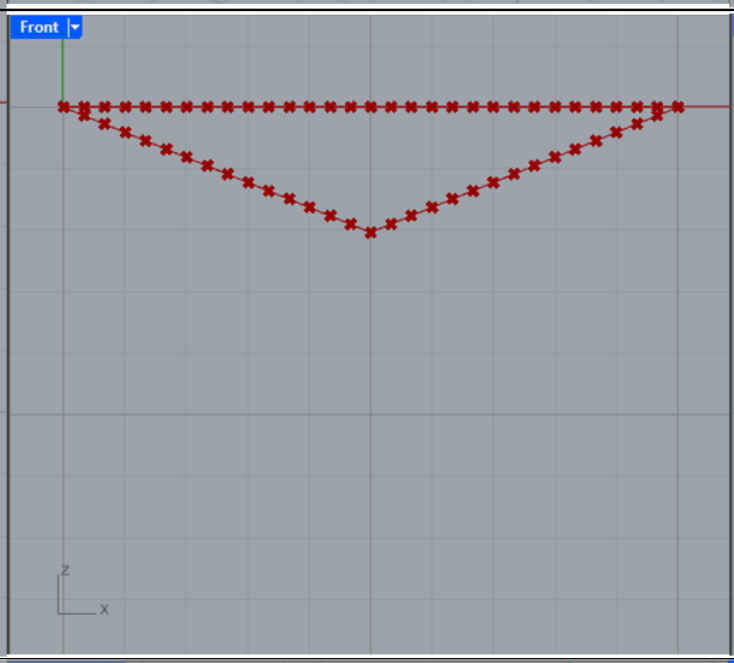  | 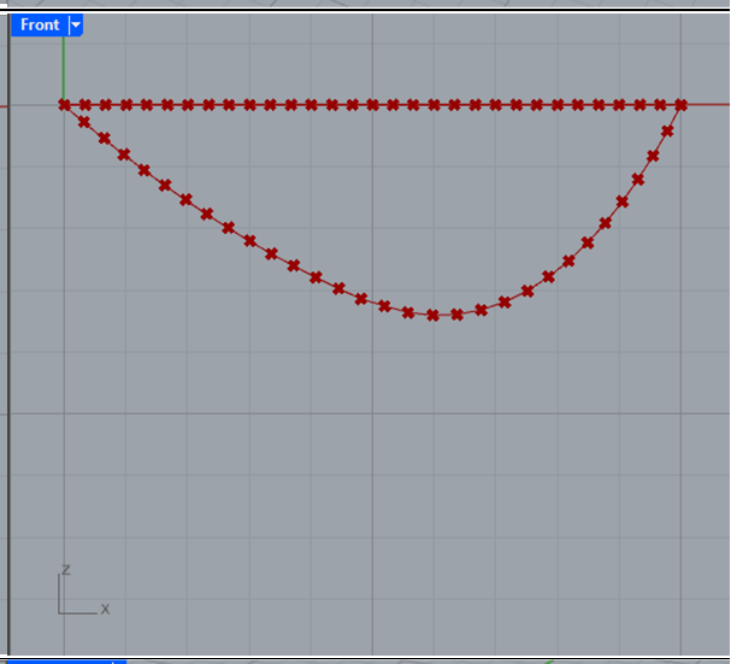  |
| g=-1.0, k=50, $(l_0)$=1.0, N=30 | 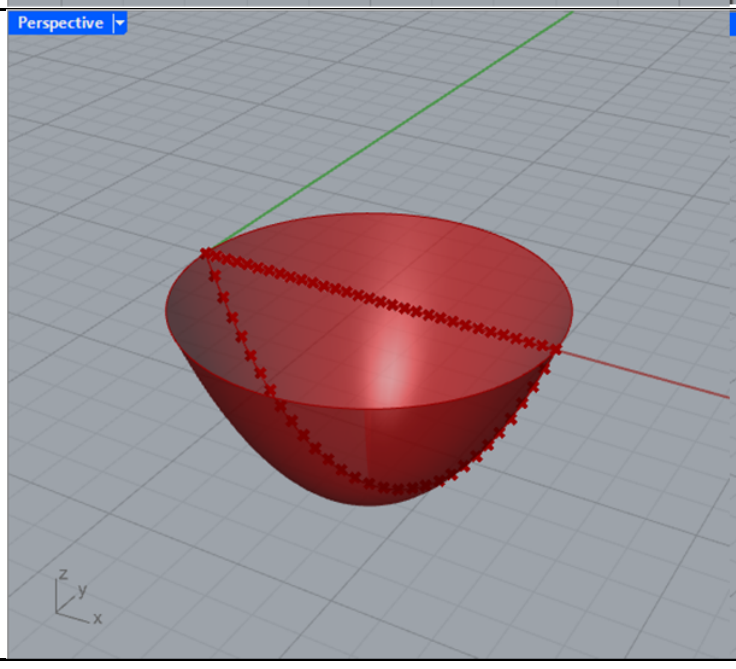  | 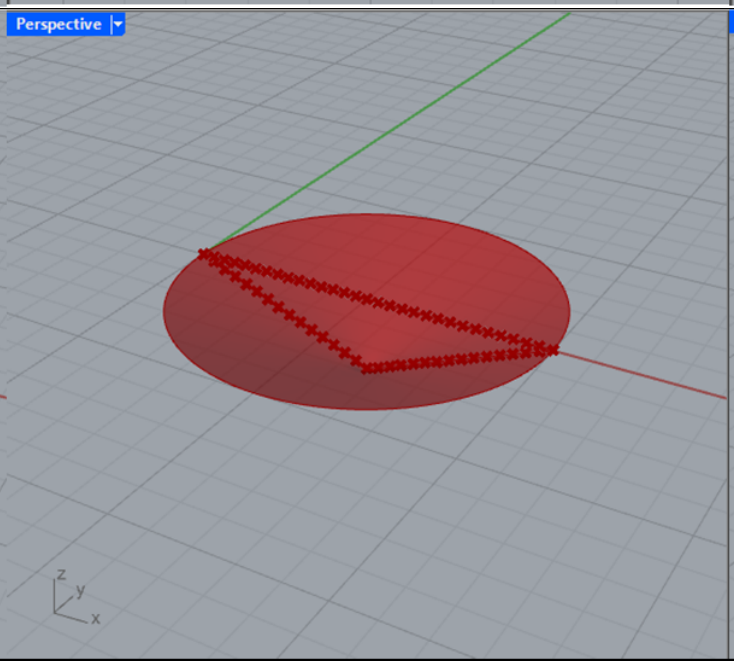  | 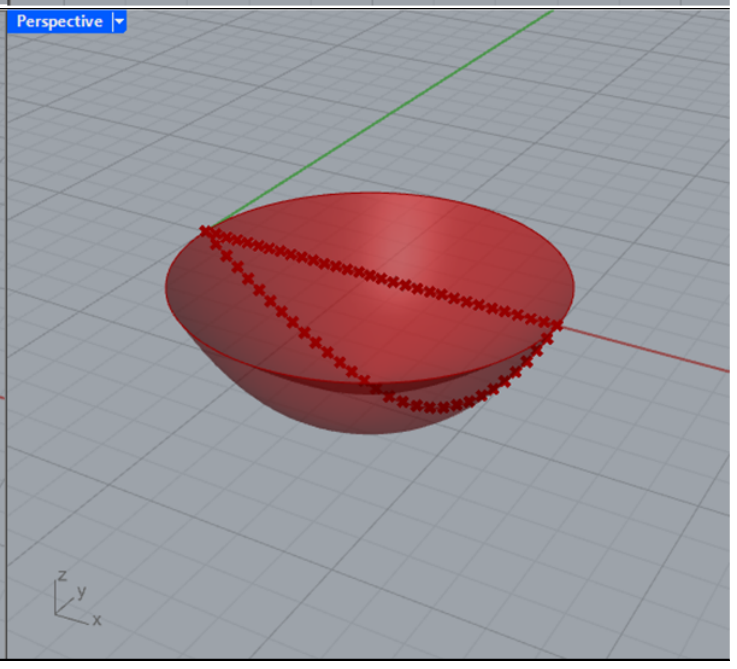  |

**Note**: For asymmetric cases, the reported load parameter is the fixed two-level distribution $(g_L, g_R)$=(-0.1,-0.5). For uniform and central-point cases, the reported load parameter is the scalar g.

## *Appendix A.3*

Appendix A.3 presents supplementary three-dimensional shell visualizations generated from selected arch-derived profiles. These illustrative cases use parameter combinations separate from the 81-run classification experiment, with $g \in \{-0.3, -0.5, -0.7\}$, $k \in \{10,30,60\}$, and $N \in \{30,60\}$, and are not included in the statistical analysis reported in Sections 4-6. The examples show how two-dimensional arch profiles can be extended into doubly curved surface geometries for visualization. Increasing $N$ produces a denser discretization of the profile and the resulting surface mesh. These examples are illustrative only and are not used to establish structural efficiency, scalability, or architectural performance.

**Table A3. Three-dimensional shell forms generated from parametric arch profiles under uniform, central-point, and asymmetric load configurations, for varying load parameter(s), spring stiffness ($k$), initial spring rest-length factor ($l_0 = 1.0$), and discretization density ($N$).**

| Parameter Set | Uniform | Central Point | Asymmetric |
|---|---|---|---|
| g=-0.3, k=10, $(l_0)$=1.0, N=30 | 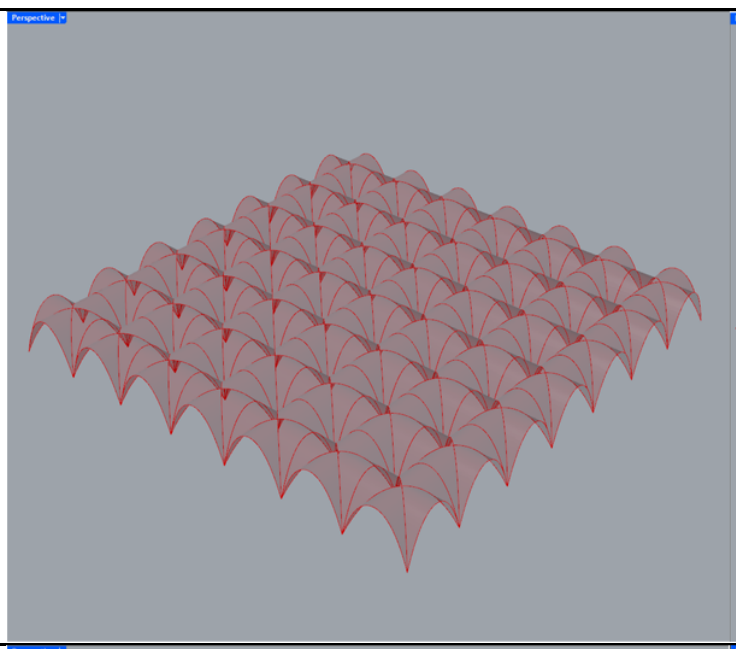  | 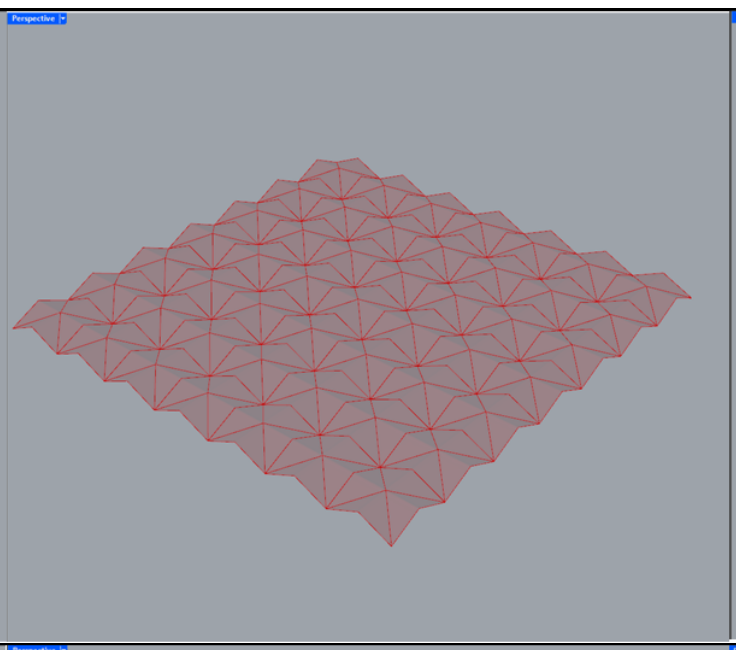  | 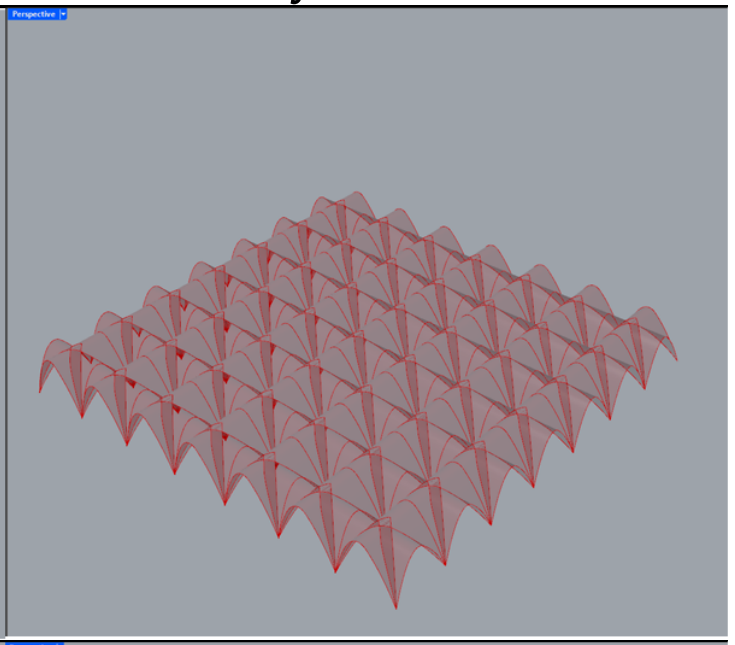  |
| g=-0.5, k=30, $(l_0)$=1.0, N=30 | 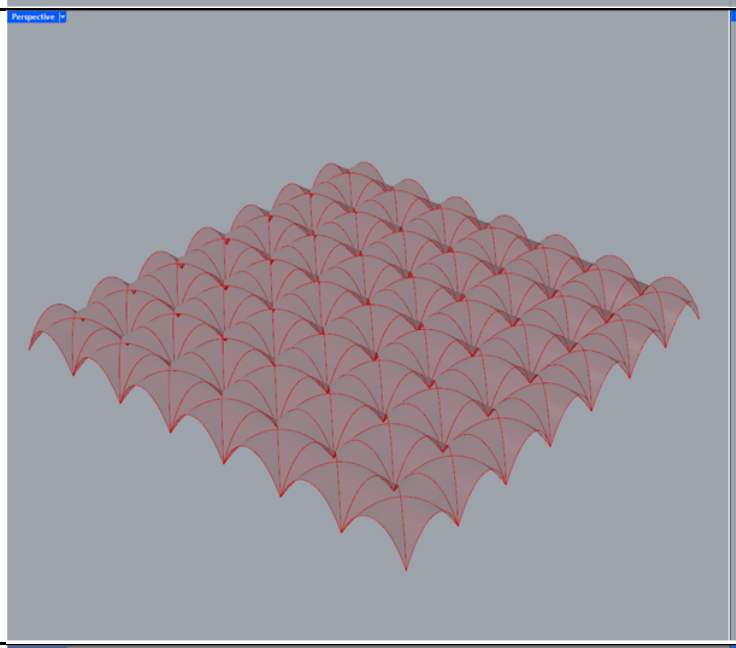  | 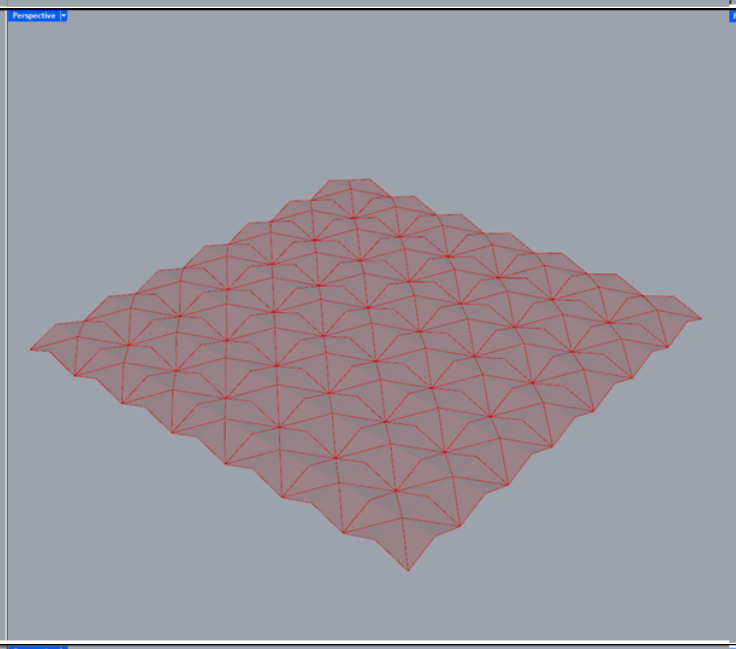  | 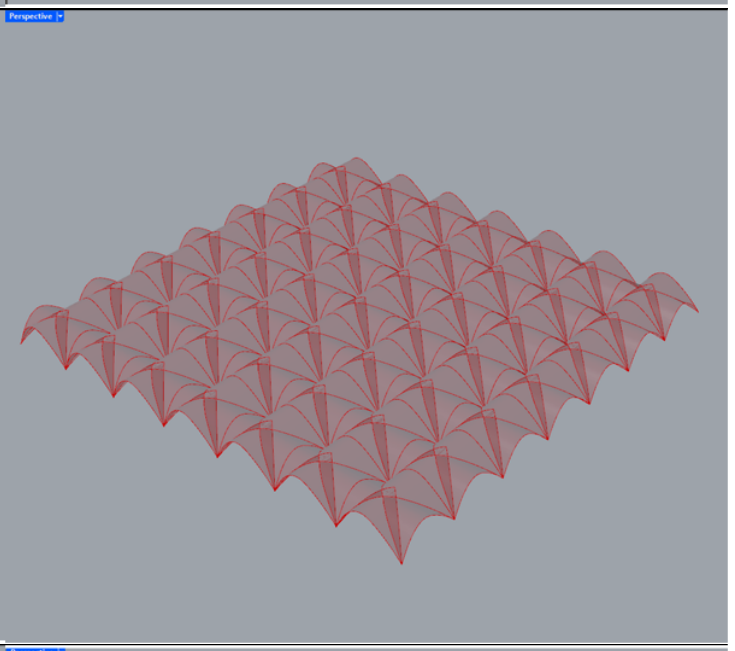  |
| g=-0.7, k=60, $(l_0)$=1.0, N=30 | 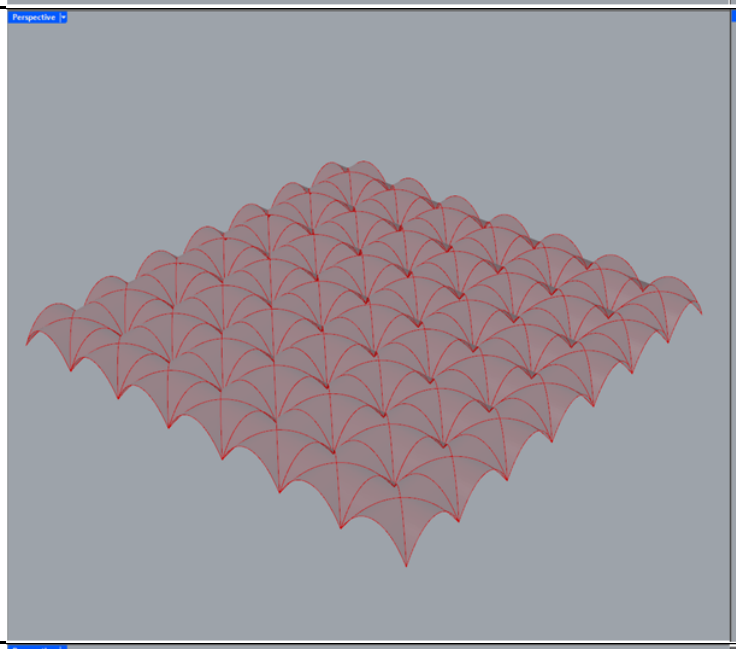  | 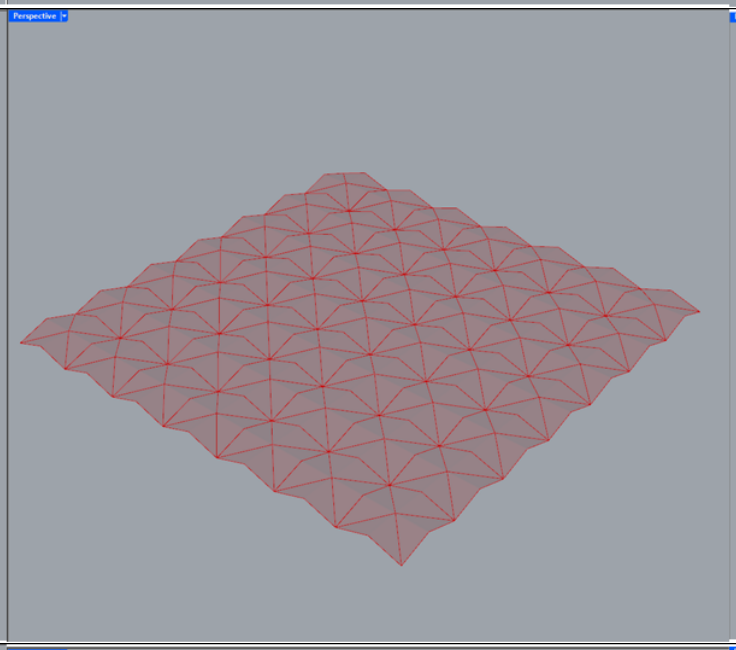  | 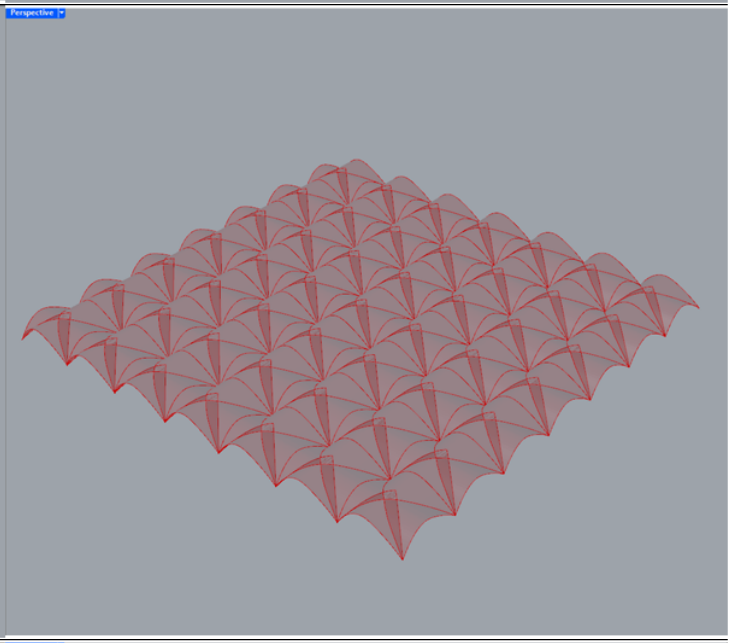  |
| g=-0.3, k=10, $(l_0)$=1.0, N=60 | 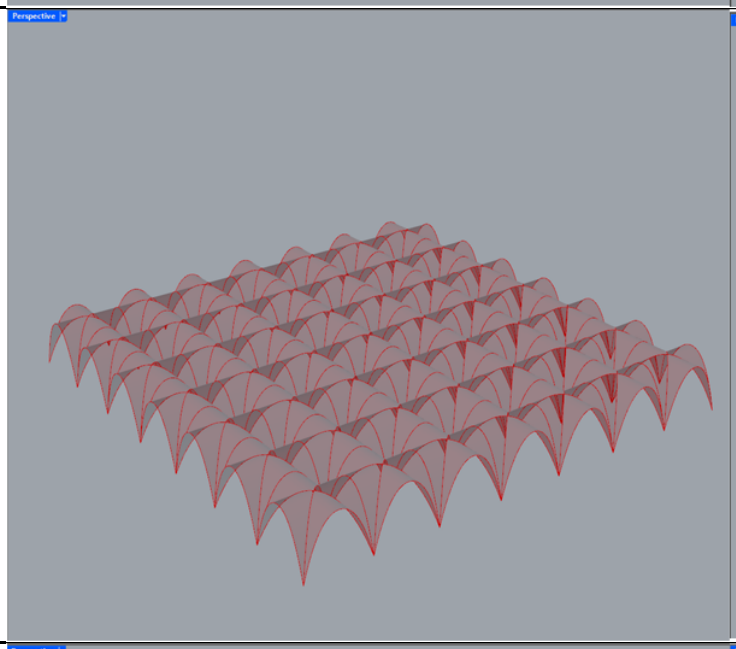  | 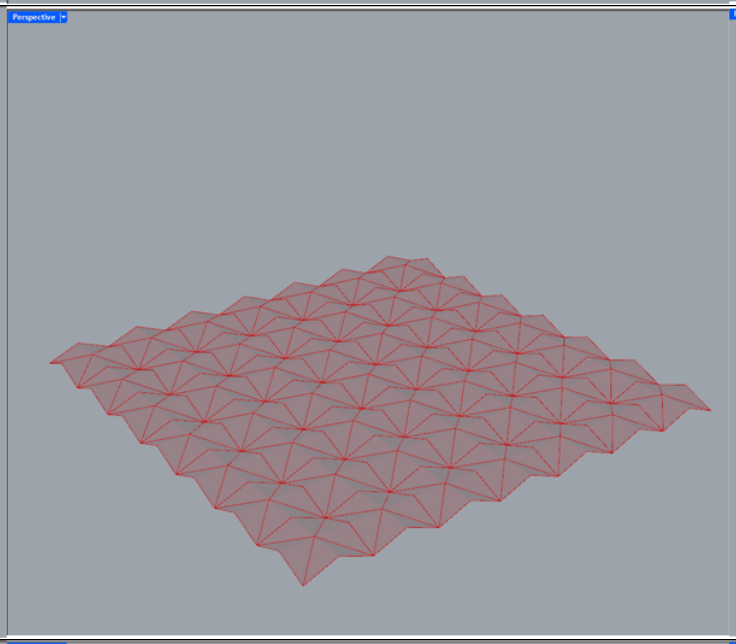  | 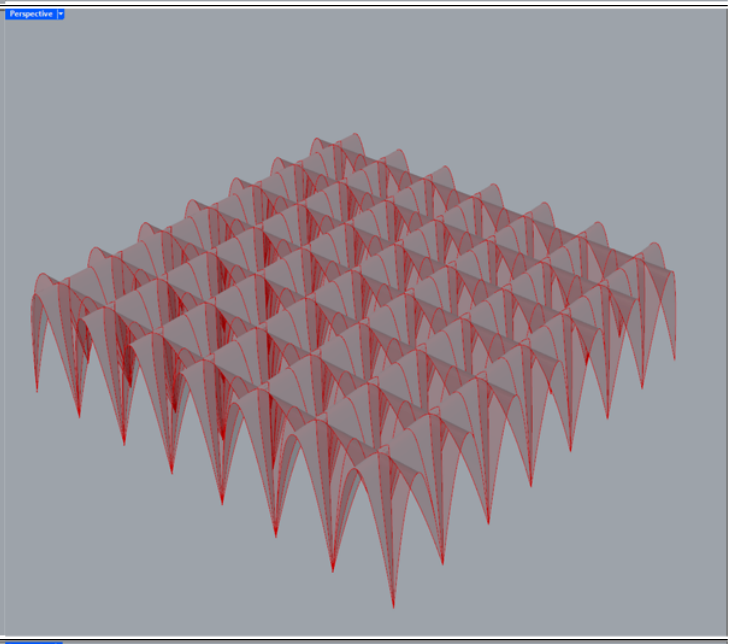  |
| g=-0.5, k=30, $(l_0)$=1.0, N=60 | 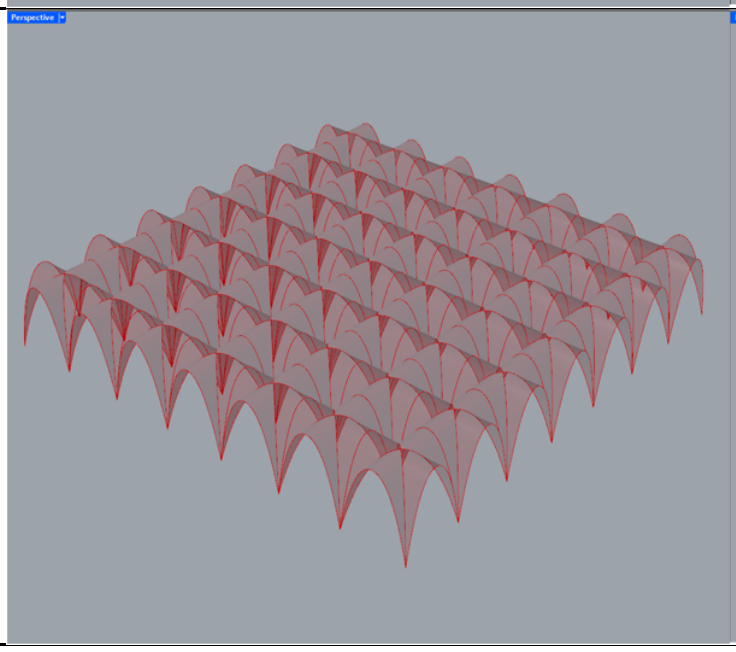  | 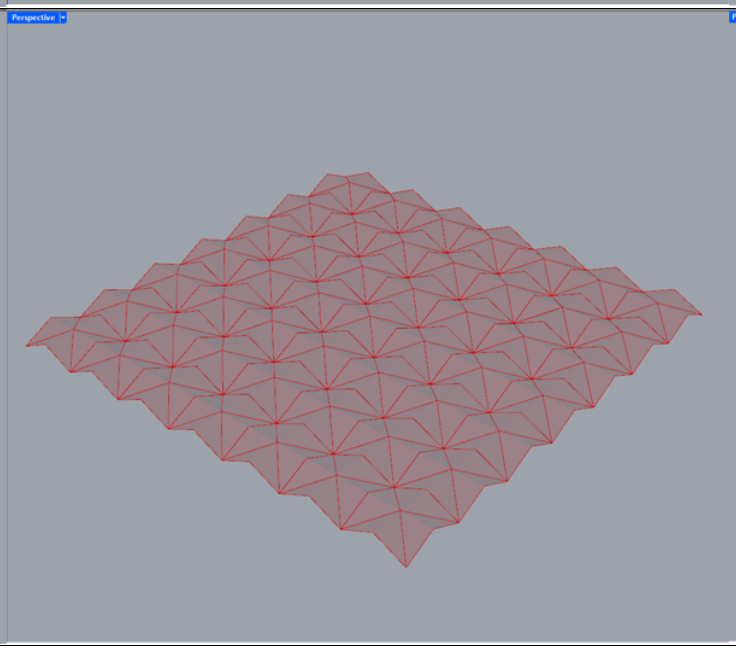  | 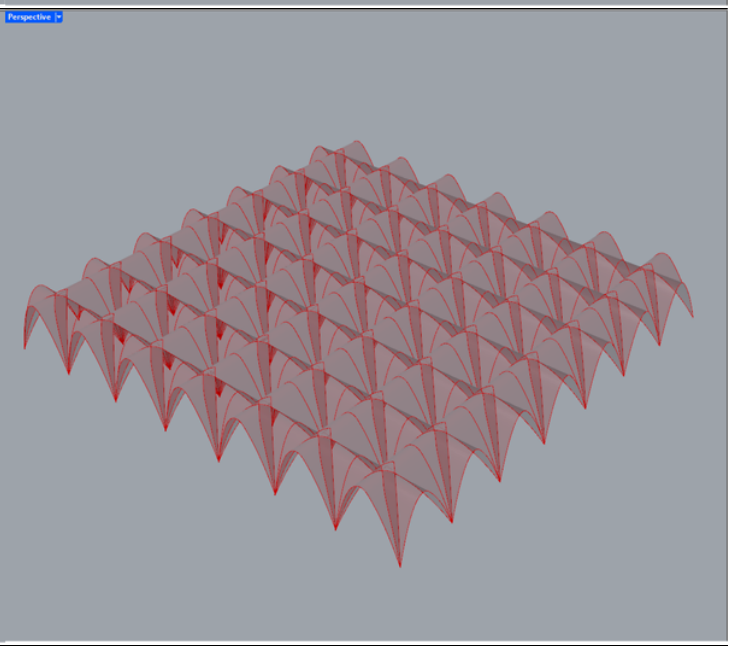  |
| $g=-0.7$, $k=60$, $(l_0)=1.0$, $N=60$ | 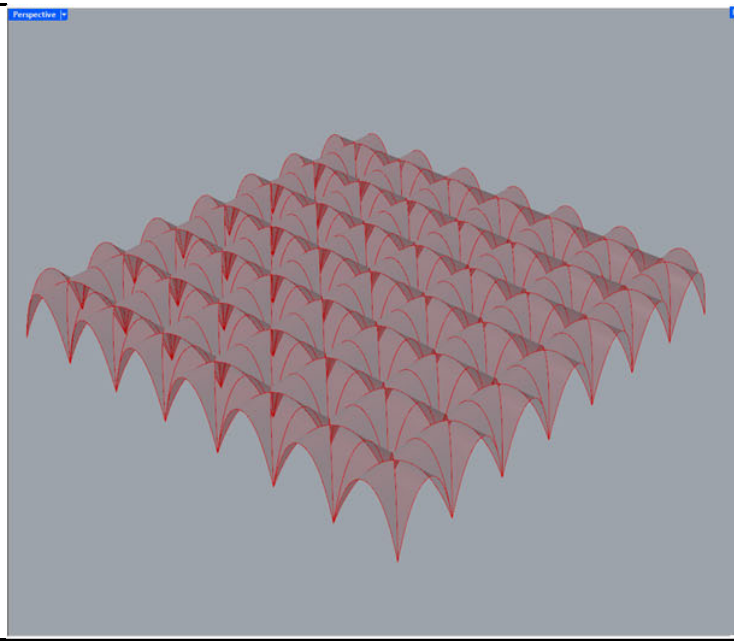  | 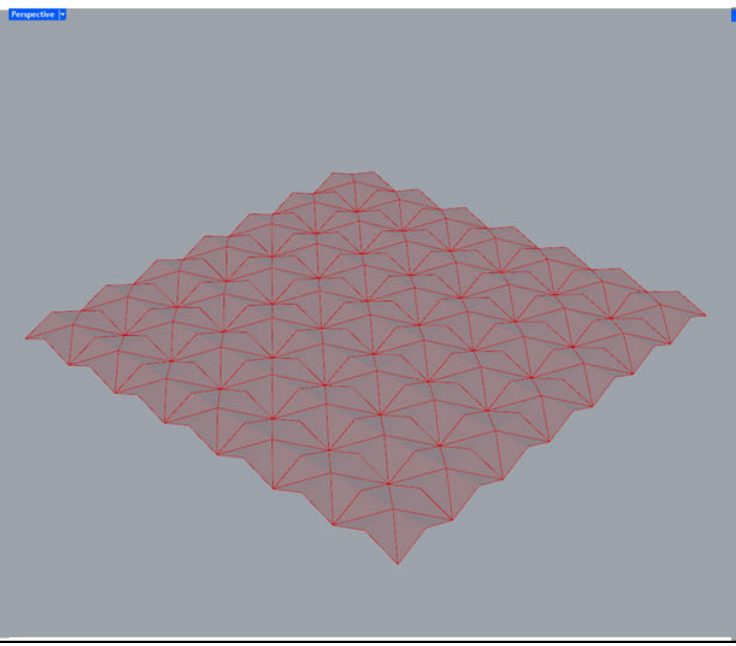  | 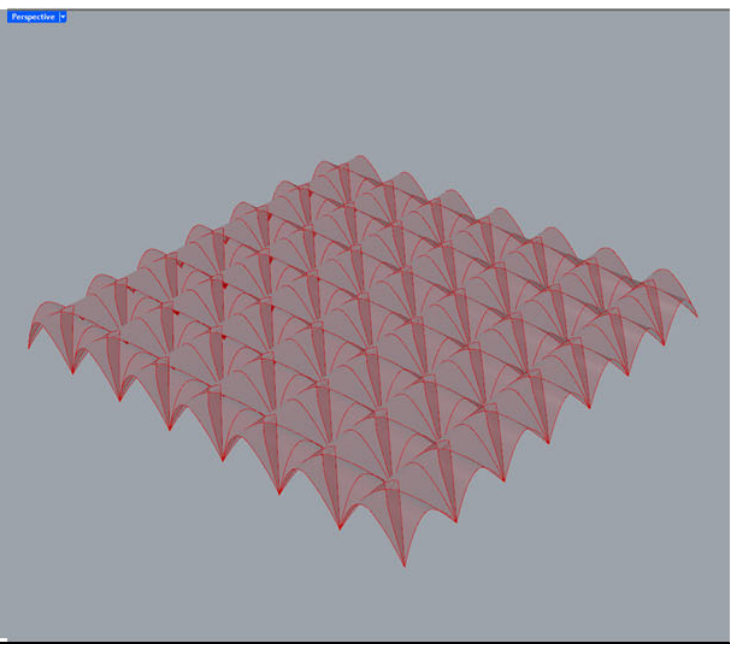  |
| | **Note**: For asymmetric cases, the reported load parameter is the fixed two-level distribution $(g_L, g_R)$=(-0.1,-0.5). For uniform and central-point cases, the reported load parameter is the scalar g. | | |

# Appendix B: Grasshopper Blocks

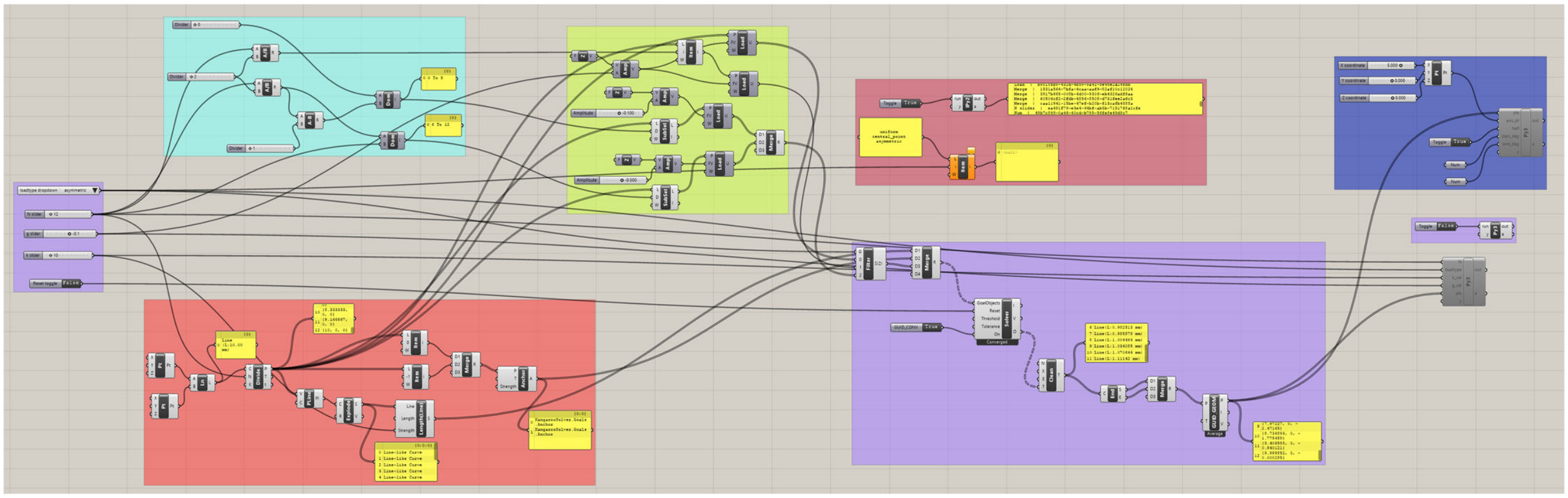

**Figure B1.** Grasshopper Workflow.

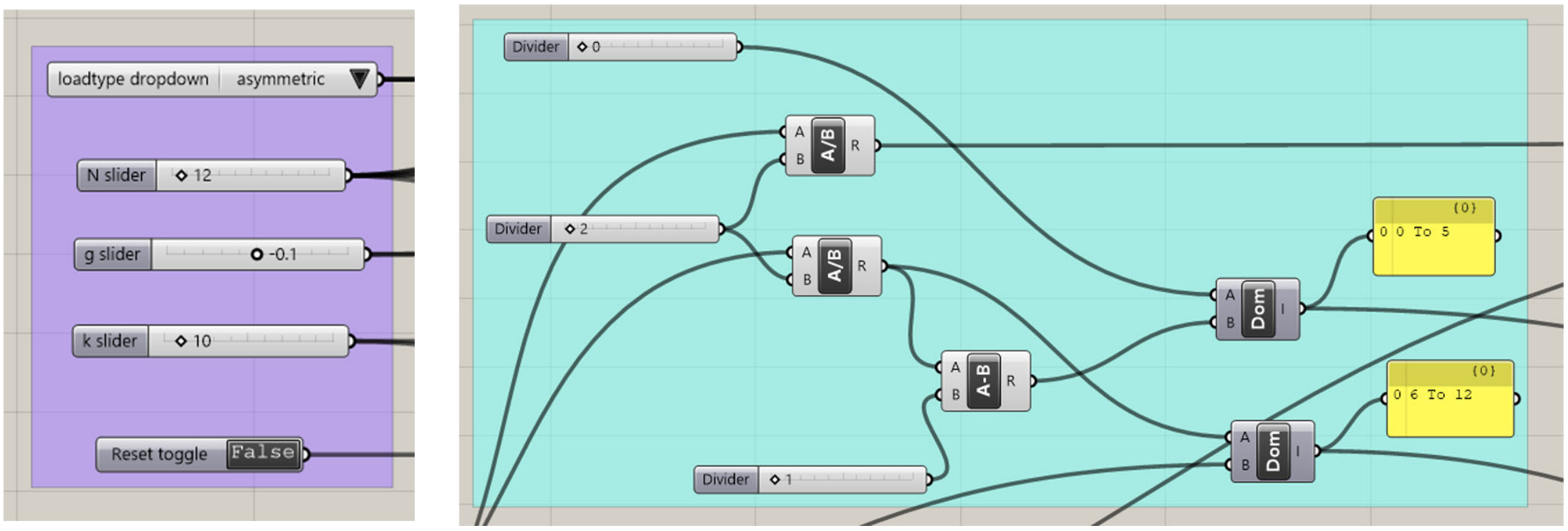

(**a**) (**b**)

**Figure B2.** (**a**) Control parameters block (**b**) Control point domain block.

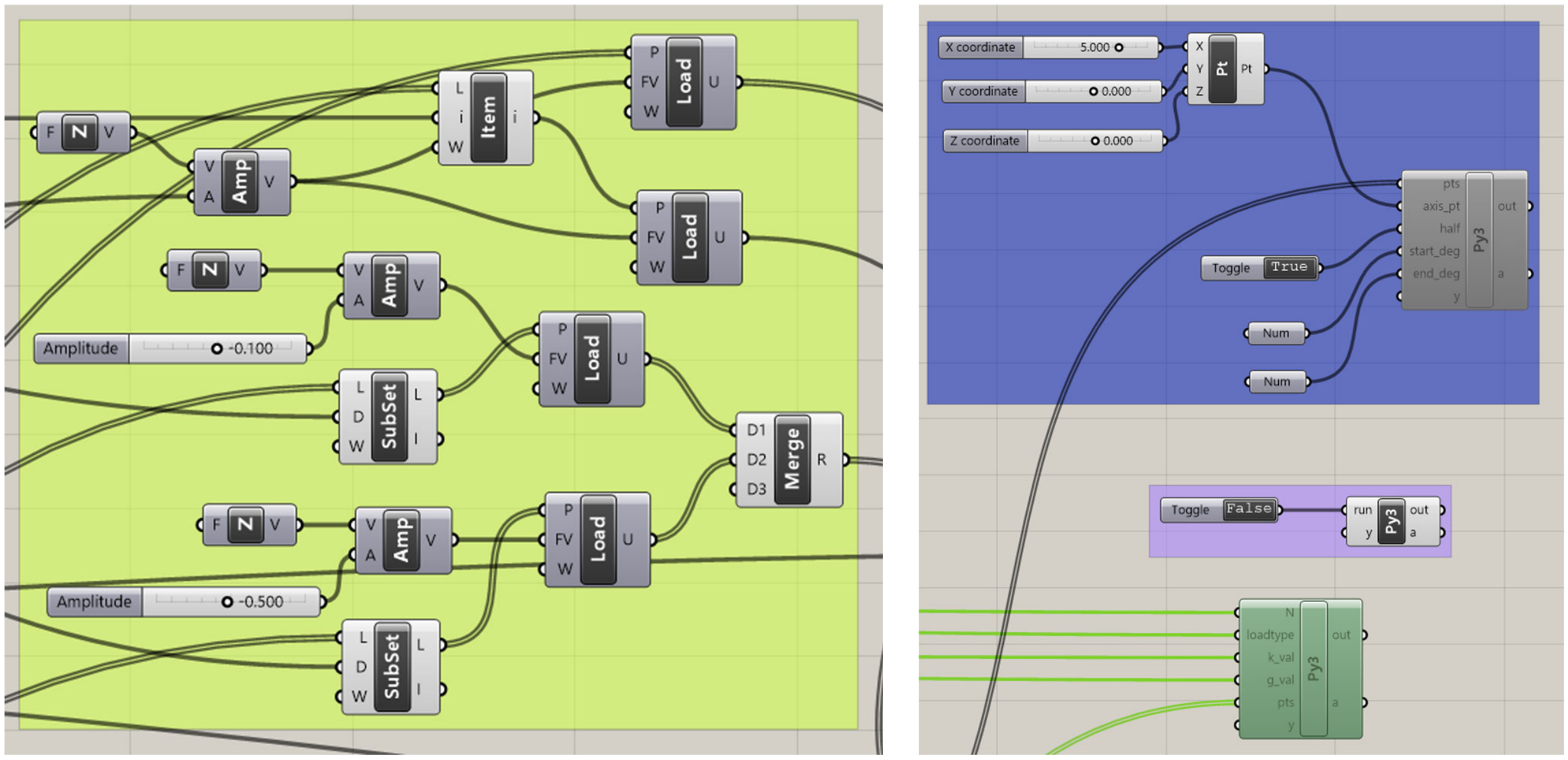

(**a**) (**b**)

**Figure B3**. (**a**) Control loads block (**b**) Control point output & 3d shape generation block.

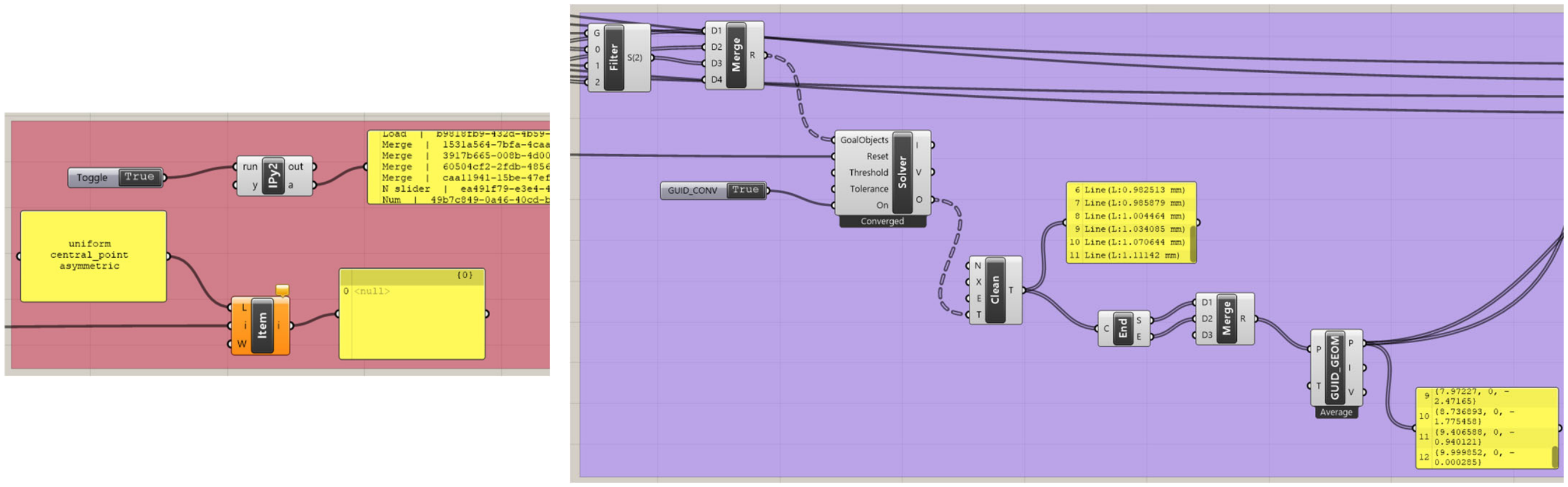

(**a**) (**b**)

**Figure B4.** (**a**) Utility block (**b**) Simulation control block.

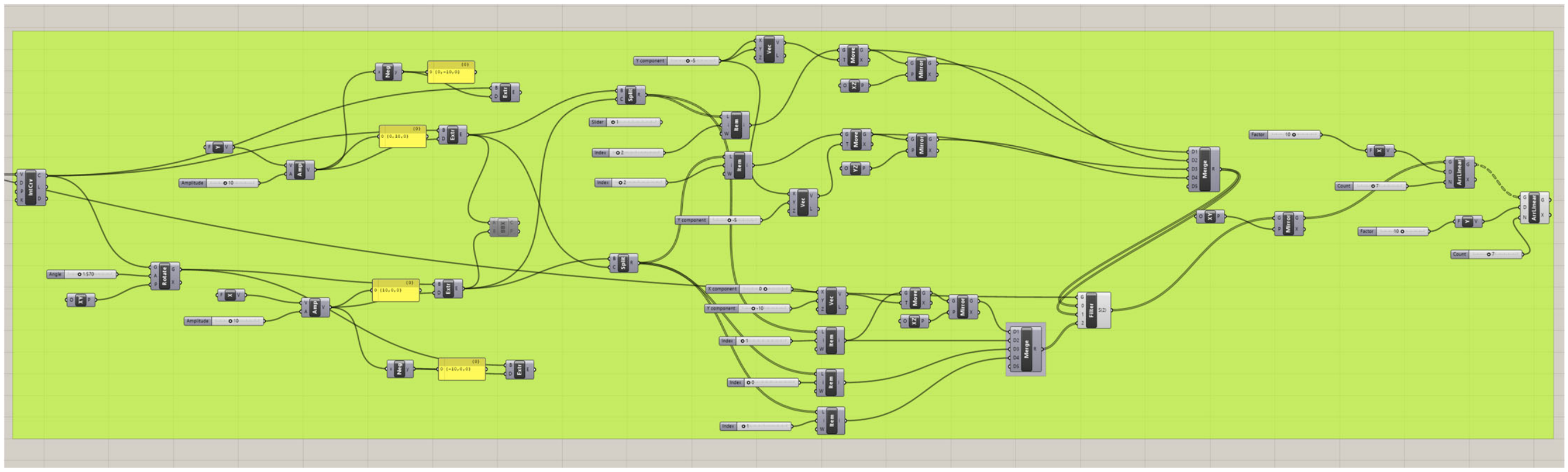

**Figure B5.** Final 3D Generation block.